\documentclass[lettersize,compsoc,journal]{IEEEtran}
\usepackage[TVCG,full]{optional}
\usepackage{amsmath,amsfonts,amssymb}
\usepackage{array}
\usepackage[caption=false,font=normalsize,labelfont=sf,textfont=sf]{subfig}
\usepackage{textcomp}
\usepackage{stfloats}
\usepackage{url}
\usepackage{verbatim}
\usepackage{graphicx}
\usepackage{cite}
\usepackage{booktabs}

\usepackage{tikz}
\usetikzlibrary{tikzmark}

\usepackage{bm}
\usepackage[normalem]{ulem}
\usepackage[dvipsnames]{xcolor}
\usepackage{makecell}

\usepackage{mathtools} %

\usepackage{algorithm}
\usepackage[noend]{algpseudocode}
\algnewcommand{\LineComment}[1]{\Statex\(\triangleright\) #1}
\algnewcommand\algorithmicforeach{\textbf{for each}}
\algdef{S}[FOR]{ForEach}[1]{\algorithmicforeach\ #1\ \algorithmicdo}

\usepackage{etoolbox} %
\usepackage[hidelinks]{hyperref} %

\usepackage{aliascnt} %

\newtheorem{theorem}{Theorem}

\newaliascnt{proposition}{theorem}
\newtheorem{proposition}[proposition]{Proposition}
\aliascntresetthe{proposition}

\newaliascnt{conjecture}{theorem}

\aliascntresetthe{conjecture}

\newaliascnt{lemma}{theorem}
\newtheorem{lemma}[lemma]{Lemma}
\aliascntresetthe{lemma}

\newaliascnt{corollary}{theorem}
\newtheorem{corollary}[corollary]{Corollary}
\aliascntresetthe{corollary}

\newaliascnt{fact}{theorem}
\newtheorem{fact}[fact]{Fact}
\aliascntresetthe{fact}

\newaliascnt{observation}{theorem}

\aliascntresetthe{observation}

\newaliascnt{definition}{theorem}
\newtheorem{definition}[definition]{Definition}
\aliascntresetthe{definition}

\newaliascnt{remark}{theorem}
\newtheorem{remark}[remark]{Remark}
\aliascntresetthe{remark}

\AtBeginEnvironment{theorem}{\itshape}
\AtBeginEnvironment{proposition}{\itshape}
\AtBeginEnvironment{conjecture}{\itshape}
\AtBeginEnvironment{lemma}{\itshape}
\AtBeginEnvironment{corollary}{\itshape}
\AtBeginEnvironment{fact}{\itshape}
\AtBeginEnvironment{observation}{\itshape}

\newcommand{\theoremspacing}[1]{%
  \BeforeBeginEnvironment{#1}{\vspace{0.5\baselineskip}}%
  \AfterEndEnvironment{#1}{\vspace{0.5\baselineskip}}%
}

\theoremspacing{theorem}
\theoremspacing{proposition}
\theoremspacing{conjecture}
\theoremspacing{lemma}
\theoremspacing{corollary}
\theoremspacing{fact}
\theoremspacing{observation}
\theoremspacing{definition}
\theoremspacing{problem}
\theoremspacing{assumption}
\theoremspacing{remark}

\AfterEndEnvironment{proof}{\vspace{0.5\baselineskip}}

\newenvironment{notation*}
  {\par\addvspace{0.5\baselineskip}%
   \textit{Notation.}\ }
  {\par\addvspace{0.5\baselineskip}}

\newcommand{\qedhere}{}

\usepackage{cleveref}

\crefname{proposition}{proposition}{propositions}
\Crefname{proposition}{Proposition}{Propositions}

\crefname{lemma}{lemma}{lemmas}
\Crefname{lemma}{Lemma}{Lemmas}

\crefname{corollary}{corollary}{corollaries}
\Crefname{corollary}{Corollary}{Corollaries}

\crefname{fact}{fact}{facts}
\Crefname{fact}{Fact}{Facts}

\crefname{observation}{observation}{observations}
\Crefname{observation}{Observation}{Observations}

\crefname{definition}{definition}{definitions}
\Crefname{definition}{Definition}{Definitions}

\crefname{remark}{remark}{remarks}
\Crefname{remark}{Remark}{Remarks}

\title{Bounding the Topological Loss of Subsampled Scalar Fields}
\date{}

\author{Tao Hou 
        and Yasong Liu%
\thanks{The authors are 
with the Department of Computer Science, University of Oregon, Eugene, OR, USA.
E-mail: \{taohou,yasong\}@uoregon.edu.}%
}

\crefname{equation}{Eq.}{Eqs.}
\crefname{figure}{Fig.}{Figs.}

\newcommand{\para}[1]{\opt{arXiv}{\paragraph{#1}}\opt{SoCG}{\subparagraph*{#1}}\opt{TVCG}{\vspace{7pt}\textbf{{#1}}\hspace{10pt}}}

\newlength{\algbeforeskip}
\newlength{\algafterskip}

\newenvironment{algr}[1]%
{%
  \par
  \addvspace{\algbeforeskip}%
  \noindent\hrule height 0.8pt
  \nobreak
  \smallskip
  \refstepcounter{algorithm}%
  \noindent
  \textbf{Algorithm~\thealgorithm: #1}%
  \par
  \nobreak
  \smallskip
  \hrule
  \nobreak
  \smallskip
  \noindent
}%
{%
  \par
  \smallskip
  \hrule height 0.8pt
  \addvspace{\algafterskip}%
  \noindent
}

\newcommand{\Hm}{H}
\newcommand{\Chn}{C}
\newcommand{\Zyc}{Z}
\newcommand{\Bnd}{B}

\newcommand{\Real}{\mathbb{R}}

\newcommand{\dis}{\mathrm{d}}

\newcommand{\inte}{\mathrm{int}}

\newcommand{\Pers}{\mathsf{Pers}}

\renewcommand{\bar}[1]{\overline{#1}}

\newcommand{\lbarrowspace}{\;}

\newcommand{\inctosp}[1]{\xhookrightarrow{\lbarrowspace#1\lbarrowspace}}

\let\td\tilde

\let\emptyset\varnothing
\let\intersect\cap

\let\del\partial

\newcommand{\Fcal}{\mathcal{F}}

\newcommand{\Tcal}{\mathcal{T}}

\newcommand{\Xcal}{\mathcal{X}}

\newcommand{\Zbb}{\mathbb{Z}}

\newcommand{\ssf}{\mathsf{s}}

\newcommand{\aG}{\alpha}

\newcommand{\DG}{\Delta}
\newcommand{\eG}{\epsilon}

\newcommand{\iG}{\iota}
\newcommand{\kG}{\kappa}

\newcommand{\oG}{\omega}

\newcommand{\sG}{\sigma}

\newcommand{\tG}{\tau}
\newcommand{\thG}{\theta}

\newcommand{\red}{\color{red}}
\newcommand{\blue}{\color{blue}}
\renewcommand{\red}{}
\renewcommand{\blue}{}

\newcommand{\sx}{\sigma}
\newcommand{\sxy}{\tau}
\newcommand{\asx}{\sigma} %
\newcommand{\asxy}{\tau} %
\newcommand{\cmap}{\phi} %
\newcommand{\ft}{\Fcal}
\newcommand{\ftb}{\bar{\Fcal}}
\newcommand{\ind}{\iG}
\newcommand{\indb}{\bar{\iG}}
\newcommand{\ftt}{\Tcal}
\newcommand{\SL}{\mathcal{SL}}

\newcommand{\cyc}{z}
\newcommand{\chn}{A}

\newcommand{\fsx}{\oG}
\newcommand{\fsxb}{\tilde{\oG}}
\newcommand{\fsxt}{t}
\newcommand{\fv}{v}
\newcommand{\cx}{K}
\newcommand{\cxs}{K^\mathsf{s}}
\newcommand{\lcx}[1]{K_{({#1})}}
\newcommand{\fcnt}{m}
\newcommand{\fn}{f}
\newcommand{\fnb}{\bar{\fn}}
\newcommand{\fns}{\fn^\mathsf{s}}

\newcommand{\vcnt}{n}
\newcommand{\cval}{\aG}

\newcommand{\cvcnt}{\ell}

\newcommand{\fts}{\ft^\mathsf{s}}
\newcommand{\St}{\mathrm{st}}
\newcommand{\lst}{\mathrm{st}_*}
\newcommand{\ctor}[2]{\mathrm{cr}({#1},{#2})}
\newcommand{\dtor}[2]{\mathrm{dr}({#1},{#2})}
\newcommand{\idi}{{i}}
\newcommand{\idj}{{j}}
\newcommand{\idk}{{k}}
\newcommand{\fnx}{f}
\newcommand{\fny}{g}
\newcommand{\dB}{\mathrm{d}_{B}}
\newcommand{\dW}[1]{\mathrm{d}^{#1}_{W}}
\newcommand{\dE}{\mathrm{d}}

\newcommand{\xft}{\Xcal}
\newcommand{\xfta}{\Xcal_1}
\newcommand{\xftb}{\Xcal_2}
\newcommand{\sxa}{\tilde{\sG}} %
\newcommand{\sxb}{\tilde{\sG}'} %
\newcommand{\sxc}{\tilde{\tG}} %
\newcommand{\sxd}{\tilde{\tG}'} %
\newcommand{\swbj}{\psi}
\newcommand{\SWbjt}{\Psi_\ftt}
\newcommand{\SWbj}{\Psi}
\newcommand{\us}{\mathtt{U}}
\newcommand{\ds}{\mathtt{D}}
\newcommand{\ud}{\mathtt{UD}}
\newcommand{\du}{\mathtt{DU}}

\newcommand{\udu}{\mathtt{UDU}}

\newcommand{\uudu}{\mathtt{UUDU}}
\newcommand{\dudu}{\mathtt{DUDU}}
\newcommand{\ims}[1]{\mathbb{S}_{#1}}
\newcommand{\seqc}[1]{\mu}
\newcommand{\pasc}[1]{\nu}
\newcommand{\csx}{\hat{\sG}} %
\newcommand{\dsx}{\hat{\tG}} %
\newcommand{\csxi}{\hat{\sG}^\diamond} %
\newcommand{\dsxi}{\hat{\tG}^\diamond} %
\newcommand{\pend}[1]{\bar{#1}}
\newcommand{\rg}{\mathsf{R}}
\newcommand{\Rp}[1]{\mathbb{R}_{#1}}
\newcommand{\R}[1]{{\mathsf{Range}}_{#1}}

\newcommand{\match}{M}

\makeatletter
\newcommand*{\da@rightarrow}{\mathchar"0\hexnumber@\symAMSa 4B }
\newcommand*{\da@leftarrow}{\mathchar"0\hexnumber@\symAMSa 4C }
\newcommand*{\xdashrightarrow}[2][]{%
  \mathrel{%
    \mathpalette{\da@xarrow{#1}{#2}{}\da@rightarrow{\;}{}}{}%
  }%
}
\newcommand{\xdashleftarrow}[2][]{%
  \mathrel{%
    \mathpalette{\da@xarrow{#1}{#2}\da@leftarrow{}{}{\;}}{}%
  }%
}
\newcommand{\xdashleftrightarrow}[2][]{%
  \mathrel{%
    \mathpalette{\da@xarrow{#1}{#2}\da@leftarrow\da@rightarrow{}{}}{}%
  }%
}
\newcommand*{\da@xarrow}[7]{%
  \sbox0{$\ifx#7\scriptstyle\scriptscriptstyle\else\scriptstyle\fi#5#1#6\m@th$}%
  \sbox2{$\ifx#7\scriptstyle\scriptscriptstyle\else\scriptstyle\fi#5#2#6\m@th$}%
  \sbox4{$#7\dabar@\m@th$}%
  \dimen@=\wd0 %
  \ifdim\wd2 >\dimen@
    \dimen@=\wd2 %
  \fi
  \count@=2 %
  \def\da@bars{\dabar@\dabar@}%
  \@whiledim\count@\wd4<\dimen@\do{%
    \advance\count@\@ne
    \expandafter\def\expandafter\da@bars\expandafter{%
      \da@bars
      \dabar@ 
    }%
  }%
  \mathrel{#3}%
  \mathrel{%
    \mathop{\da@bars}\limits
    \ifx\\#1\\%
    \else
      _{\copy0}%
    \fi
    \ifx\\#2\\%
    \else
      ^{\copy2}%
    \fi
  }%
  \mathrel{#4}%
  \!\!
}
\makeatother

\newcounter{desccounter}

\newcommand {\mm}[1] {\ifmmode{#1}\else{\mbox{\(#1\)}}\fi}

\newcommand{\eps}        {\varepsilon}

\let\bar\overline

\usepackage{amsmath}

\begin{document}

\maketitle
\opt{arXiv}{\thispagestyle{empty}}

\begin{abstract}
Topological features play an important role in analyzing scalar field data,
with
\emph{persistent homology}
being one of the major tools for extracting such features.
Due to the increasingly large size of scalar fields being produced, 
one naturally seeks data reduction techniques for lowering the cost of handling such data.
Among all the data reduction techniques,
\emph{subsampling} remains a fundamental one due to its simplicity.
This paper provides a theoretical study of 
the impact of subsampling on the topological
features provided by persistent homology.
We first find that 
the information loss 
on the \emph{persistence barcodes}
(the main topological descriptors provided by persistent homology)
increases with
the subsampling strides and
the Lipschitz constant of the data.
We then study the impact of the subsampling on the 
\emph{creator and destroyer vertices}
for persistent homology,
which help locate the  topological
features in the original data domain.
We find that the creator and destroyer vertices can exhibit
arbitrarily large changes over slight perturbations caused
by subsampling. 
This is consistent with the general observation that persistence homology locators 
are unstable under perturbations of the data.
Despite this, by making additional assumptions on the data,
we are able to prove a bound on the distances
between the creator and destroyer vertices before and 
after the subsampling
for 1-dimensional persistent homology on 2D scalar fields.
We also conduct experiments on various datasets that empirically
support our theoretical findings.
\end{abstract}

\opt{TVCG}{}

\section{Introduction}

Scalar fields defined on 2D or 3D regular grids are an important type of data in visualization, arising naturally from imaging and scientific simulations.
For studying scalar field data,
\emph{topology-based methods} have been an important line of methods 
with applications in a range of settings;
see the surveys~\cite{heine2016survey,DBLP:journals/cgf/YanMSRNHW21}.
\emph{Persistent homology}, which is a cornerstone of 
topological data analysis (TDA)~\cite{edelsbrunner2010computational,pascucci2010topological},
is one of the major tools for extracting topological features
in visualization tasks.
Persistent homology produces a robust, 
multi-scale topological descriptor called a \emph{persistence barcode}
(also called a \emph{persistence diagram})
that captures global, higher-order structures in data.
These properties have made persistence barcodes effective  for analyzing scalar fields,
such as for 
clustering scalar-field ensembles~\cite{DBLP:journals/tvcg/VidalBT20}, 
analyzing time-varying scalar fields arising from fluid dynamics~\cite{kramar2016analysis}, 
and visualizing variations in scalar-field features~\cite{DBLP:journals/tvcg/AthawaleTKPR24};
see~\cite{DBLP:journals/cgf/YanMSRNHW21} for a more thorough survey.

Driven by advances in high-performance computing, increasingly large volumes of scientific data are being generated. 
The resulting large scalar fields pose significant challenges to memory resources, transmission bandwidth,
and computational capacity in downstream analysis and visualization.
In this context, one naturally seeks data reduction 
techniques for lowering the relevant cost.
While there have been methods such as data compression~\cite{DBLP:conf/apvis/SolerPCT18,yan2023toposz} 
developed,
\emph{subsampling}, which selects points at fixed intervals along each axis,
remains a simple yet effective technique for 
the reduction.
In particular,
subsampling can still be the most readily available approach
in certain scenarios due to its simplicity,
e.g., it can be performed directly without substantial computation on the entire dataset. 
This makes subsampling especially attractive in situations where computational or storage resources are particularly limited.
Hence, it remains a fundamental problem, both in theory and in practice,
to understand to what extent the topological information
is lost during  subsampling.

This paper provides a theoretical study of the information loss
in persistence homology during the subsampling of scalar fields.
One of our major findings 
is that the topological loss 
increases with
the \emph{Lipschitz constant} $\kG$  of the data,
which quantifies 
how rapidly function values vary with respect to changes in input.
Specifically, we found that 
the \emph{bottleneck distance} (see \Cref{sec:prelim}) between the persistence barcodes
before and after the subsampling is 
bounded by $\kG$
times the root sum of squares of the subsampling strides;
see \Cref{thm:barc-bound}.
We also provide evidence indicating that
the dependence on $\kG$
in the bound is necessary.
Our experiments conducted in \Cref{sec:experiment-barc}
provides additional empirical support for this.

Besides the persistence barcodes,
we also study the impact of the subsampling on the \emph{creator and destroyer
vertices} 
that locate the features corresponding to
the intervals in the barcodes.
Persistent barcodes provide the \emph{values} at which
topological features are born and die as vertices
of a scalar field
are added one by one.
However, little is known about where the features are located
in the data from the barcodes alone.
The creator and destroyer
vertices 
are  vertices whose additions cause 
the birth and death of the features,
base on which one can navigate back to the data from the barcodes;
see \Cref{dfn:cr-dr-v}.
Compared to other feature locators for persistent homology
such as the \emph{optimal representative cycles},
which are NP-hard to compute in general~\cite{dey2019persistent,DBLP:conf/soda/DeyHM20},
the creator and destroyer vertices can be easily computed by 
most existing software for computing the barcodes.

See\cite{DBLP:journals/tvcg/Iuricich22,DBLP:journals/symmetry/EckertIVGC20}
for applications of the creator and destroyer vertices in
visualizing the distribution of the features in data domain
and in location-based filtering for certain regions of interest (ROI).

For data in general (not necessarily scalar fields), 
topological feature locators such as the creator/destroyer vertices
and the optimal representative cycles are 
observed to be unstable in TDA~\cite{dey2019persistent,cohen2006vines}.
Specifically, small perturbations of data 
can cause significant change in the locators~\cite{dey2019persistent,cohen2006vines}.
In the case of subsampling on scalar fields, 
we find similar unstable behaviors of the creator and destroyer vertices
caused by the disturbance from the subsampling; see \Cref{sec:pair-stab}.

We then observe that the instability of the 
creator/destroyer vertices is caused by the \emph{critical values}
of a scalar field being too close to each other.
By assuming that the critical values are 
no closer than a threshold,
we prove a bound on the distances
between the creator and destroyer vertices before and 
after the subsampling
for 1-dimensional persistent homology on 2D scalar fields;
see \Cref{thm:pair-stable}.
After providing the proof of \Cref{thm:pair-stable}\opt{nofull}{ in the supplementary material,}\opt{full}{,}
we also briefly discuss the difficulty of generalizing
the proof to other cases (e.g., for 0-dimensional persistent homology or
for 3D scalar fields).
We leave for future work a detailed investigation of whether 
a certain stability result for the creator and destroyer vertices 
still holds in these cases.

\subsection{Related works.}\label{sec:rel-works}

\para{Topology-aware sub/downsampling of scalar fields}
Kraus and Ertl~\cite{2386438.2386457} propose a topology-guided downsampling method that aims to retain critical points of scalar fields.
Kraus~\cite{kraus2009visual} empirically studies the effects of several downsampling filters, including subsampling, on the topology of scalar fields through a visualization of their isosurface components.
Sridharamurthy and Natarajan~\cite{sridharamurthy2021comparative} empirically study how progressive subsampling and smoothing affect the merge trees of a scalar field, using global and local merge-tree edit distances to measure the changes. 
Chen and Peng~\cite{chen2024topology} propose a downsampling method for binary images that preserves the 0th and 1st Betti numbers, and empirically evaluate its effect on persistence barcodes.

\para{Scalar field compression/simplification.}
Several works compress  scalar field datasets while retaining topological features, such as contour trees~\cite{yan2023toposz,gorski2025general}, Morse-Smale complexes/segmentations~\cite{li2024msz,li2024multi,li2026pmsz}, 
extremum graphs~\cite{li2026exactz}, critical points~\cite{agarwal2026toposzp}, and persistence barcodes~\cite{DBLP:conf/apvis/SolerPCT18}. 
Besides compression, topology-aware methods have also been developed for coreset construction\cite{lyu2026topology} 
and simplification\cite{kissi2024practical} for scalar-field data.

\para{Approximation of persistence barcodes for scalar fields.}
Vidal et al.~\cite{vidal2021progressive} introduce a fast algorithm for approximating
persistence barcodes by
interrupting a progressive computation framework. However,
no theoretical guarantee was provided regarding its approximation
quality. 
Vidal and Tierny~\cite{vidal2021fast} propose a fast algorithm for the approximate computation of persistence barcodes of extremum/saddle pairs using a multiresolution hierarchy. They~\cite{vidal2021fast} also provide user-controlled guarantees on the Bottleneck distance between the approximate barcode and the exact result.

\para{Point-cloud subsampling.}
Several works~\cite{chazal2015subsampling,taghribi2022asap}  study the effect of point-cloud subsampling on persistence barcodes (and derived representations such as \emph{persistence landscapes}~\cite{bubenik2015statistical}), 
through either empirical evaluation or theoretical analysis.

\para{Stability of persistence feature locators.}
Most works regarding stability of feature locators 
for persistence report negative (instability) results.
Dey et al.~\cite{dey2019persistent} show that the optimal representative
1-cycles for persistence can exhibit arbitrarily large changes over
a swap of two vertices in the order that defines the persistence.
The \emph{Vineyard Algorithm} proposed by
Cohen-Steiner et al.~\cite{cohen2006vines}
indicates that the creator and destroyer \emph{simplices} (see \Cref{dfn:cr-dr-cell}) of
persistence can also exhibit arbitrarily large changes 
over a swap (transposition) of consecutive simplices in a filtration.
To the best of our knowledge,
the only stability result regarding the feature locators for persistence
is a relaxed version of stability for the \emph{radius-optimal}
representatives~\cite{dhar2024geometric}, which
allows the birth and death ends of the intervals
before and after the perturbation to be {shifted} within a small
window.

\section{Preliminaries}\label{sec:prelim}

\para{Scalar fields as functions on cubical complexes.}
Each scalar field can be considered as a function
assigning a value $r_v\in\Real$ to each vertex $v$ of  the regular grid.
We call this a \emph{vertex function}.
To study the topology of the dataset, we grant an additional 
structure to it, namely, a \emph{cubical complex}.
A cubical complex (or \emph{complex} for short)
is a set of \emph{cells}, which are vertices (0-dimensional cells), edges (1-dimensional cells), squares (2-dimensional cells), and cubes (3-dimensional cells).
A $p$-dimensional cell is often simply called a \emph{$p$-cell}.
We also let $\dim(\sx)$ denote the dimension of a cell $\sx$.
The \emph{faces} of a cell $\sx$ consist of $\sx$ itself and all the cells on its boundary. A face of $\sx$ that is a $p$-cell is also called a \emph{$p$-face} of $\sx$.
For example, a cube has one 3-face (itself), six 2-faces, twelve 1-faces (edges), and eight 0-faces (vertices). 
We further require that all faces of the cells in a cubical complex $\cx$ also belong to $\cx$.
A $(p-1)$-face of a $p$-cell $\sx$ is  called a \emph{facet} of $\sx$.
For two cells $\sx$ and $\sxy$, we write $\sx\subseteq\sxy$ if $\sx$ is a face of $\sxy$.
When  $\sx\subseteq\sxy$,
we also say that $\sx$ is \emph{adjacent to} $\sxy$
and  that $\sxy$ is a \emph{coface} of $\sx$.
A cubical $q$-complex is a cubical complex where $q$ is the maximum dimension of its cells. 
A 2D (resp.\ 3D) scalar field is then defined on a cubical 2-complex (resp.\ 3-complex).

For a scalar field, let $\cx$ be its corresponding cubical complex. A vertex function on the grid points 
induces a function $\fnx:\cx\to\Real$ as follows: for any vertex $v\in\cx$, $\fnx(v):=r_v$; for any other cell $\sx\in\cx$, $\fnx(\sx):=\max_{v\in\sx}\{r_v\}$,
i.e., $\fnx(\sx)$ is the maximum value of the corner vertices of $\sx$.
From now on, we always treat a scalar field as a function 
$\fnx:\cx\to\Real$ on a cubical complex.
See \Cref{fig:K-Ks}  for an example.

\begin{figure}[tb!] 
    \centering 
    \opt{SoCG,arXiv}{\includegraphics[width=0.5\textwidth]{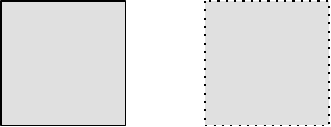}} 
    \opt{TVCG}{\includegraphics[width=0.25\textwidth]{fig/square-int}}
    \caption{The geometric realization of a 2-cell (left) 
    and its interior (right).}
    \label{fig:square-int} 
\end{figure}

Note that cubical complexes are combinatorial notions defined by  incidence relations among the cells (i.e., which cell is a face of which). In particular, a cell does not refer to a continuous set of points in a Euclidean space (its \emph{geometric realization}); e.g., a 1-cell is not simply the corresponding line segment. 
Instead, for a cell $\sx$, we use $|\sx|$ to denote its geometric realization.
Moreover, $\inte(\sx)$ denotes the \emph{interior} of $|\sx|$, 
obtained by excluding points on the boundary of $|\sx|$; see \Cref{fig:square-int}.
The \emph{underlying space} of a cubical complex $\cx$, denoted $|\cx|$, is the union of the geometric realizations of its cells, with their common faces identified.
We have that each point in $|\cx|$ belongs to the interior of a unique cell of $\cx$.
The \emph{boundary} of a cell $\sx$
(in the combinatorial sense),
 denoted $\del(\sx)$, is the set of its facets.

\begin{definition}[Lipschitz constant]
A function $\fnx:\cx\to\Real$ representing a scalar field
is called \emph{$\kG$-Lipschitz} if $|\fnx(u)-\fnx(v)|\leq\kG\cdot\dis(u,v)$ for any two vertices $u,v\in\cx$,  where $\dis(u,v)$ is the Euclidean distance between $u,v$. The value $\kG$ is called a \emph{Lipschitz constant} of $\fnx$. 
Note that every function $\fnx:\cx\to\Real$ representing a scalar field
admits a Lipschitz constant.
\end{definition}

\para{Persistent homology.}An effective way of studying the topology of scalar fields is to draw upon persistent homology~\cite{edelsbrunner2000topological,zomorodian2005computing}, which tracks how holes in different dimensions are formed (birth) and filled (death) as a threshold value increases.
In order to define persistent homology for a function $\fnx:\cx\to\Real$ on a cubical complex $\cx$,
the function $\fnx$ needs to be \emph{monotone}, that is, $\fnx(\sx)\leq\fnx(\sxy)$ whenever $\sx\subseteq\sxy$. 
It can be verified that $\fnx$  is always monotone when induced by a vertex function.
A \emph{sublevel set} of $\fnx$ is the inverse image
$\fnx^{-1}(-\infty,\aG]:=\{\sx\in\cx\mid\fnx(\sx)\leq\aG\}$
for a value $\aG\in\Real$. The \emph{sublevel-set filtration} of $\fnx$, denoted $\SL(\fnx)$, consists of all sublevel sets as $\aG$ varies, i.e.,
$\SL(\fnx):=\{\fnx^{-1}(-\infty,\aG]\mid\aG\in\Real\}$.
Persistent homology produces a multiset of intervals called the \emph{persistence barcode} (\emph{barcode} for short), with the intervals recording the values at which topological (homological)  features are born and die in $\SL(\fnx)$.  
All intervals corresponding to  features in dimension $p$ constitute the \emph{$p$-th barcode}, denoted $\Pers_p(\fnx)$. 
Let $\cx$ be a cubical $d$-complex ($d=2\text{ or }3$).
We have that $\Pers_p(\fnx)$ is non-empty only when $0\leq p<d$~\cite{edelsbrunner2010computational,DW22}.
We use $\Pers(\fnx)$ to denote the collection of intervals corresponding to features in all dimensions, i.e.,
$\Pers(\fnx):=\bigsqcup_{0\leq p<d}\Pers_p(\fnx)$.
We refer to the textbooks~\cite{edelsbrunner2010computational,DW22}
for a detailed treatment of persistent homology.

\begin{figure}[tb!]
    \centering

    \opt{SoCG,arXiv}{
        \begin{subfigure}[b]{0.32\textwidth}
            \centering
            \includegraphics[width=\textwidth]{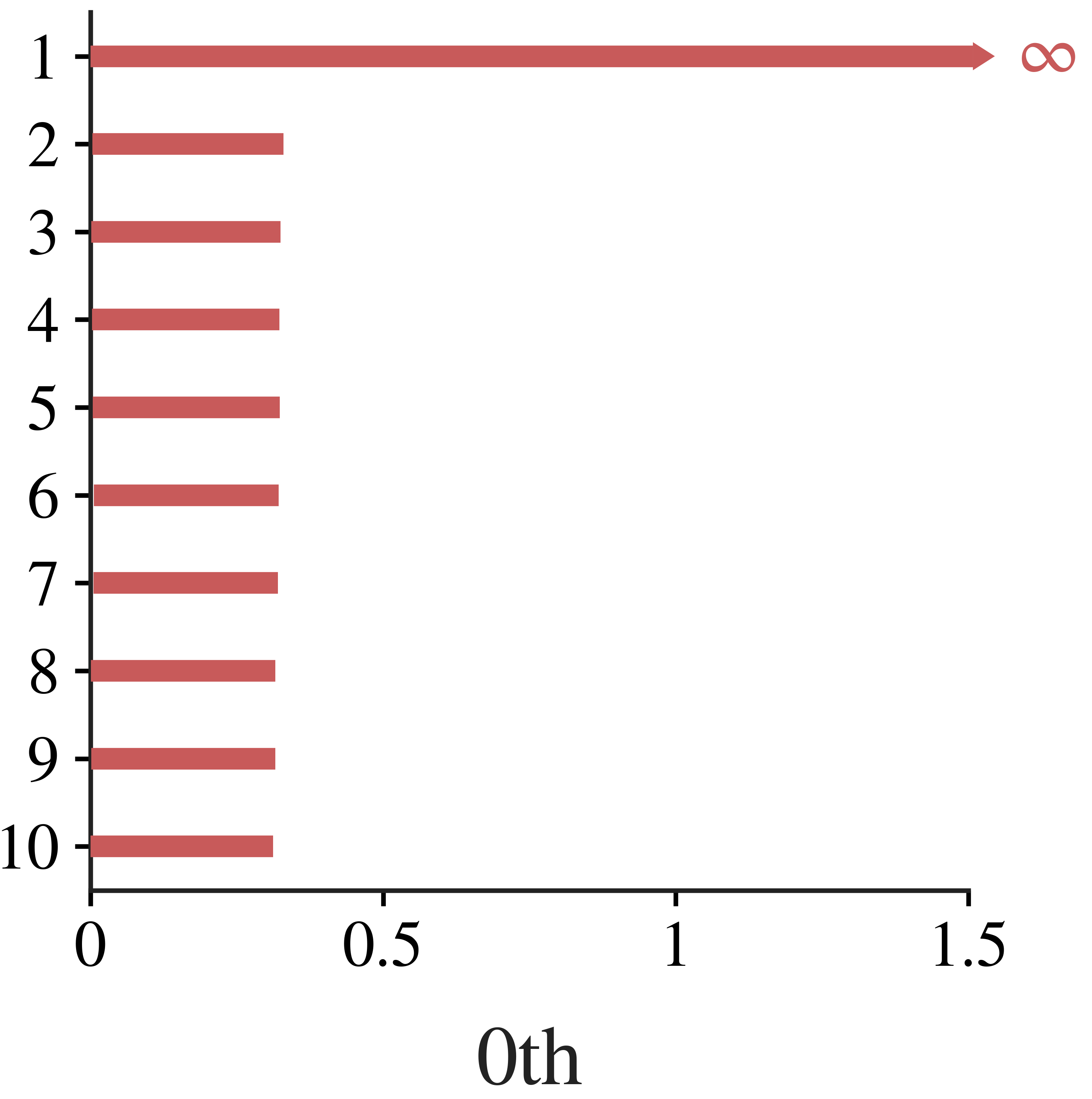}
            \caption{$H_0$}
            \label{fig:bunny-h0}
        \end{subfigure}
        \hfill
        \begin{subfigure}[b]{0.32\textwidth}
            \centering
            \includegraphics[width=\textwidth]{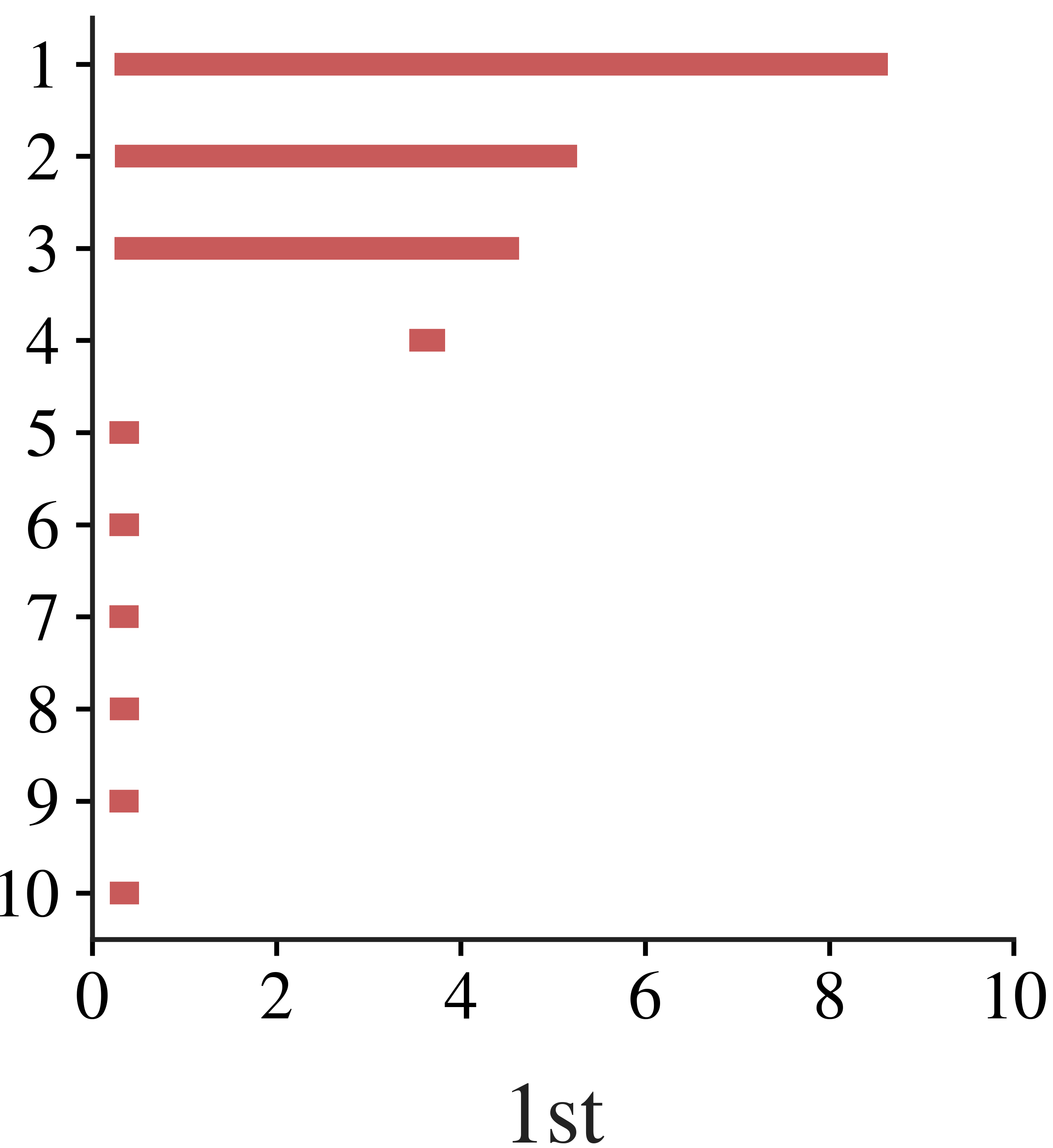}
            \caption{$H_1$}
            \label{fig:bunny-h1}
        \end{subfigure}
        \hfill
        \begin{subfigure}[b]{0.32\textwidth}
            \centering
            \includegraphics[width=\textwidth]{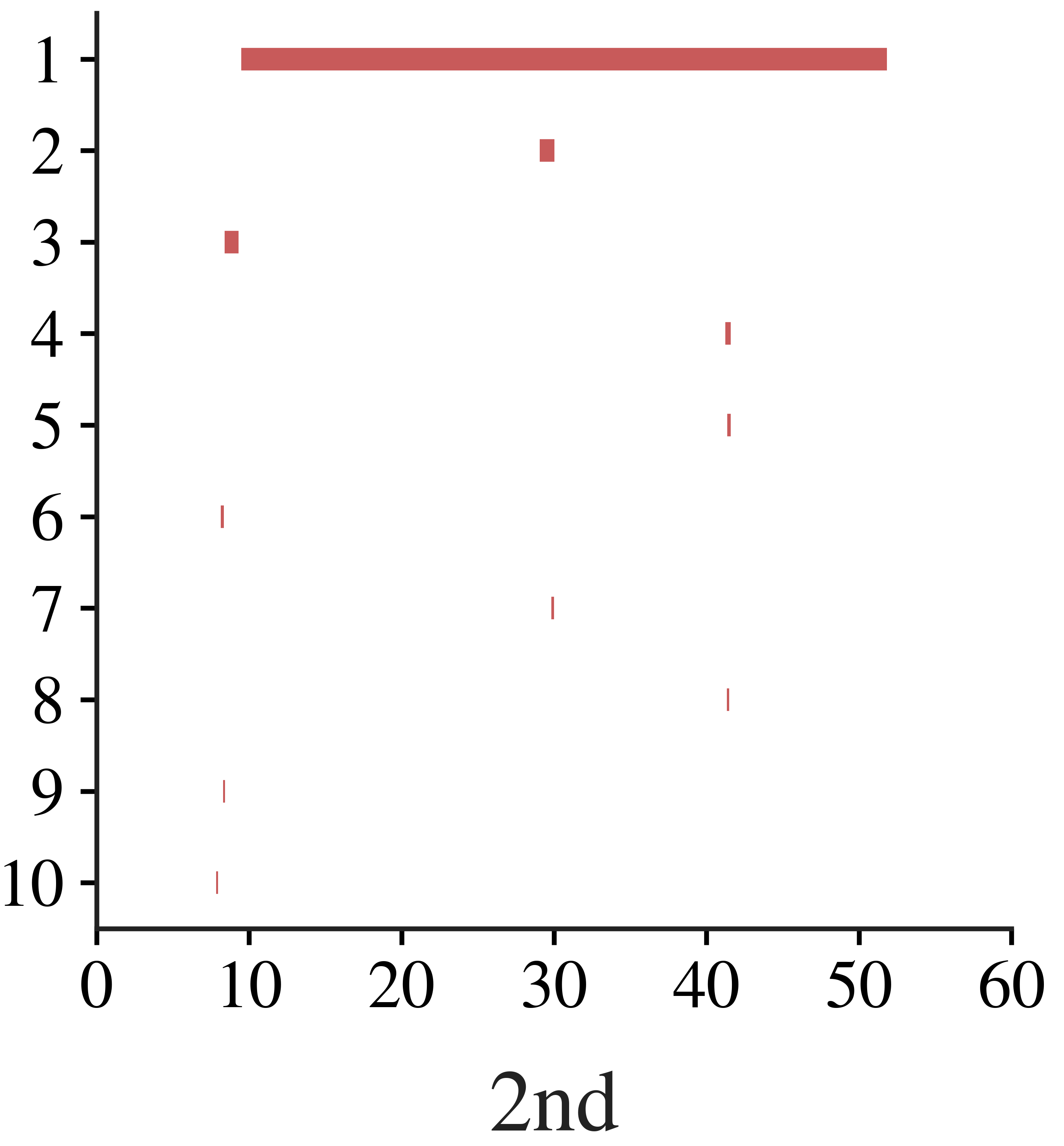}
            \caption{$H_2$}
            \label{fig:bunny-h2}
        \end{subfigure}
    }

\opt{TVCG}{
    \includegraphics[width=0.35\linewidth]{fig/bunny_H0_barcode}%
    \hfill
    \includegraphics[width=0.32\linewidth]{fig/bunny_H1_barcode}%
    \hfill
    \includegraphics[width=0.32\linewidth]{fig/bunny_H2_barcode}%
}
    \caption{Persistence barcodes of the Stanford bunny distance field. In each dimension, we take the longest 10 bars 
    and discard the shorter bars.}
    \label{fig:bunny-barcodes}
\end{figure}

\Cref{fig:bunny-barcodes} shows the barcodes 
for the distance field generated from Stanford bunny~\cite{turk1994zippered}
(\Cref{fig:bunnyVis}), 
where the longest interval (bar) in dimension 0 corresponds
to the single connected component of the mesh,
the longest bars in dimension 1 correspond to 
holes in the surface,
and the longest bar in dimension 2 
corresponds to the cavity enclosed by the surface.
We note that intervals in persistence barcodes can be equivalently
represented as points in the 2D plane, resulting in the \emph{persistence diagram}.
Both the barcode and diagram view of persistence are widely adopted in TDA.
In this paper, we always adopt the barcode view for consistency.

\para{Stability of persistence barcodes.}Persistence barcodes
enjoy an important theoretical property of stability.
To formalize this, we first define a distance between 
two barcodes $D_1$ and $D_2$, which can be simply treated
as multisets of real-value intervals.
A \emph{partial matching} between $D_1$ and $D_2$ is a perfect matching
between subsets of $D_1$ and $D_2$, with remaining intervals unmatched.
For two intervals $I=[b,d)$ and $I'=[b',d')$, define their distance as
\[
\dis_\infty(I,I'):=\max\{|b-b'|,|d-d'|\}.
\]
For an interval $I=[b,d)$, the cost of leaving $I$ unmatched is
defined as half of its length, $(d-b)/2$.
The \emph{cost} of a partial matching $\match$, 
denoted $\operatorname{cost}(\match)$, is the maximum of the following three terms
\[
\left\{
    \max_{(I,I')\in\match} \dis_\infty(I,I'),
    \max_{\substack{I=[b,d)\in D_1\\ I\text{ unmatched}}} 
    \frac{d-b}{2},
    \max_{\substack{I'=[b',d')\in D_2\\ I'\text{ unmatched}}} 
    \frac{d'-b'}{2}
\right\}.
\]
The \emph{bottleneck distance} between $D_1$ and $D_2$ is then
\[
\dB(D_1,D_2):=
\inf_{\match}\operatorname{cost}(\match),
\]
where the infimum is taken over all partial matchings between
$D_1$ and $D_2$.

We also use the $\ell^\infty$-distance for two functions $\fnx,\fny:\cx\to\Real$, defined as
$\Vert\fnx-\fny\Vert_\infty=\max_{\sx\in\cx}|\fnx(\sx)-\fny(\sx)|$.
We have the following stability theorem for persistence barcodes~\cite{cohen2007stability}.

\begin{theorem}[\hspace{0.001pt}\cite{cohen2007stability}]
\label{prop:sublvl-stability}
Let $p\geq 0$.
For any two  monotone functions $\fnx,\fny:\cx\to\Real$
on a cubical complex $\cx$, their barcodes satisfy
$\dB(\Pers_p(\fnx),\Pers_p(\fny))\leq\Vert \fnx-\fny\Vert_\infty$.
\end{theorem}

The above stability result has been widely used in TDA.
A generalization of bottleneck distance is the \emph{Wasserstein distance}. We refer to~\cite{cohen2010lipschitz,skraba2020wasserstein} for a detailed definition of Wasserstein distance and the relevant stability results for persistence barcodes.

\para{Homology.}
We briefly review basic notions of homology used in the paper
and refer to standard textbooks~\cite{hatcher2002algebraic,munkres2018elements}
for a detailed treatment of homology theory.
For simplicity,
we take coefficients in $\Zbb_2$ for homology
but note that our results apply to any field coefficients.
Let $\cx$ be a cubical complex.
The \emph{$p$-chain group} $\Chn_p(\cx)$ is
the power set of the set of all $p$-cells of $\cx$.
Each element of $\Chn_p(\cx)$ is called a \emph{$p$-chain}.
We also define the \emph{summation} of two $p$-chains
as the symmetric difference of the two sets.
The \emph{boundary} of a $p$-chain $\chn$, denoted $\del(\chn)$,  
is  the sum of the boundaries
of the cells of $\chn$.
Note that $\del(\chn)$ is a $(p-1)$-chain.
The \emph{$p$-cycle group} $\Zyc_p(\cx)$
is the subspace of $\Chn_p(\cx)$ consisting of 
$p$-chains whose boundaries are 0.
Each element of $\Zyc_p(\cx)$ is called a \emph{$p$-cycle}.
The \emph{$p$-boundary group} $\Bnd_p(\cx)$
is the subspace of $\Zyc_p(\cx)$ consisting of 
$p$-cycles that are boundaries of some $(p+1)$-chains.
Each element of $\Bnd_p(\cx)$ is called a \emph{$p$-boundary}.
The \emph{$p$-th homology group} 
$\Hm_p(\cx)$
is then defined as the quotient space $\Zyc_p(\cx)/\Bnd_p(\cx)$.

\section{Stability of barcodes}\label{sec:barcode-stability}

In this section, we present results regarding the impact of 
subsampling on persistence barcodes of scalar fields.
We first prove a theoretical bound (\Cref{thm:barc-bound}) on
the bottleneck distance between
barcodes of the original and subsampled datasets.
The bound depends on the Lipschitz constant of the 
corresponding function and the subsampling strides (see below for a detailed definition).
We then justify the necessity of the terms
in the theoretical bound.
While the theoretical result provides a bound for the worst-case
deviation during the subsampling,
we also conduct experiments in \Cref{sec:experiment-barc} showing
the topological loss that could occur in practice.

\begin{figure*}[tb!] 
    \centering 
    \opt{SoCG,arXiv}{\includegraphics[width=0.8\textwidth]{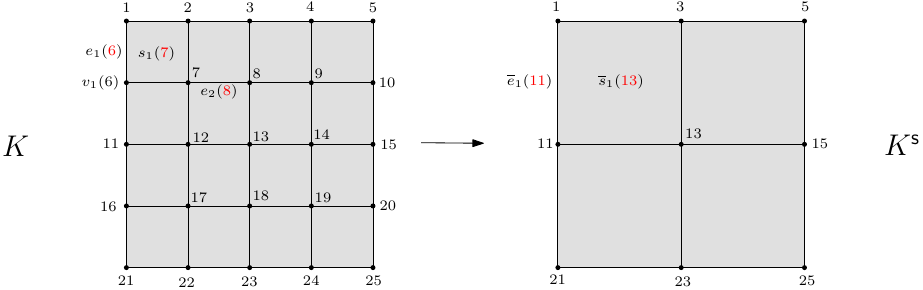}}
    \opt{TVCG}{\includegraphics[width=0.65\textwidth]{fig/K-Ks-scl.pdf}}
    \caption{A 2D cubical complex $\cx$  and the corresponding 
    $\cxs$ after subsampling.
    Derived function values of certain edges and squares, along with the value
    of $v_1$, are illustrated in parenthesis; values of vertices are in black
    while values of other cells are in red. Under the map $\cmap$, cells $e_1,v_1$ in $\cx$ correspond to
    $\bar{e}_1$ in $\cxs$ and $s_1,e_2$ in $\cx$ correspond to
    $\bar{s}_1$ in $\cxs$.} 
    \label{fig:K-Ks} 
\end{figure*}

For presenting the theoretical bound, 
consider a scalar field 
as a function $\fn:\cx\to\Real$
on a cubical complex $\cx$.
We assume that every two consecutive grid points of $\cx$ along an axis line have a uniform distance of $1$. Our result (\Cref{thm:barc-bound})
can be easily adapted to the more general case where the grid spacing may vary across different axes.
For ease of presentation, we  assume that the dataset is 3D, so that $\cx$ is a cubical 3-complex. The 2D case can be easily adapted from the 3D case (see \Cref{rmk:adapt-2d}).
Let $\rho_1, \rho_2, \rho_3$ denote the {subsampling strides}
along the three axes,
i.e.,
we take every $\rho_i$-th point along the $i$-th axis ($i=1,2,3$) starting
from the first point.
Formally, we take those points (vertices)
whose coordinates are of the form $(\rho_1i+1,\rho_2j+1,\rho_3k+1)$,
$i,j,k\in\{0,1,2,\ldots\}$.
Let $\cxs$ denote the cubical complex resulting from the subsampling 
and we consider the vertex set of $\cxs$
to be a subset of that of $\cx$.
For cells in other dimensions, 
we have, e.g., every $\rho_1\times\rho_2\times\rho_3$ cubes of $\cx$
form a single cube in $\cxs$.
\Cref{fig:K-Ks} provides an example in 2D, where a $5\times 5$ grid
is subsampled into a $3\times 3$ grid, with $\rho_1=\rho_2=2$.
Let $\fns:\cxs\to\Real$ denote the function 
for the subsampled  dataset, where $\fns(u)=\fn(u)$
for any vertex $u\in\cxs$ and values on other cells
are induced.

To prove \Cref{thm:barc-bound},
we define a map $\cmap: \cx\to\cxs$,
such that for any $\sx\in\cx$, $\cmap(\sx)$ is the
unique cell in $\cxs$ satisfying
$\inte(\sx)\subseteq\inte(\cmap(\sx))$.
We also define a function $\fnb:\cx\to\Real$ such that for any $\sx\in\cx$, $\fnb(\sx)=\fns(\cmap(\sx))$.
As seen later,  $\fnb$ serves as a ``bridge'' between $\fn$ and $\fns$ for our proof.
Specifically, we will show that barcodes 
of $\fns$ and $\fnb$ are the same (\Cref{prop:fbar-same-fns}),
which is a critical fact for proving \Cref{thm:barc-bound}.
Below, we first establish a basic property of $\fnb$.

 \begin{figure}[tb!] 
    \centering 
    \opt{SoCG,arXiv}{\includegraphics[width=0.5\textwidth]{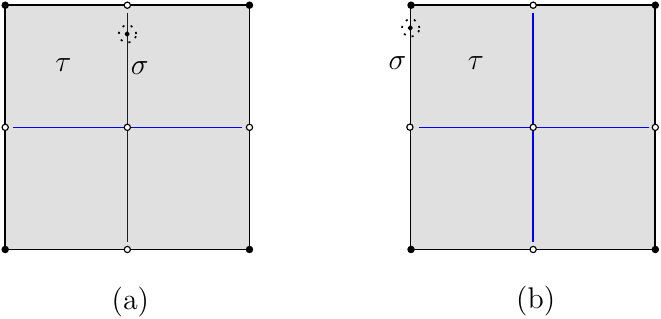}} 
    \opt{TVCG}{\includegraphics[width=0.32\textwidth]{fig/mapped-cell.pdf}}
    \caption{Illustrations for the proof of \Cref{prop:monotone}. (a) Case $\dim(\sx)<\dim(\bar{\sx})$: 
    $\sx$ is the upper half of the central vertical edge, $\sxy$ is the small square at the top left, and $\bar{\sx},\bar{\sxy}$ are the larger square.
    (b) Case $\dim(\sx)=\dim(\bar{\sx})$: 
    $\sx$ is the upper half of the left vertical edge,
    $\bar{\sx}$ is the entire left vertical edge,
    $\sxy$ is the small square at the top left, 
    and $\bar{\sxy}$ is the larger square.}
    \label{fig:mapped-cell} 
\end{figure}

\begin{proposition}\label{prop:monotone}
The function $\fnb$ is monotone.
\end{proposition}
\begin{proof}
We only need to show that whenever $\sx$ is a  facet of $\sxy$, $\fnb(\sx)\leq\fnb(\sxy)$.
Let $\bar{\sx}:=\cmap(\sx)$ and $\bar{\sxy}:=\cmap(\sxy)$.
Note that we must have $\dim(\sx)\leq\dim(\bar{\sx})$
(and similarly $\dim(\sxy)\leq\dim(\bar{\sxy})$)
because otherwise $\inte(\bar{\sx})$ cannot contain
$\inte({\sx})$. We have the following cases.
\begin{itemize}
    \item 

Suppose that $\dim(\sx)<\dim(\bar{\sx})$.
Let $p=\dim(\bar{\sx})$, and consider a small open $p$-ball $B$ around
 an interior point of $|\sx|$ such that $B\subseteq\inte(\bar{\sx})$;
see \Cref{fig:mapped-cell}a for an example.
Since $\dim(\sx)<p$, 
we have that 
$B$ must intersect $\inte(\sxy)$
so that $\inte(\sxy)$ also intersects $\inte(\bar{\sx})$.
We then have $\inte(\sxy)\subseteq\inte(\bar{\sx})$,
meaning that $\bar{\sx}=\bar{\sxy}$
by the definition of $\cmap$.
Hence, $\fnb(\sx)=\fns(\bar{\sx})=\fns(\bar{\sxy})=\fnb(\sxy)$.

\item
Now suppose that $\dim(\sx)=\dim(\bar{\sx})$.
We have $\dim(\bar{\sx})=\dim(\sx)<\dim(\sxy)\leq\dim(\bar{\sxy})$.
Let $p=\dim(\bar{\sxy})$,
and consider an arbitrarily small open $p$-ball $B$ around
a point $x\in\inte(\sx)\subseteq\inte(\bar{\sx})$.
Since $p>\dim(\sx)$, $B$ must intersect $\inte(\sxy)$
and hence also intersects $\inte(\bar{\sxy})$; see \Cref{fig:mapped-cell}b for an example.
This means that $x\in\inte(\bar{\sx})$ is a \emph{limit point}~\cite{munkres_topology_2018}
of $\inte(\bar{\sxy})$, and hence $\bar{\sx}$ must be a face of $\bar{\sxy}$.
We then have 
$\fnb(\sx)=\fns(\bar{\sx})\leq\fns(\bar{\sxy})=\fnb(\sxy)$.
\qedhere\opt{TVCG}{\hfill\IEEEQEDhere}
\end{itemize}
\end{proof}

From now on, we denote each complex in $\SL(\fns)$
corresponding to the value $\aG$ as $\cxs_\aG$
and each complex in $\SL(\fnb)$ as $\bar{\cx}_\aG$.

\begin{proposition}\label{prop:barcx-eq-cmap-inv-cxs}
For any $\aG\in\Real$, $\bar{\cx}_\aG=\cmap^{-1}(\cxs_\aG)$.
\end{proposition}
\begin{proof}
For any $\sx\in\bar{\cx}_\aG$, $\fns(\cmap(\sx))=\fnb(\sx)\leq\aG$.
Hence, $\cmap(\sx)\in\cxs_\aG$, meaning that 
$\sx\in\cmap^{-1}(\cxs_\aG)$.
On the other hand,
for any $\sx\in\cmap^{-1}(\cxs_\aG)$,
$\cmap(\sx)\in\cxs_\aG$,
and so $\fnb(\sx)=\fns(\cmap(\sx))\leq\aG$.
Hence, $\sx\in\bar{\cx}_\aG$.
\end{proof}

\begin{proposition}\label{prop:fbar-same-fns}
$\Pers_p(\fns)=\Pers_p(\fnb)$ for any $p$.
\end{proposition}
\begin{proof}
By \Cref{prop:barcx-eq-cmap-inv-cxs},
for each $\aG$, 
we have that
$\bar{\cx}_\aG$ is indeed a ``refinement'' of 
$\cxs_\aG$ by replacing each ``bigger'' cell $\hat{\sx}$ of $\cxs_\aG$
by the ``smaller'' cells of $\bar{\cx}_\aG$ contained in $\hat{\sx}$.
Hence, their underlying spaces are the same, that is,
$|\bar{\cx}_\aG|=|\cxs_\aG|$.
Topologically, the two filtrations 
$\SL(\fns)$ and $\SL(\fnb)$ are equivalent. 
Hence, $\Pers_p(\fns)=\Pers_p(\fnb)$.
\end{proof}

\begin{theorem}\label{thm:barc-bound}
Let $\kG$ be the Lipschitz constant of $\fn$.
For any $p\geq 0$,
the following holds for the bottleneck distance
between $p$-th barcodes of the original and subsampled
scalar fields:
\[\dB(\Pers_p(\fn),\Pers_p(\fns))\leq \kG\sqrt{\rho_1^2+\rho_2^2+\rho_3^2}.\]
\end{theorem}
\begin{remark}\label{rmk:adapt-2d}
The above bound is for the case when $\cx$ is a cubical 3-complex. 
When $\cx$ is a cubical 2-complex, the bound becomes
$\dB(\Pers_p(\fn),\Pers_p(\fns))\leq \kG\sqrt{\rho_1^2+\rho_2^2}$.
\end{remark}
\begin{proof}
By \Cref{prop:fbar-same-fns}, we only need to show
\[\dB(\Pers(\fn),\Pers(\fnb))\leq \kG\sqrt{\rho_1^2+\rho_2^2+\rho_3^2},\]
which, by \Cref{prop:sublvl-stability}, is to show 
\begin{equation}\label{eqn:linf-norm-leq-kG-sqrt}
\Vert \fn-\fnb\Vert_\infty\leq \kG\sqrt{\rho_1^2+\rho_2^2+\rho_3^2}.
\end{equation}

For any cell $\sx\in\cx$,
let $u\in\sx$ be the vertex such that $\fn(\sx)=\fn(u)$.
Moreover, let $\bar{\sx}:=\cmap(\sx)$ and $v\in\bar{\sx}$ 
be the vertex such that $\fns(\bar{\sx})=\fns(v)$.
We have
$\fnb(\sx)=\fns(\bar{\sx})=\fns(v)=\fn(v)$.
Since $|\sx|\subseteq|\bar{\sx}|$,
we have that $u,v$ are both in $|\bar{\sx}|$,
and hence $\dis(u,v)\leq\sqrt{\rho_1^2+\rho_2^2+\rho_3^2}$
because the side lengths of $\bar{\sx}$ are bounded by 
$\rho_1$, $\rho_2$, and $\rho_3$.
Then, since 
$\fn$ is 
$\kG$-Lipschitz, we have 
$|\fn(\sx)-\fnb(\sx)|=|\fn(u)-\fn(v)|\leq\kG\sqrt{\rho_1^2+\rho_2^2+\rho_3^2}$.
\end{proof}

As mentioned,
the $q$-th Wasserstein distance $\dW{q}$
is a generalization of the bottleneck distance $\dB$.
Specifically, we have $\dW{\infty}=\dB$.
By the Wasserstein stability of persistence barcodes~\cite{cohen2010lipschitz,skraba2020wasserstein},
\Cref{coro:Wasserstein-one,coro:Wasserstein-two}
follow from \Cref{thm:barc-bound} (more specifically, \Cref{eqn:linf-norm-leq-kG-sqrt}).

\begin{corollary}[Based on~\cite{cohen2010lipschitz}]\label{coro:Wasserstein-one}
Let $p\geq 0$.
There exist constants $\chi$
and $C$, depending on $\cx$ and $\kG$,
s.t.\ the $q$-th Wasserstein distance between
the corresponding persistence barcodes satisfy
\[
\dW{q}(\Pers_p(\fn),\Pers_p(\fns)) \leq C \cdot \left(\kG\sqrt{\rho_1^2+\rho_2^2+\rho_3^2}\right)^{1-\frac{k}{q}}
\]
for every $q \geq \chi$.
\end{corollary}

\begin{corollary}[Based on~\cite{skraba2020wasserstein}]\label{coro:Wasserstein-two}
Let $p\geq 0$ and $N$ be the number 
of $p$- and $(p+1)$-cells of $\cx$.
The $q$-th Wasserstein distance between
the corresponding persistence barcodes satisfy
\[
\dW{q}\bigl(\Pers_p(\fn),\Pers_p(\fns))
\leq N^{1/q}\kG\sqrt{\rho_1^2+\rho_2^2+\rho_3^2}.
\]
\end{corollary}

\begin{figure}[tb!] 
    \centering 
    \opt{SoCG,arXiv}{\includegraphics[width=0.4\textwidth]{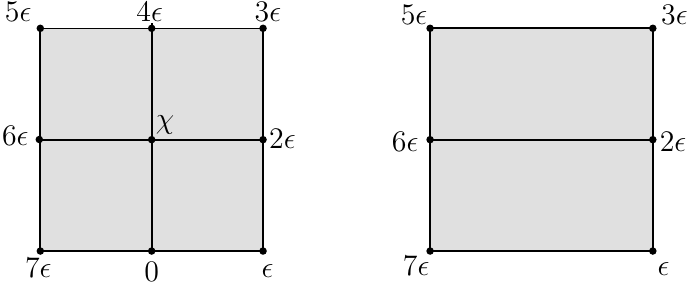}} 
    \opt{TVCG}{\includegraphics[width=0.37\textwidth]{fig/kappa-necessity.pdf}} 
    \caption{A toy example where the bottleneck distance between the 1st barcodes
    before and after the subsampling corresponds to the Lipschitz constant.}
    \label{fig:kappa-necessity} 
\end{figure}

\para{Necessity of Lipschitz constant in the bound.}
The bound given in \Cref{thm:barc-bound} on 
the bottleneck distance 
depends on the subsampling strides $\rho_1,\rho_2,\rho_3$ and 
the Lipschitz constant $\kG$ of $\fn$.
The dependence on  $\rho_1,\rho_2,\rho_3$ follows from the fact that
the larger  $\rho_1,\rho_2,\rho_3$ are,
the more information is lost.
We provide evidence that the dependence on $\kG$
is also necessary. Consider a toy example 
in \Cref{fig:kappa-necessity},
where the original function $\fn$ is shown on the left,
with function values marked beside the vertices.
We let $\eG$ be arbitrarily small
and $\chi$ be much larger than $\eG$.
Since two consecutive grid points along an axis have a distance of $1$,
we have $\kG=\chi$.
We have that $\Pers_0(\fn)=\{[0,+\infty)\}$
and $\Pers_1(\fn)=\{[7\eG,\chi)\}$.
We then subsample the dataset with $\rho_1=2$ along the horizontal
axis and  $\rho_2=1$ along the vertical axis.
The resulting subsampled dataset is shown on the right in \Cref{fig:kappa-necessity}.
We have that $\Pers_0(\fns)=\{[0,+\infty)\}$
and $\Pers_1(\fns)=\emptyset$.
Hence, $\dB(\Pers_1(\fn),\Pers_1(\fns))=(\chi-7\eG)/2\approx \kG/2$
because $\eG$ is arbitrarily small and $\kG=\chi$.
Here, $\dB(\Pers_1(\fn),\Pers_1(\fns))$ has a direct correspondence to $\kG$.
While the above is a simple toy example, we note that
for datasets arising in practice, a large $\kG$ can make 
the function vary greatly within a small region.
Such variations 
can create long bars in the barcode.
However, with  subsampling, the long bars arising in the small region
can be missing.

\subsection{Experiments}\label{sec:experiment-barc}

    To complement our theoretical study,
    we conduct experiments comparing the theoretical bounds to 
    the actual bottleneck distances computed from various scalar fields. 
    All experiments were conducted on 
    workstations with dual Intel Xeon 6737P processors (64 cores in total), NVIDIA A100 GPUs and 480 GB of RAM. 
    We use Python and CUDA as programming languages and the GUDHI~\cite{gudhi:urm}, PyVista~\cite{sullivan2019pyvista} (based on VTK), and ParaView libraries~\cite{ahrens2005paraview} for various subroutines. 
    
    Our experiments consist of two parts: 
    (1) 
    using the same subsampling stride 
    across various datasets with different $\kappa$ (Lipschitz constant), and
    (2) 
    using different subsampling strides on the same dataset. 
    In all experiments,
    we measured the bottleneck distances (which is the maximum bottleneck distance for the  0th, 1st, and 2nd persistence barcodes)
    between the original and subsampled scalar fields,
    and compared them to the theoretical bound in \Cref{thm:barc-bound}.
    All datasets are 3D and
    we use the same stride along each axis during the subsampling.
    
    Our experiments show that increasing the Lipschitz constant or the subsampling strides
    could both cause the bottleneck distance to increase accordingly, which is consistent with 
    \Cref{thm:barc-bound}.
    Meanwhile,
    the actual bottleneck distances measured are typically smaller than the worst-case theoretical bounds. 
    This is not surprising as a bound focusing on worst-case behaviors can often be more pessimistic than what could actually occur on average.

	 \para{Topological loss on datasets with varying $\kappa$.}  
    We conduct  experiments using (1) multiple datasets of the same nature subsampled from the same original dataset
    and (2) real-world datasets with varying $\kappa$.

	\begin{enumerate}

		\item \textit{Magnetic reconnection dataset}: 
        The experiment is conducted on the Magnetic reconnection dataset\cite{magnetic_reconnection} (\Cref{fig:magnetic}), with a two-step subsampling procedure:
        \begin{enumerate}
            \item We generate 5 \emph{base} datasets of the same size ($102^3$)
            by subsampling the original Magnetic reconnection dataset ($512^3$) with different strides.
        For example, with a stride of $4$, we subsample a $408^3$ region
        of the original dataset into a $102^3$ dataset.
        Notice that subsampling in this step is only to obtain
        synthesized datasets of the same nature (because they come from the same original dataset)
        but with varying $\kappa$. The topological loss is not measured in this step.
        \item The base datasets obtained in the previous step are subsampled with the same stride of 3.
        We then compute the bottleneck distances between the barcodes
        before and after the subsampling of this step.
        \Cref{fig:10croppedBottleneckDistance} 
        shows the bottleneck distances and theoretical bounds across these base datasets,
        where $x$-axis indicates the $\kappa$ values of the base datasets.
        \end{enumerate}

\opt{SoCG,arXiv}{
    \begin{figure}[thbp!]
        \centering
        \begin{subfigure}[b]{0.48\textwidth}
            \centering
            \includegraphics[width=\linewidth]{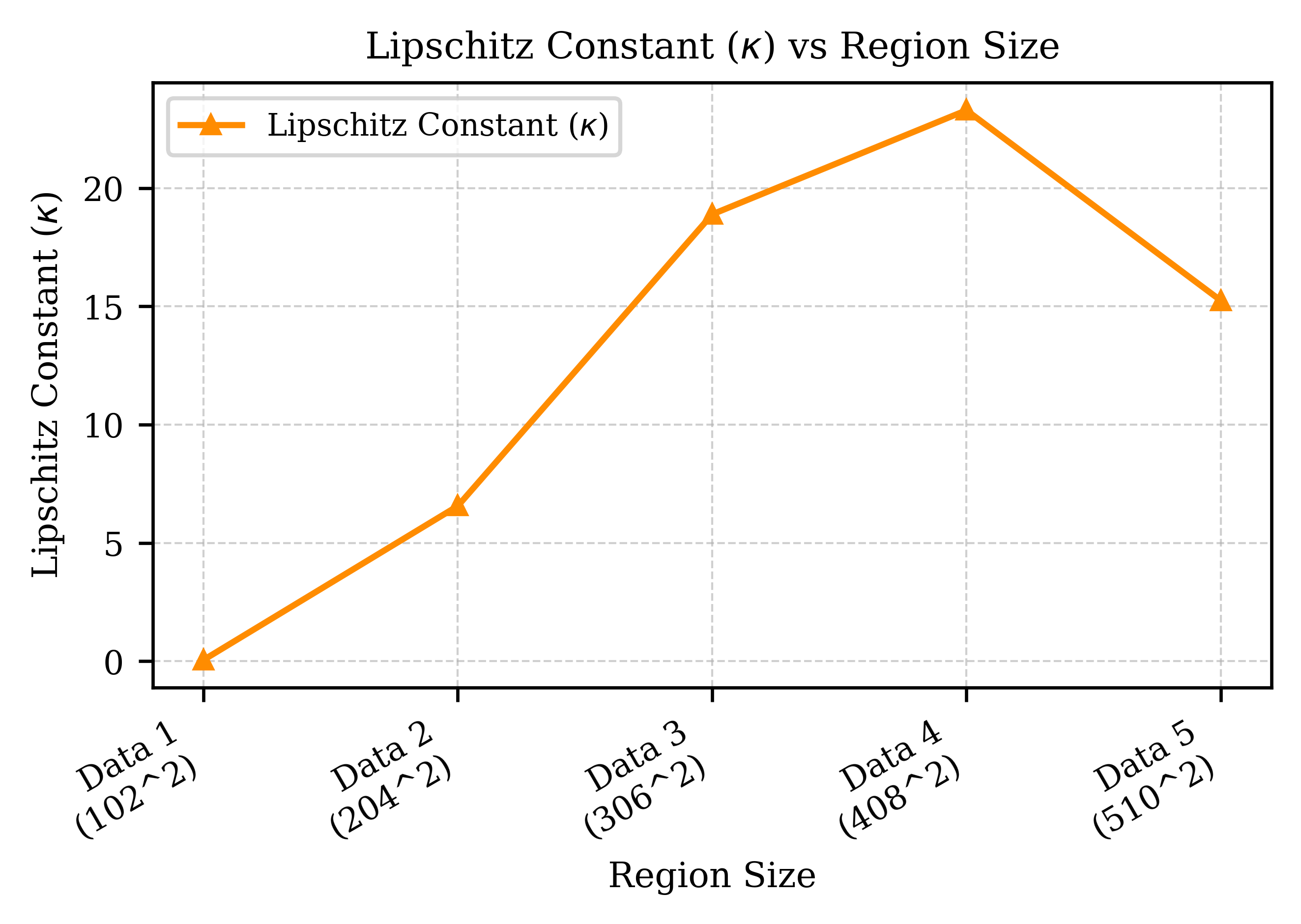}
            \caption{}
            \label{fig:10croppedLipschitz}
        \end{subfigure}
        \hfill
        \begin{subfigure}[b]{0.48\textwidth}
            \centering
            \includegraphics[width=\linewidth]{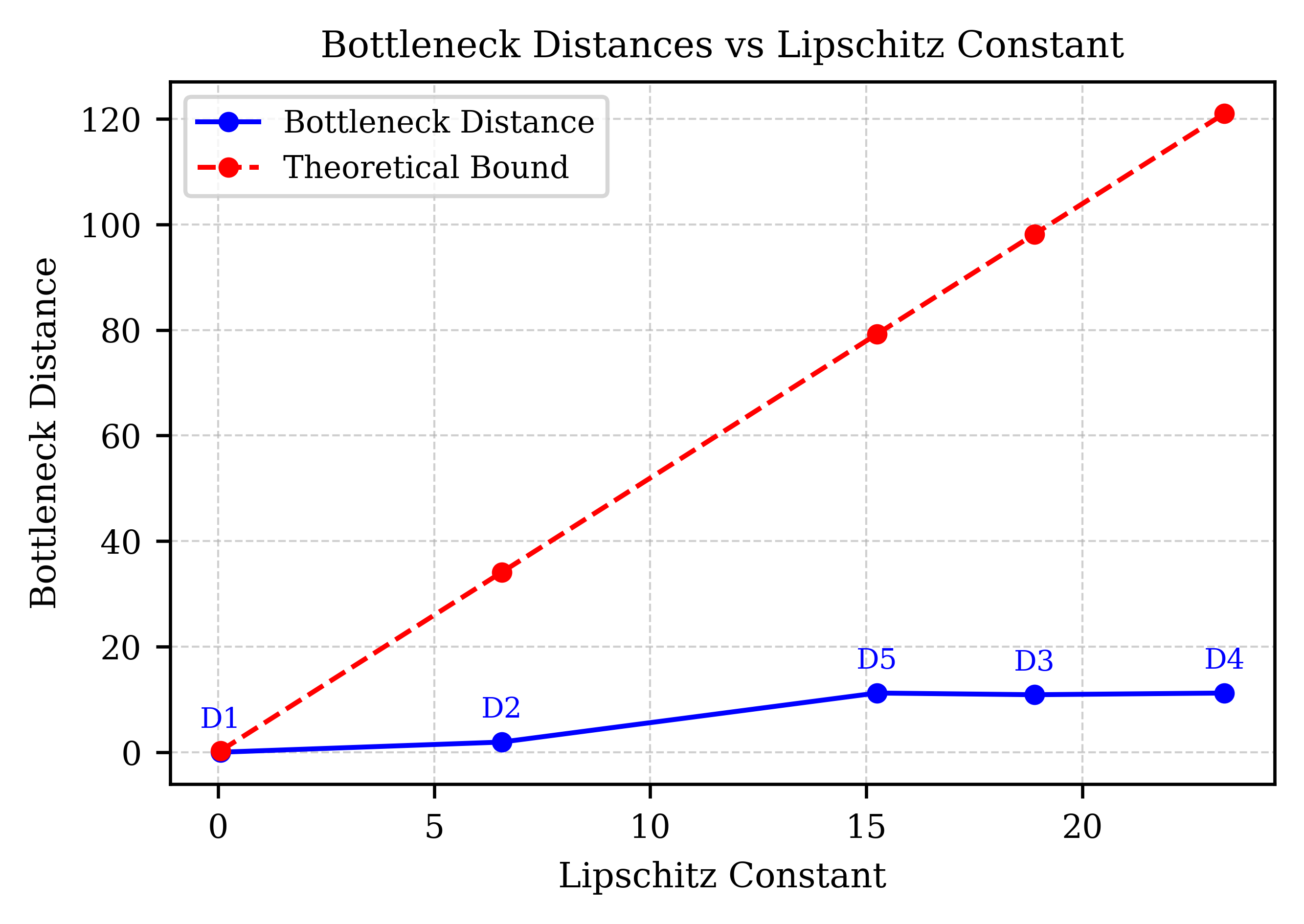}
            \caption{}
            \label{fig:10croppedBottleneckDistance}
        \end{subfigure}
        \caption{Left: $\kappa$ values of the 5 base datasets obtained from Magnetic reconnection. Right: Bottleneck distances and theoretical bounds of the 5 base datasets for Magnetic reconnection.}
    \end{figure}
}

\opt{TVCG}{
    \begin{figure}[tbp!] 
        \centering 
        
        \includegraphics[width=0.38\textwidth]{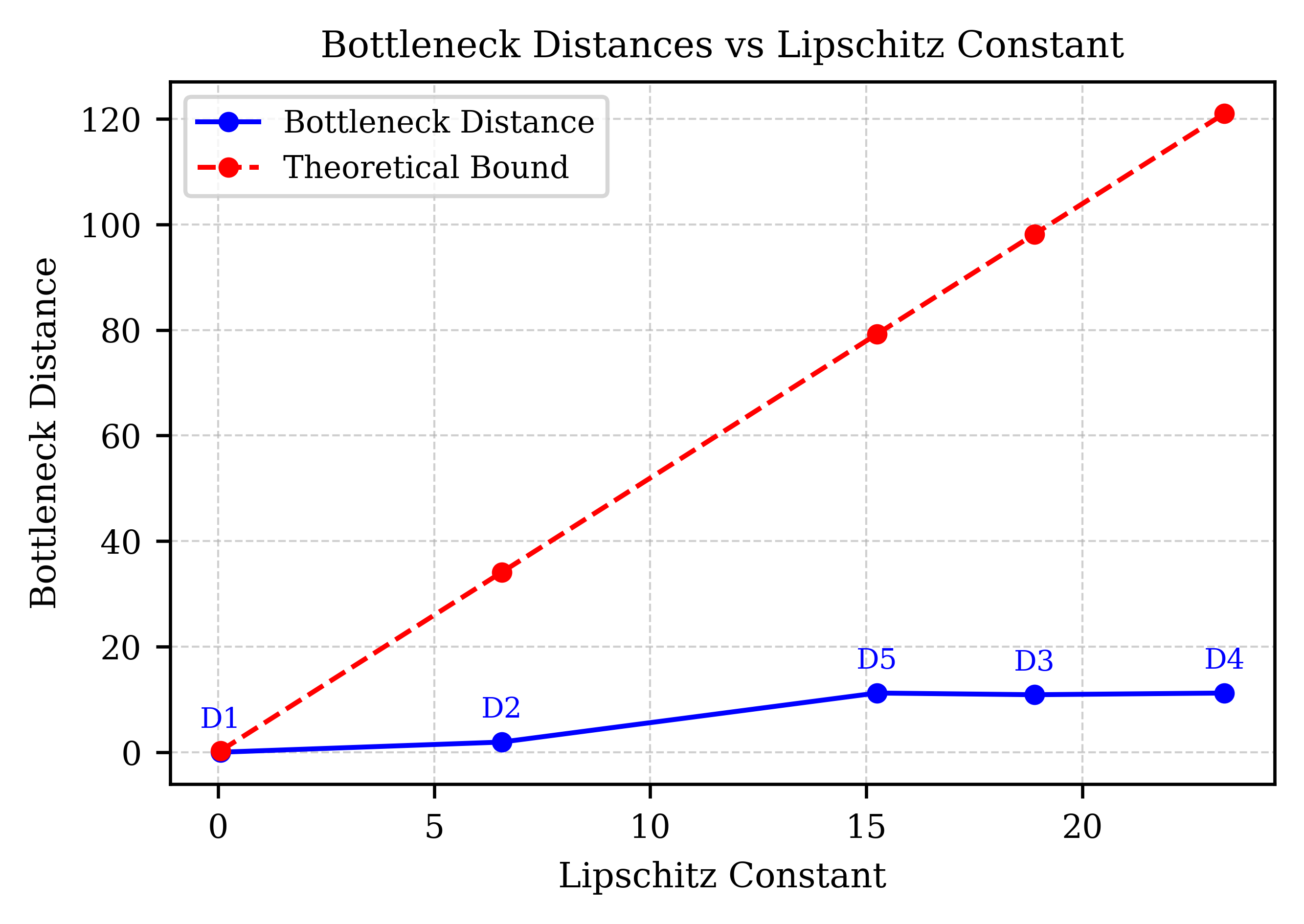} 
        \caption{Bottleneck distances and theoretical bounds of the 5 base datasets for Magnetic reconnection.}
        \label{fig:10croppedBottleneckDistance} 
    \end{figure}		 
}

	\begin{figure}[tbp!] 
        \centering 
        \opt{SoCG,arXiv}{\includegraphics[width=0.48\textwidth]{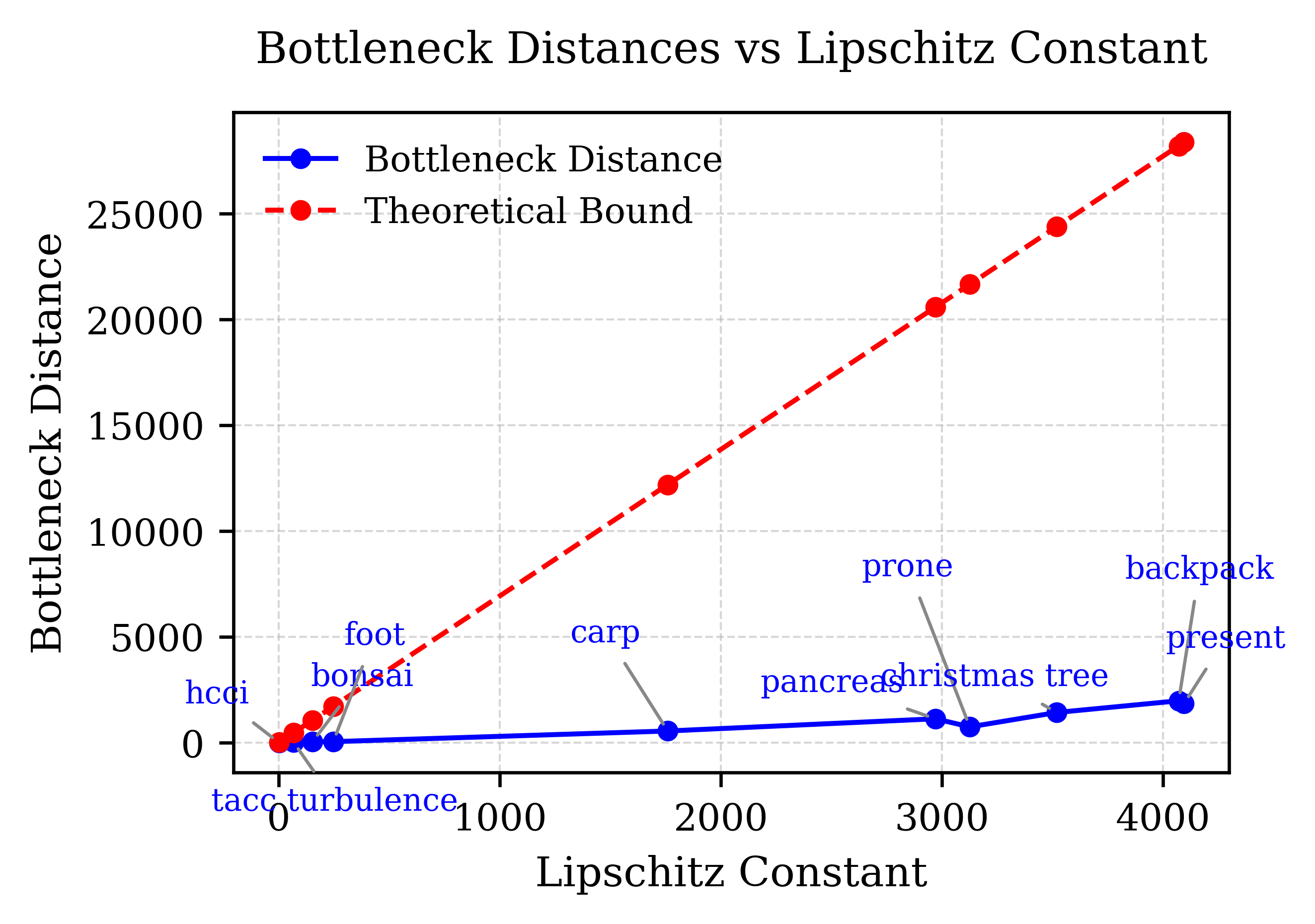}}
        \opt{TVCG}{\includegraphics[width=0.38\textwidth]{fig/10datasets}}
        \caption{Bottleneck distances and theoretical bounds for 10 real-world datasets with varying $\kG$.}
        \label{fig:10datasets} 
    \end{figure}

    \item \textit{Real-world datasets}: 
    We take a variety of 3D real-world datasets with different $\kappa$ values (HCCI\cite{hcci_oh}, TACC Turbulence\cite{IsotropicTurbulence}, Bonsai\cite{Bonsai}, Foot\cite{Foot}, Carp\cite{CarpDataset}, Pancreas\cite{roth2015deeporgan}, Christmas Tree\cite{christmas_tree}, Christmas present\cite{ChristmasPresent}, Prone\cite{ColonProne} and Backpack\cite{BackpackScan}).
    See \Cref{fig:10datasets} for results.

	\end{enumerate}

\begin{figure}[tbp!]
    \centering

    \opt{SoCG,arXiv}{
        \begin{subfigure}[b]{0.35\textwidth}
            \centering
            \includegraphics[width=\textwidth]{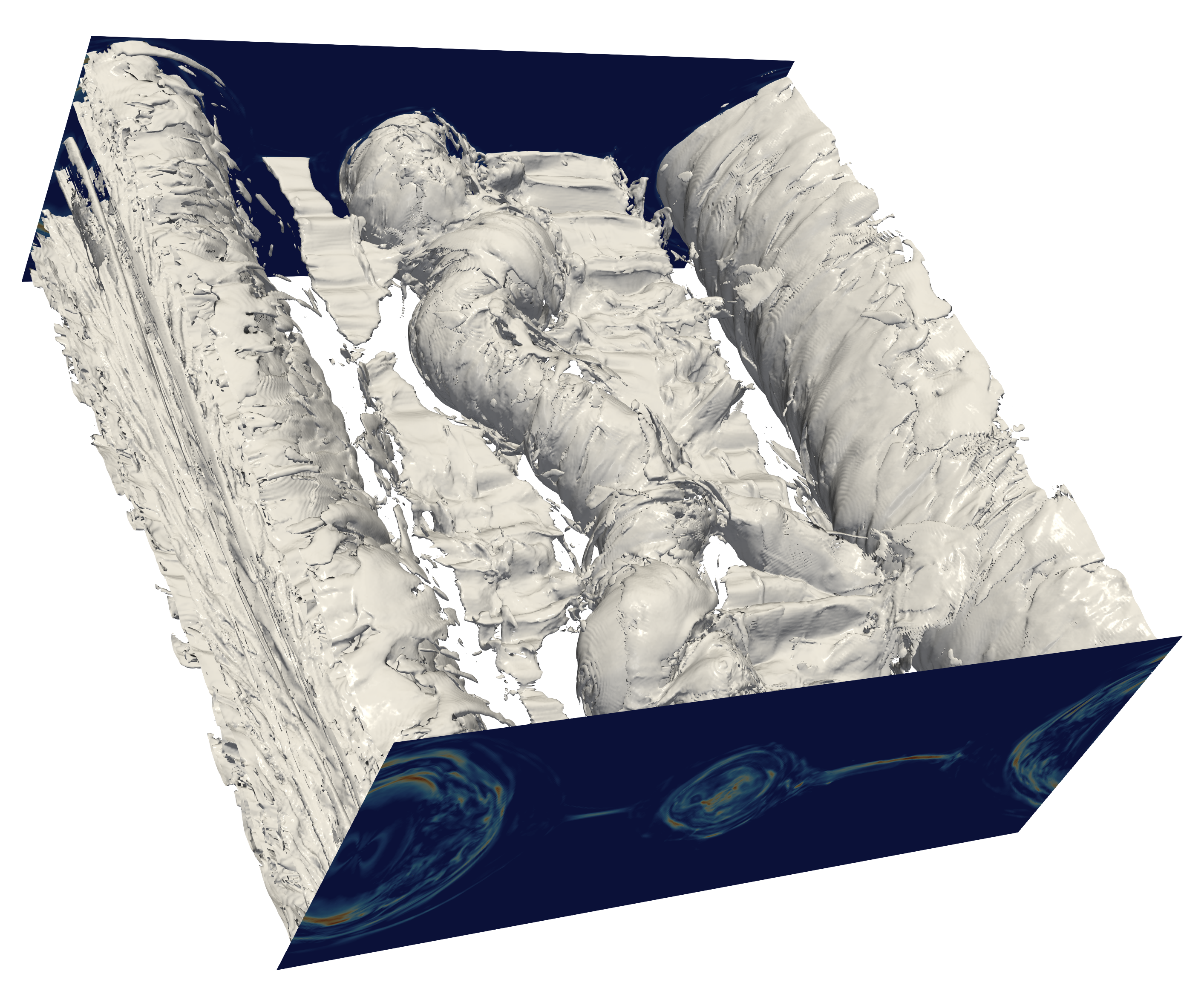}
         \caption{}
         \label{fig:magnetic}
        \end{subfigure}
        \hfill
        \begin{subfigure}[b]{0.48\textwidth}
            \centering
            \includegraphics[width=\textwidth]{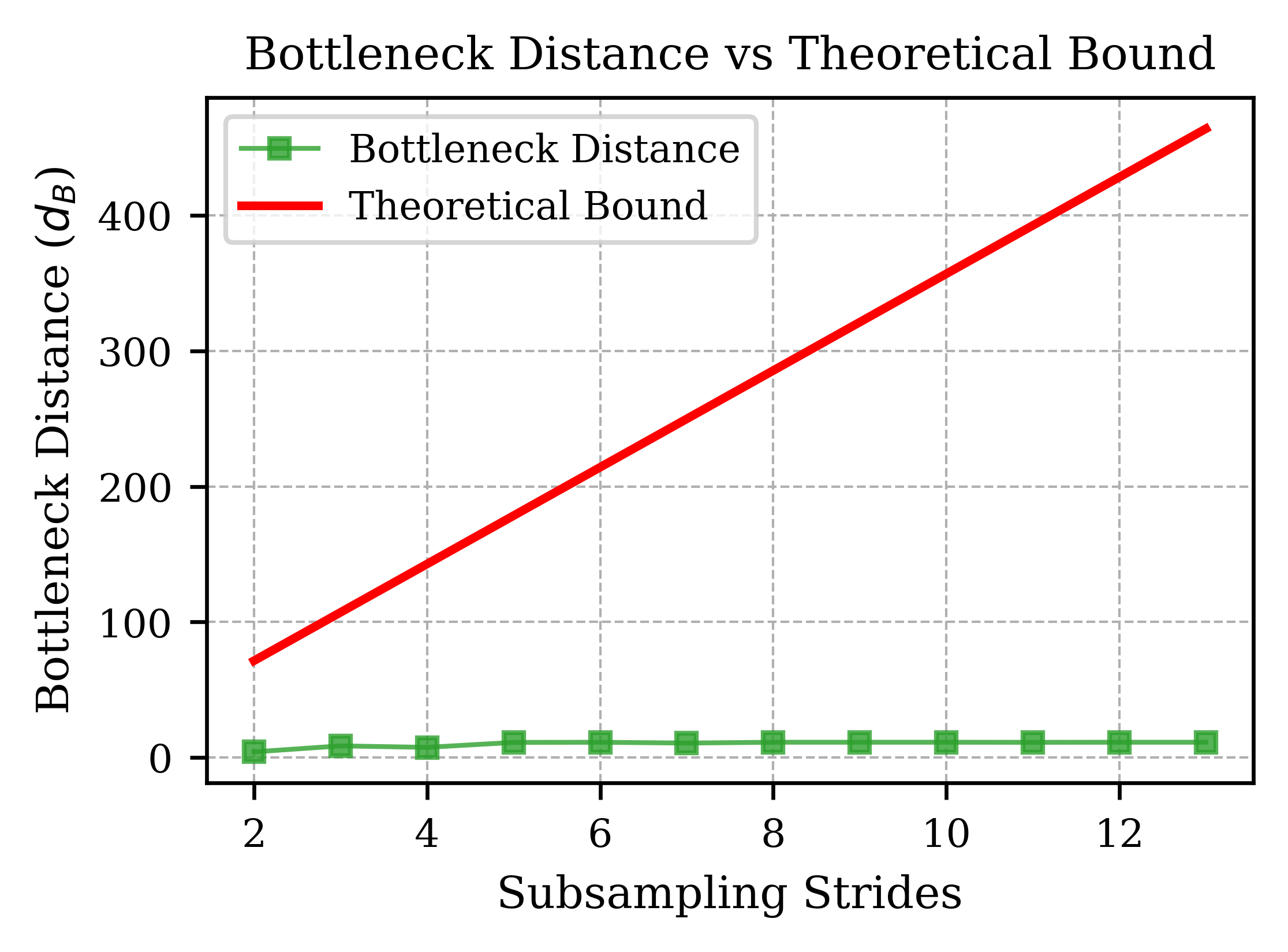}
        \caption{}
        \label{fig:magneticbd}
        \end{subfigure}
    }
    
    \opt{TVCG}{
        
        \subfloat[\label{fig:magnetic}]{%
            \includegraphics[width=0.18\textwidth]{fig/magneticview}%
        }%
        \hfill
        \subfloat[\label{fig:magneticbd}]{%
            \includegraphics[width=0.3\textwidth]{fig/magneticbd}%
        }%
    }

    \caption{Left: Isosurface extracted from Magnetic Reconnection dataset ($512^3$) at a value of 1.2. Right: Bottleneck distances and theoretical bounds for Magnetic reconnection.}
    \label{fig:magnetic-all}
\end{figure}

\begin{figure}[tb!]
    \centering
    
    \opt{SoCG,arXiv}{
        \begin{subfigure}[c]{0.3\textwidth}
            \centering
            \includegraphics[width=\textwidth]{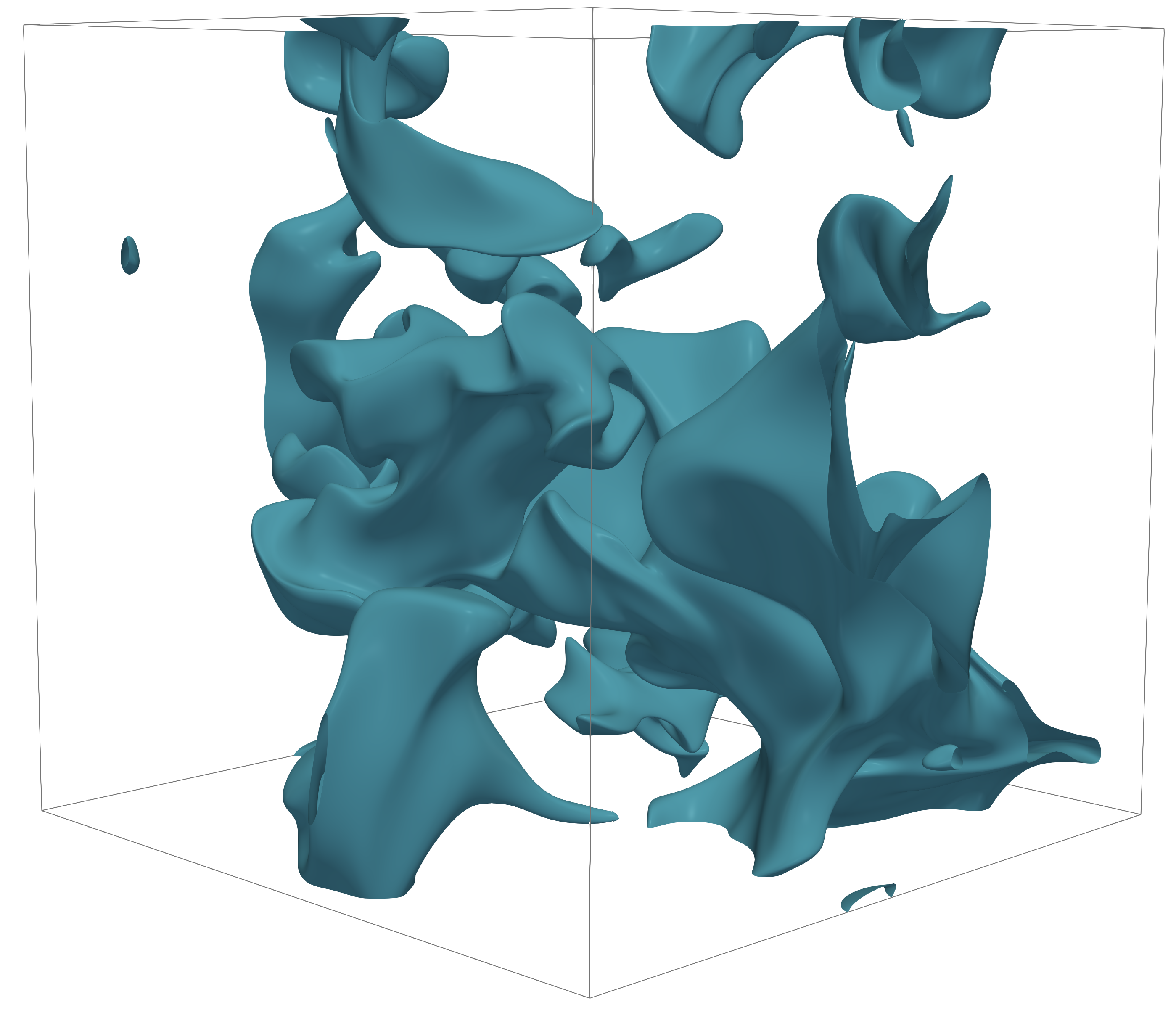}
            \caption{}
            \label{fig:hcci}
        \end{subfigure}
        \hfill
        \begin{subfigure}[c]{0.48\textwidth}
            \centering
            \includegraphics[width=\textwidth]{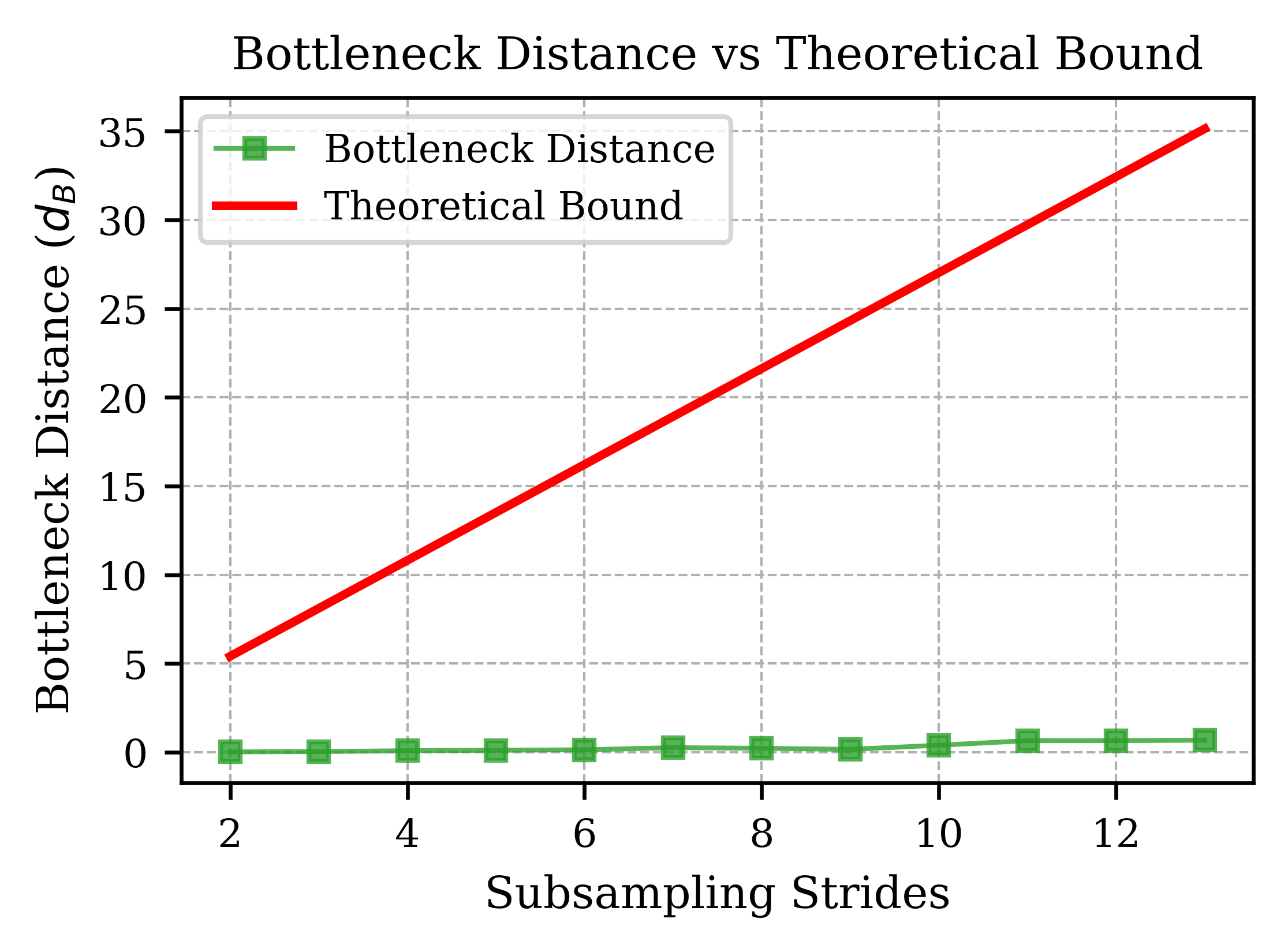}
            \caption{}
            \label{fig:hccibd}
        \end{subfigure}
    }
    
    \opt{TVCG}{
        \subfloat[\label{fig:hcci}]{\includegraphics[width=0.18\textwidth]{fig/hcciview}}
        \hfill
        \subfloat[\label{fig:hccibd}]{\includegraphics[width=0.3\textwidth]{fig/BottleneckDistancehcci}}
    }

    \caption{Left: Isosurface extracted from the HCCI dataset ($560^3$) at a value of 0.05. Right: Bottleneck distances and theoretical bounds for HCCI.}
\end{figure}

	\para{Topological loss on same datasets with varying strides.} We take several  real-world and synthesized datasets.

	\begin{itemize}

         \item \textit{Real-world datasets}: We experiment on two datasets, Magnetic reconnection ($512^3$)~\cite{magnetic_reconnection} and Homogeneous charge compression ignition (HCCI; $560^3$)~\cite{hcci_oh}, shown in \Cref{fig:magnetic} and \Cref{fig:hcci} respectively. 
         Both datasets are subsampled $12$ times with strides ranging from $2$ to $13$. 
         The bottleneck distances are shown as green lines in \Cref{fig:magneticbd,fig:hccibd}, alongside the theoretical bounds in red.

\begin{figure}[tb!]
    \centering
\opt{SoCG,arXiv}{

\begin{subfigure}[b]{0.35\textwidth}
            \centering
            \includegraphics[width=\textwidth]{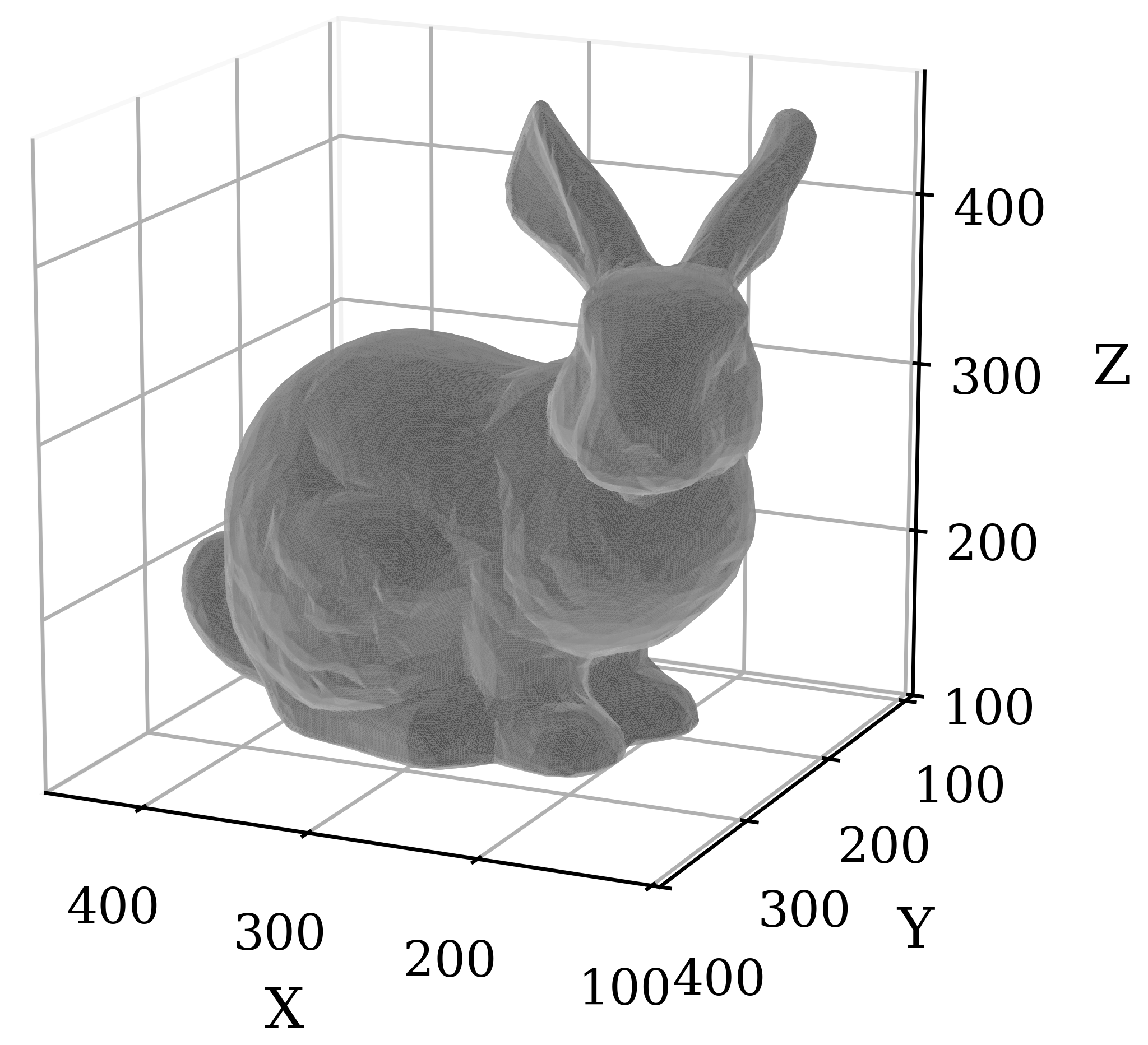}
            \caption{}
            \label{fig:bunnyVis}
        \end{subfigure}
        \hfill
        \begin{subfigure}[b]{0.48\textwidth}
            \centering
            \includegraphics[width=\textwidth]{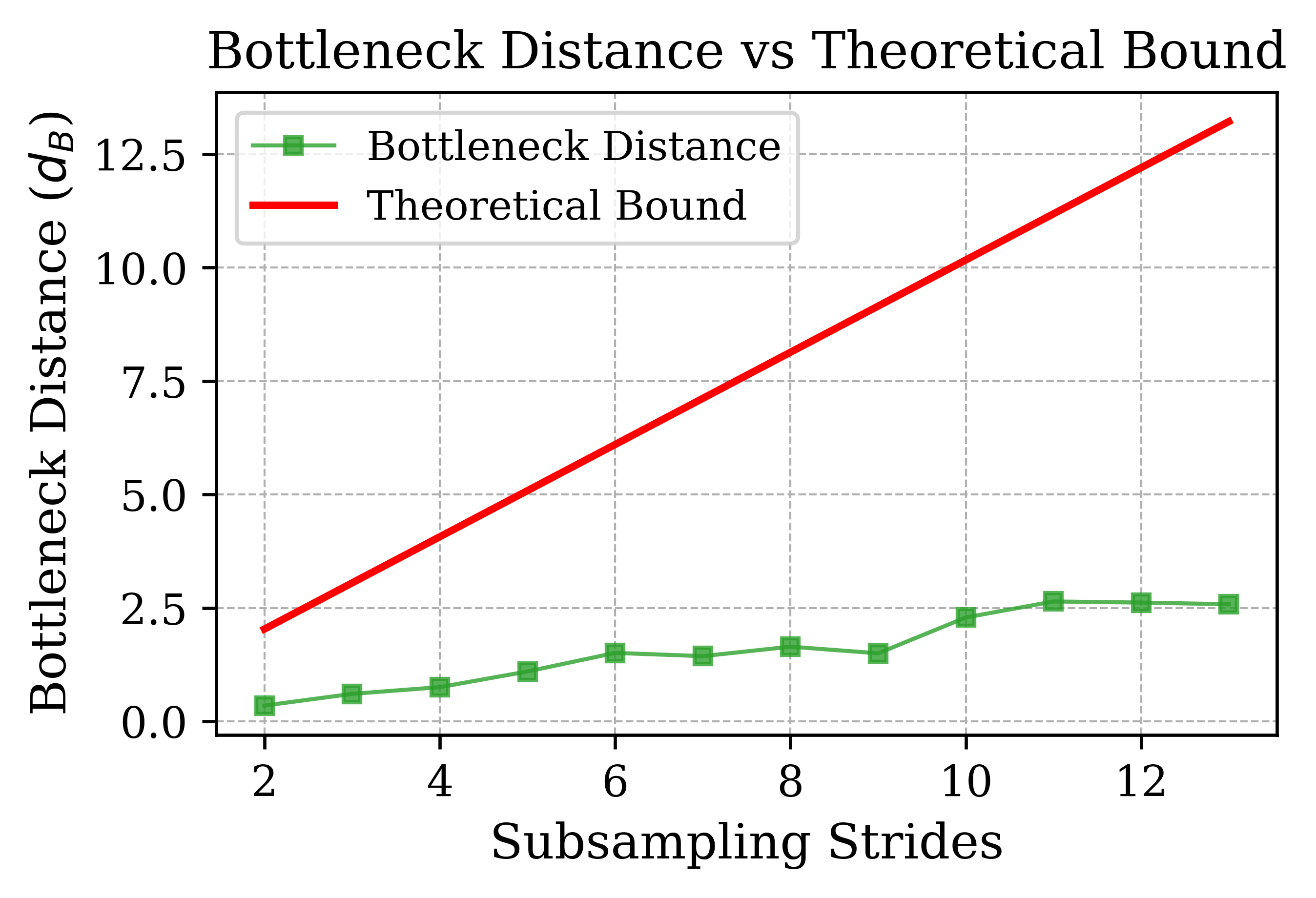}
            \caption{}
            \label{fig:bdbunny}
        \end{subfigure}

}

\opt{TVCG}{
   
        \subfloat[\label{fig:bunnyVis}]{\includegraphics[width=0.18\textwidth]{fig/bunnyVis}}
        \hfill
        \subfloat[\label{fig:bdbunny}]{\includegraphics[width=0.30\textwidth]{fig/bdbunny}}
}
\caption{Left: Isosurface extracted from the Stanford bunny 3D distance field ($512^3$) at a value of 1. Right: Bottleneck distances and theoretical bounds for the Stanford bunny distance field.} 
\end{figure}

		\item \textit{Synthesized datasets}: 
        We take the 3D distance field ($512^3$) generated from Stanford bunny~\cite{turk1994zippered}, with
        an isosurface of the distance field shown in
        \Cref{fig:bunnyVis}.  Similarly, we subsample the dataset with strides ranging from $2$ to $13$.
        See \Cref{fig:bdbunny} for the bottleneck distances measured.

	\end{itemize}

\section{Stability of creator and destroyer vertices}\label{sec:pair-stab}

In this section, we present results regarding the impact of 
subsampling on the  creator and destroyer vertices for persistent homology
on scalar fields.
To present our findings, 
we first prepare some definitions
in \Cref{sec:pair-prep-def},
including the formal definition of the creator and destroyer vertices.
We then provide examples in \Cref{sec:pair-instab} indicating that the 
creator and destroyer vertices are in general not stable
over the subsampling.
We  present the main stability result in \Cref{thm:pair-stable},
with additional assumptions on the scalar fields
motivated by the general instability.

Throughout the section, 
we reuse most of the symbols in \Cref{sec:barcode-stability},
as shown below.
\begin{itemize}\item $\cx$: a cubical complex.
        \item $\fn:\cx\to\Real$: a function representing a scalar field.
        \item $\kG$: Lipschitz constant of $\fn$.
        \item $\rho_i$: subsampling stride along axis $i$.
        \item $\cxs$: cubical complex after subsampling.
        \item $\fns:\cxs\to\Real$: function on $\cxs$ derived from $\fn$.
        \item $\cmap: \cx\to\cxs$:
        maps a cell $\sx\in\cx$ to the unique cell $\bar{\sx}\in\cxs$ 
        such that $\inte(\sx)\subseteq\inte(\bar{\sx})$.
        \item $\fnb:\cx\to\Real$: the function where $\fnb(\sx)=\fns(\cmap(\sx))$.
        
\end{itemize}

\subsection{Preparatory definitions}\label{sec:pair-prep-def}

\para{Lower stars and critical vertices.}
Fix an order 
\begin{equation}\label{eqn:vorder}
\fv_1,\ldots,\fv_\vcnt
\end{equation}
of vertices of $\cx$ such that $\fn(\fv_1)\leq\cdots\leq\fn(\fv_\vcnt)$. 
Define a  subcomplex $\lcx{i}\subseteq\cx$ as consisting 
of cells whose vertices have orders at most $i$
in \eqref{eqn:vorder}, i.e., $\lcx{i}:=\{\sx\in\cx\mid \forall\,\fv_j\in\sx\text{, }j\leq i\}$.
The sublevel-set filtration $\SL(\fn)$ can then be equivalently defined in a discrete manner as
\begin{equation}\label{eqn:subf-discrete}
\SL(\fn):\lcx{1}\subseteq\lcx{2}\subseteq\cdots\subseteq\lcx{\vcnt},
\end{equation}
where each $\lcx{i}$ is also associated with a real value $\fn(\fv_i)$;
see~\cite{edelsbrunner2010computational,DW22}.
For a $\fv_i$, let the \emph{star} of $\fv_i$, denoted $\St(\fv_i)$,
be the set of cells containing $\fv_i$.
The \emph{lower star} of $\fv_i$, denoted $\lst(\fv_i)$,
consists of cells in $\St(\fv_i)$ 
that are also in $\lcx{i}$, i.e.,
$\lst(\fv_i):=\{\sx\in\St(\fv_i)\mid \forall\,\fv_j\in\sx\text{, }j\leq i\}$.
We have 
\begin{equation}\label{eqn:lsteq}
\lst(\fv_i)=\lcx{i}\setminus\lcx{i-1}.
\end{equation}

A $p$-cell $\sx$ is $\emph{collapsible}$ if it has a \emph{free} $(p-1)$-cell $\sxy$
in its boundary, i.e., $\sx$ is the only $p$-cell that $\sxy$ is adjacent to.
We could then \emph{collapse} such $\sx$  
to its remaining boundary cells, through $\sxy$,
without changing the homology of the cubical complex~\cite{DBLP:journals/dcg/MischaikowN13,black2022computational}.
For example, in \Cref{fig:reg-crit-verts}a, we could 
collapse the square $s_3$ through the free boundary edge $e_3$
(i.e., removing $s_3$ and $e_3$)
without changing the homology.

\newcommand{\fvi}{u}

\begin{figure}[tb!] 
    \centering 
    \opt{SoCG,arXiv}{\includegraphics[width=0.4\textwidth]{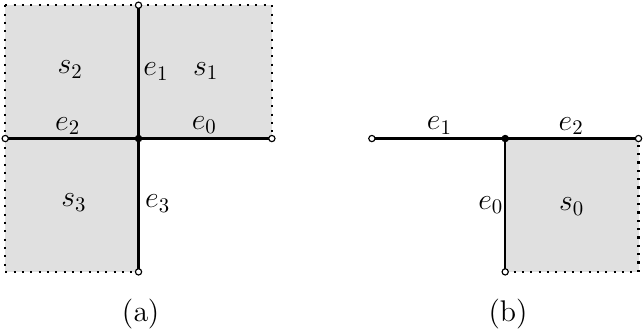}} 
    \opt{TVCG}{\includegraphics[width=0.35\textwidth]{fig/reg-crit-verts.pdf}} 
    \caption{Examples of a regular vertex $\fvi$ in (a) 
    and a saddle $\fvi$ in (b) along with their lower stars.  
    The center points represent the point $\fvi$. In (a), all cells in $\lst(\fvi)$ can be collapsed with the sequence
    $s_3-e_3$, $s_2-e_2$, $s_1-e_1$, $e_0-\fvi$, where, e.g., ``$s_3-e_3$'' means that we collapse $s_3$ through $e_3$. 
    In (b), we collapse $s_0$ through $e_0$ so that two edges $e_1,e_2$ along with the vertex $\fvi$  remain.}
    \label{fig:reg-crit-verts} 
\end{figure}

\begin{definition}[critical vertices]\label{dfn:crit}
Let the complex $\cx$ be 2-dimensional, i.e., $\cx$ is a cubical 2-complex.
A vertex $\fvi$ of $\cx$ is called \emph{regular} 
if all cells in 
$\lst(\fvi)$
can be collapsed one after another, 
in which case homology has no change by adding
$\lst(\fvi)$ (see \Cref{fig:reg-crit-verts}a for an example).
The vertex $\fvi$ is called \emph{critical} if 
$\lst(\fvi)$ satisfies one of the following.
\begin{itemize}
    \item \emph{Local minimum}: $\lst(\fvi)$ contains only $\fvi$, in which case the 0-dimensional homology
    changes and  $\fvi$ is also called  \emph{0-critical};
    \item \emph{Local maximum}: $\lst(\fvi)=\St(\fvi)$, in which case the 1-dimensional homology
    changes and $\fvi$  is also called \emph{1-critical};
    \item \emph{Saddle}: cells in 
$\lst(\fvi)$
collapse to two separate edges (along with $\fvi$),
in which case either 0- or 1-dimensional homology changes and $\fvi$ is called \emph{0-} or \emph{1-critical} accordingly
(see \Cref{fig:reg-crit-verts}b for an example).
\end{itemize}
The function $\fn$ is called \emph{Morse} if its vertices are either the regular or critical vertices
as defined above.
For any 0- or 1-critical vertex $\fvi$, we call $\fn(\fvi)$ a \emph{0-} or \emph{1-critical value}.

\end{definition}

Note that \Cref{dfn:crit} can be easily generalized to 
the case that $\cx$ is a 3-complex. 
However, since our stability result is for the case where $\cx$
is a 2-complex, we define critical vertices only
for 2-complexes for simplicity.
Also,
in this section, we always assume  $\fn$ to be Morse.
Note that
the vertex $\fvi$ can also be a ``monkey saddle''
where cells in $\lst(\fvi)$
collapse to more than two edges.
We do not consider such degenerate cases 
as in most 
works on Morse-type functions~\cite{DBLP:conf/apvis/SolerPCT18,DBLP:journals/cgf/YanMSRNHW21,edelsbrunner2010computational,morse1959topologically}.

\para{Cell-wise filtrations.}
In this section, filtrations are always considered discrete sequences
of complexes as in \eqref{eqn:subf-discrete}.
Such a  filtration
can be viewed as a sequence of cell additions, 
e.g., cells in $\lst(\fv_i)$ are added from $\lcx{i-1}$ to $\lcx{i}$
in \eqref{eqn:subf-discrete}.
A filtration $\xft$ is called \emph{cell-wise} if 
the starting complex is empty and
each subsequent inclusion
adds only a single cell.
A cell-wise filtration can then be simply considered as a sequence cell additions 
\[
\xft:\bullet\inctosp{\sx_1}\bullet\inctosp{\sx_2}\bullet\cdots\bullet\inctosp{\sx_\fcnt}\bullet,
\] 
with  $\sx_1,\ldots,\sx_\fcnt$ denoting the cells added and the complexes anonymized as ``$\bullet$''.
For any $\sx_i$ added in $\xft$, we  call $i$ the \emph{index} of $\sx_i$.
A common practice in TDA is to
turn a general filtration
as in \eqref{eqn:subf-discrete} into cell-wise
by expanding the cell additions so that a single cell is added each time.
This is especially helpful for computation~\cite{edelsbrunner2000topological}.
See also the construction in \Cref{sec:pair-stab-prep} for more details.
Specifically, our proof relies on constructing additional cell-wise filtrations
that help connect  the creator and destroyer vertices for $\fn$ and $\fns$.

Persistent homology can also be defined directly on a cell-wise filtration $\xft$.
Each element in $\Pers_p(\xft)$ is a \emph{pair} of cells $(\asx,\asxy)$, 
also called a \emph{$p$-pair}, where $\asx$ is
a $p$-cell and $\asxy$ is a $(p+1)$-cell.
Let $\Pers(\xft):=\bigsqcup_{p}\Pers_p(\xft)$.
We have that each cell in $\xft$ appears in exactly one pair\footnote{There is an exception: 
the first cell added in $\xft$, which must be a vertex,
is not paired. Alternatively, we could also consider the vertex
to be paired with a ``dummy'' cell $\infty$.} 
in $\Pers(\xft)$.

\begin{definition}[Creator/destroyer cells]\label{dfn:cr-dr-cell}
Let $\xft$ be a cell-wise filtration.
For a pair $(\asx,\asxy)\in\Pers(\xft)$, $\asx$ is called a \emph{creator cell} 
(or simply a \emph{creator})
of the pair
and $\asxy$ a \emph{destroyer cell}
(or simply a \emph{destroyer}).
We also say that $(\asx,\asxy)$
\emph{starts with} $\asx$ (resp.\ \emph{ends with} $\asxy$).     
\end{definition}

\begin{definition}[Creator/destroyer vertices]\label{dfn:cr-dr-v}
Let $g$ be an arbitrary function representing a scalar field, and
let $\xft$ be a cell-wise filtration  corresponding to $\SL(g)$.
Each pair $(\asx,\asxy)\in\Pers_p(\xft)$ 
with $g(\asx)\neq g(\asxy)$
produces an interval
$[\aG,\aG'):=[g(\asx),g(\asxy))\in\Pers_p(g)$.
(Note that, in this way, all intervals in $\Pers(g)$ are produced,
except for the interval $[0,\infty)$ that always exist in $\Pers_0(g)$
for any $g$.)
Let $u$ (resp.\ $v$) be the unique critical vertex 
contained in $\asx$ (resp.\ $\asxy$).
Then, $u$ (resp.\ $v$) is called the \emph{creator vertex}
(resp.\ \emph{destroyer vertex})  for $[\aG,\aG')$ 
and is denoted as $\ctor{\aG}{\aG'}$ (resp.\ $\dtor{\aG}{\aG'}$).
Note that the creator and destroyer vertices 
for an interval of $\Pers(g)$ are independent of the specific choice of cell-wise filtration $\xft$
and are thus canonical for an interval of $\Pers(g)$.
\end{definition}

\subsection{Instability in general and stability results}\label{sec:pair-instab}

\begin{figure}[tb!] 
    \centering 
    \opt{SoCG,arXiv}{\includegraphics[width=0.4\textwidth]{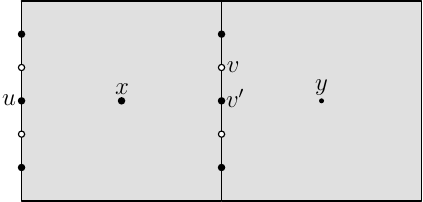}} 
    \opt{TVCG}{\includegraphics[width=0.3\textwidth]{fig/instab-cube.pdf}} 
    \caption{An example illustrating the instability of the  creator and destroyer vertices in general.
    }
    \label{fig:instab-cube} 
\end{figure}

We first show that the  creator and destroyer vertices
for the persistence intervals on scalar fields are generally not stable
over the subsampling. Consider an
$\fn:\cx\to\Real$
partially illustrated in \Cref{fig:instab-cube}.
In $\SL(\fn)$,
the ``frame'' of $\cx$ (the part drawn in \Cref{fig:instab-cube} without 
the shaded 2-dimensional regions and
the vertices $x$ and $y$)
is formed first, and then the two 1-dimensional holes are 
filled by  2-chains peaked at vertices $x$ and $y$ respectively.
On the frame, values of $u,v,v'$ are greater than all other vertices,
and we also have $\fn(v')<\fn(u)<\fn(v)$.
It follows that in $\SL(\fn)$, the outer cycle is formed first by the 
addition of (the lower star of) $u$,
and then the inner cycles are formed by the addition of $v$.
We also let the left filling 2-chain (peaked at $x$) be formed first, 
followed by the right 2-chain (peaked at $y$).
Then, $\Pers_1(\fn)$ has the  following pairs of creator and destroyer vertices:
$\{(v,x),(u,y)\}$.

Now, suppose that we subsample along the vertical axis with a stride 2
(so that all hollow vertices in \Cref{fig:instab-cube} are discarded).
In $\SL(\fns)$, the right inner cycle is formed first by the addition of $v'$,
and then the outer cycle is formed  by the 
addition of $u$.
Note that the two filling 2-chains are still peaked at $x$ and $y$ respectively as before.
Then, $\Pers_1(\fns)$ has the following pairs of vertices: $\{(u,x),(v',y)\}$.
Note that in general, we could always make $v$ and $v'$ close,
and make $u$ and $v$ arbitrarily far away from each other
by scaling the toy example in \Cref{fig:instab-cube}.
Hence, generally, there does not exist a bound on the Euclidean distances
between the creator/destroyer vertices in the two sets of pairs,
under any partial matching.

\para{Stability result.}We observe that the instability  above
is caused by the two critical values $\fn(u),\fn(v)$ being too close 
relative to the Lipschitz constant $\kG$.
Specifically, since $|\fn(v)-\fn(v')|\leq\kG$
(because we assume that $v$ and $v'$ have a distance of 1)
and $\fn(v')<\fn(u)<\fn(v)$,
we have $|\fn(u)-\fn(v)|<\kG$.

Let the complex $\cx$ be 2-dimensional.
Our major finding in this section is that we could still bound the distances
between the creator and destroyer vertices
over the subsampling for $\Pers_1(\fn)$, 
provided that 1-critical values of $\fn$
are no closer than a multiple of $\eG:=\kG\sqrt{\rho_1^2+\rho_2^2}$.
The rationale of the dependence on $\eG$ in the condition is that
$\eG$  measures the perturbation of the function values 
over the subsampling (see \Cref{eqn:linf-norm-leq-kG-sqrt}).
When critical values of $\fn$
are no closer than a multiple of $\eG$,
the perturbation cannot cause the critical vertices to ``interfere''
with each other as in the example in \Cref{fig:instab-cube}.
We could then bound
the distances between the creator and destroyer vertices.

After providing the proof of the stability in 
\opt{nofull}{the supplementary material}\opt{full}{\Cref{sec:pair-stab-prep}},
we also briefly discuss the difficulty of generalizing
the proof to other cases (e.g., for 0-dimensional persistence or
for cubical 3-complexes), hinting at possible future work.

We now formally present the main stability theorem.
\begin{theorem}\label{thm:pair-stable}
Let  $\cx$ be a cubical 2-complex.
Let 
$\ft$ and $\ftb$ be cell-wise filtrations corresponding to 
$\SL(\fn)$ and $\SL(\fnb)$ respectively,
where $\ind(\sx)$ and $\indb(\sx)$ denote the index 
of a cell $\sx$ in 
$\ft$ and $\ftb$ respectively.
Define
\[\DG:= \max\{|\ind(\sx)-\indb(\sx)|:\sx\in\cx\}\]
which is the maximum index perturbation of cells between  
$\ft$ and $\ftb$.
Let $\eps:=\kG\sqrt{\rho_1^2+\rho_2^2}$,
and let $\cval_1\leq\cval_2\leq\cdots\leq\cval_\cvcnt$ be all the 1-critical values
of $\fn$.
Suppose that $\cval_{i+1}-\cval_{i}>8\eps$ for each $1\leq i<\cvcnt$.
Then, 
there is a natural map 
\[\Phi:\Pers_1(\fn)\to\Pers_1(\fns)\]
satisfying the following conditions.
\begin{enumerate}
\item For each $[\aG,\aG')\in\Pers_1(\fn)$
and its corresponding $[\bar{\aG},\bar{\aG}'):=\Phi\big([\aG,\aG')\big)\in\Pers_1(\fns)$,
\[\dis_\infty\big([\aG,\aG'),[\bar{\aG},\bar{\aG}')\big)\leq \eps.\] 
Moreover, distances of their  creator and destroyer vertices satisfy
\begin{align*}
&\dE\big(\ctor{\aG}{\aG'},\ctor{\bar{\aG}}{\bar{\aG}'}\big)<8\DG+\max\{\rho_1,\rho_2\}
\text{ and  }\\
&\dE\big(\dtor{\aG}{\aG'},\dtor{\bar{\aG}}{\bar{\aG}'}\big)<2\DG+\sqrt{\rho_1^2+\rho_2^2},
\end{align*}
where $\dE$ denotes the Euclidean distance between vertices.
\item 
For each $[\td{\aG},\td{\aG}')\in\Pers_1(\fns)$ not in the image of $\Phi$,
one has $\td{\aG}'-\td{\aG}\leq 2\eps$. 
\end{enumerate}

Also note that $\Phi$ provides a  partial matching between $\Pers_1(\fn)$
and $\Pers_1(\fns)$ with a  cost no more than $\eps$.
\end{theorem}

In \Cref{thm:pair-stable}, the value $\DG$ can be defined in a way independent of a specific choice
of cell-wise filtrations $\ft$ and $\ftb$ for
$\SL(\fn)$ and $\SL(\fnb)$.
However, this entails new notions introduced and we adopt the current presentation
for simplicity.
The two 
cell-wise filtrations is also critical to the proof of \Cref{thm:pair-stable}
by helping track the change of creators and destroyers of the intervals.

    \begin{figure*}[tbp!] 
        \centering 
        \opt{SoCG,arXiv}{
        \begin{subfigure}[c]{0.4\textwidth}
            \centering
            \includegraphics[width=\textwidth]{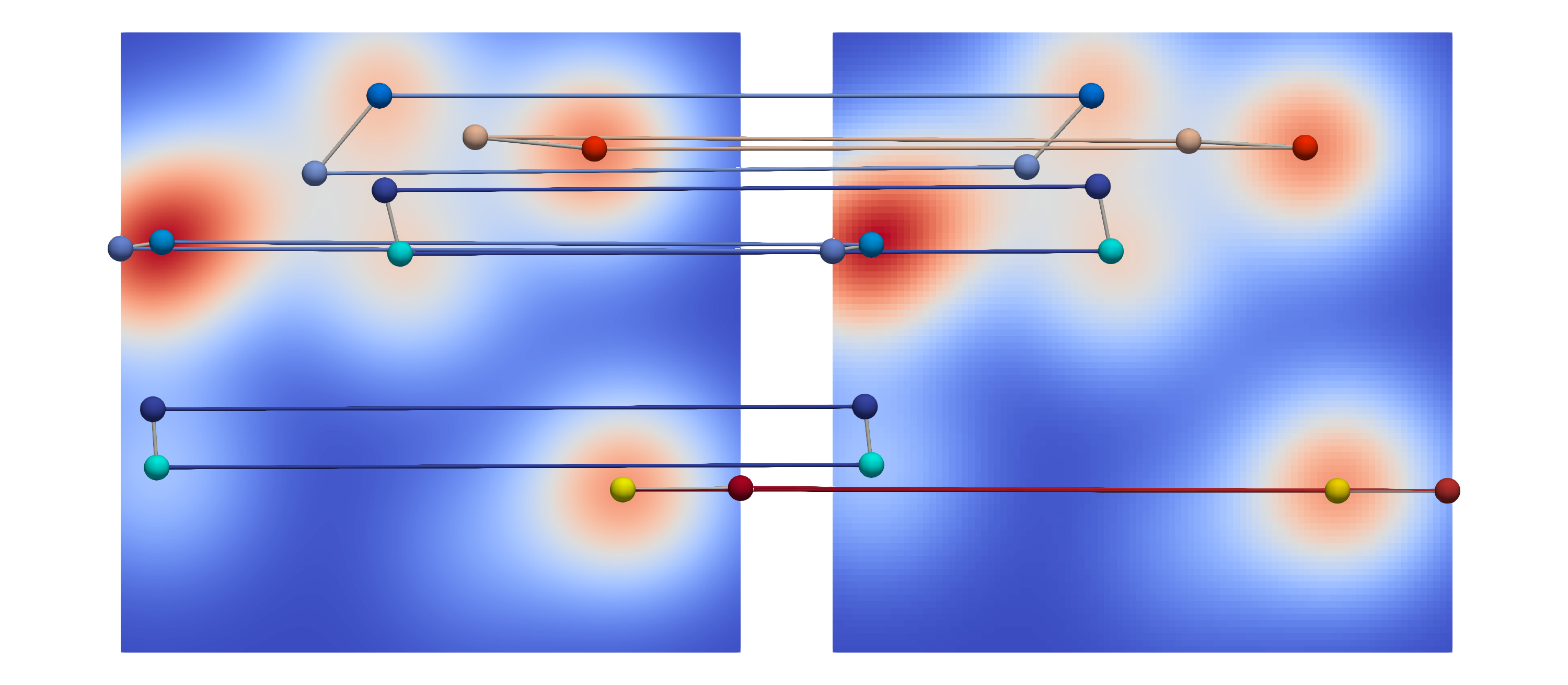}
            \caption{Stride 5}
            \label{fig:p2gaussian_stride5}
        \end{subfigure}
        \hfill
        \begin{subfigure}[c]{0.4\textwidth}
            \centering
            \includegraphics[width=\textwidth]{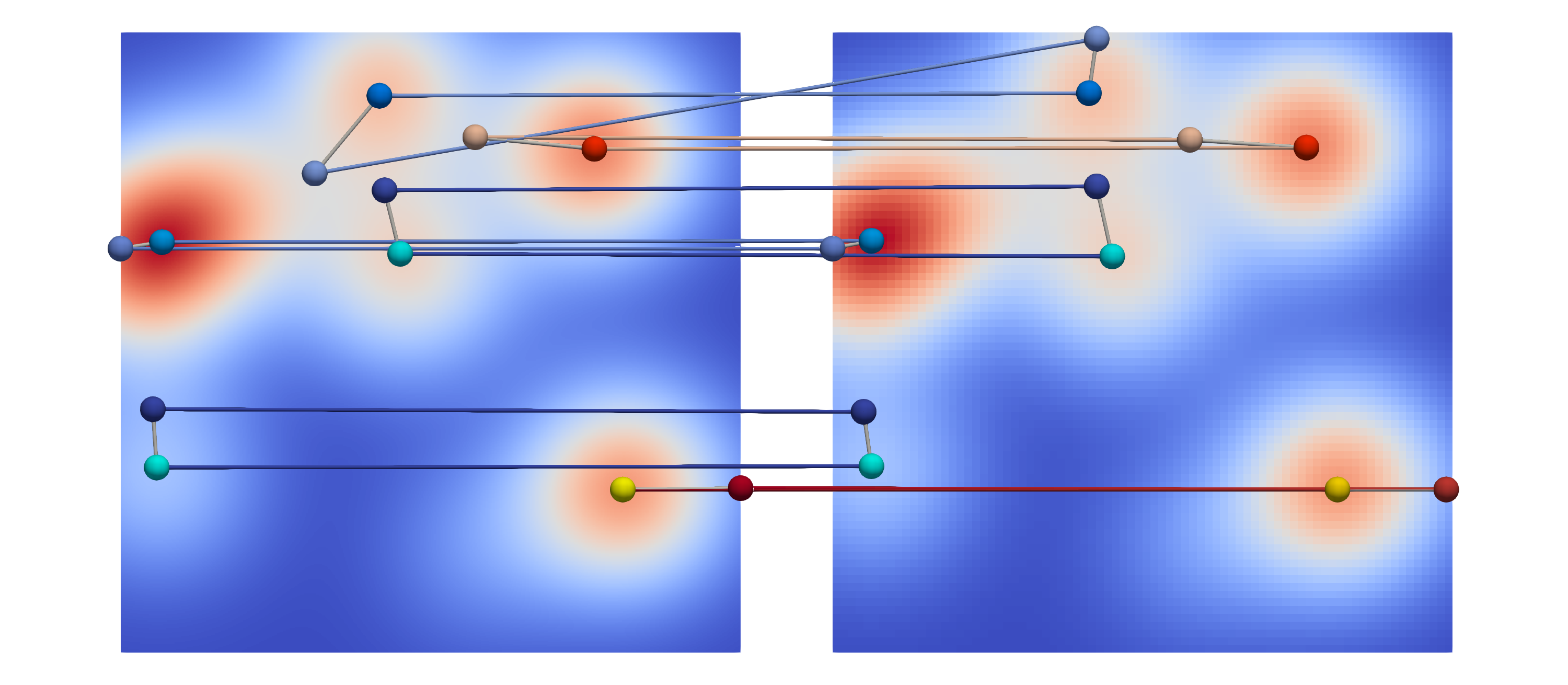}
            \caption{Stride 6}
            \label{fig:p2gaussian_stride6}
        \end{subfigure}
    }
    \opt{TVCG}{
        \subfloat[\footnotesize Stride 5\label{fig:p2gaussian_stride5}]{
            \includegraphics[width=0.38\textwidth]{fig/D4_stride5.png}
        }
        \hspace{5em}
        \subfloat[\footnotesize Stride 6\label{fig:p2gaussian_stride6}]{
            \includegraphics[width=0.38\textwidth]{fig/D4_stride6.png}
        }
    }
        \caption{Creator and destroyer vertices and partial matchings between the original  (left of each subfigure) and subsampled  (right of each subfigure) dataset
        with strides of 5 and 6.} 
        \label{fig:p2gaussian1} 
    \end{figure*}

\begin{table}[htb]
    \centering
    \caption{
        Euclidean distances between the creators ($\mathrm{cr}$)
        and destroyers ($\mathrm{dr}$) across strides 2--10.
    }
    \label{tab:cr-dr}

    \opt{SoCG,arXiv}{%
        \normalsize
        \setlength{\tabcolsep}{5pt}
    }
    \opt{TVCG}{%
        \fontsize{9pt}{12pt}\selectfont
        \setlength{\tabcolsep}{2pt}
    }
    \renewcommand{\arraystretch}{1.0}

    \begin{tabular}{c*{9}{c}}
        \hline
        Stride & 2 & 3 & 4 & 5 & 6 & 7 & 8 & 9 & 10 \\
        \hline
        $\mathrm{cr}$ & 2.00 & 2.24 & 3.16 & 5.00 & 117.18
              & 6.71 & 113.60 & 8.06 & 111.80 \\
        $\mathrm{dr}$ & 1.00 & 1.41 & 2.24 & 2.83 & 2.83
              & 4.24 & 4.47 & 4.47 & 4.47 \\
        \hline
    \end{tabular}
\end{table}

\para{Experiments.}To obtain datasets with small $\kappa$ and large gaps between 1-critical values (as assumed by \Cref{thm:pair-stable}), 
we use a mixture of nine Gaussian kernels, with their centers, 
widths, and heights randomly selected from suitable ranges.
Resolutions of the original synthesized datasets are $480^2$.
We perform subsampling with strides ranging from 2 to 10 or 20,
depending on when certain ``drastic'' perturbations on 
the creator or destroyer vertices occur.
\Cref{tab:cr-dr} provides the 
Euclidean distances between the creators 
and destroyers across strides 2--10
for a dataset with $\kappa = 128.34$ and
with the minimum gap between consecutive 
1-critical values being 326.91.
We observed that drastic changes occur on the creators
with a stride of 6, 8, and 10.
\Cref{fig:p2gaussian1} illustrates
the creator and destroyer vertices and the partial matchings between the original and the subsampled dataset with strides of 5 and 6.
We note that other mixture of Gaussians  datasets generated in our experiments exhibit similar behavior.
Specifically, destroyers tend to have smaller perturbations than creators, 
which is consistent
with \Cref{thm:pair-stable}.

\subsection{Preparation and general idea for the proof of \Cref{thm:pair-stable}}
\label{sec:pair-stab-prep}
Throughout the section, we reuse all notations defined in \Cref{thm:pair-stable}.
To prove the theorem,
we need a way to associate the intervals 
in $\Pers(\fn)$ and $\Pers(\fns)$.
The association is done via  additional cell-wise filtrations $\ft$, $\fts$, and $\ftb$
constructed.
While their construction shall be detailed later,
we first provide an overview
of their connections as follows:
\opt{SoCG,arXiv}{
\begin{equation}\label{eq:pair-stab-prep-ov}
\Pers_1(\fn)\xdashleftrightarrow{\text{\Cref{fact:rintv-crtpair}}}\Pers_1(\ft)
\xdashleftrightarrow{\text{swaps}}
\Pers_1(\ftb)\xdashleftrightarrow{\text{\Cref{fact:fts-ftb}}}
\Pers_1(\fts)\xdashleftrightarrow{\text{\Cref{fact:rintv-crtpair}}}\Pers_1(\fns).
\end{equation}}

\opt{TVCG}{
\begin{equation}\label{eq:pair-stab-prep-ov}
\begin{gathered}
\hspace{-4em}
\Pers_1(\fn)
\xdashleftrightarrow{\text{\Cref{fact:rintv-crtpair}}}
\Pers_1(\ft)
\xdashleftrightarrow{\text{swaps}}
\tikzmarknode{pairA}{\Pers_1(\ftb)}
\\[2.2em]
\hspace{9em}
\tikzmarknode{pairB}{\Pers_1(\fts)}
\xdashleftrightarrow{\text{\Cref{fact:rintv-crtpair}}}
\Pers_1(\fns).
\end{gathered}
\end{equation}

\begin{tikzpicture}[remember picture,overlay]
\draw[dashed,<->]
  ([xshift=2pt,yshift=-2pt]pairA.east)
  .. controls
     ([xshift=40pt,yshift=-15pt]pairA.south east)
     and
     ([xshift=-50pt,yshift=15pt]pairB.north west)
  ..
  ([xshift=-2pt,yshift=2pt]pairB.west)
  node[pos=.52,above=2pt,font=\scriptsize]
  {\Cref{fact:fts-ftb}};
\end{tikzpicture}}

\para{Construction of $\ft$.}
The filtration $\ft$ is a cell-wise version
of $\SL(\fn)$.
To obtain 
$\ft$,
we only need to determine a way for adding the cells in $\lst(\fv_\idi)$
to $\ft$
one by one,
for each  $\fv_\idi$
(see 
\eqref{eqn:lsteq}).
We have the following cases.
\begin{itemize}
    \item 
If $\fv_\idi$ is a regular vertex,
by definition, all cells in $\lst(\fv_\idi)$ can be collapsed.
Then,
for each cell $\sx$ that is collapsed with a free boundary cell $\sxy$,
we let
$\sx$ be added to $\ft$ immediately after $\sxy$.
Then, $(\sxy,\sx)$ forms an \emph{apparent pair}
(a cell  paired with its  coface added immediately after)
in $\Pers(\ft)$.
For the example in \Cref{fig:reg-crit-verts}a,
a sequence of addition is $\fvi$, $e_0$, $e_1$, $s_1$, $e_2$, $s_2$, $e_3$, $s_3$,
where each consecutive cells (e.g., $\fvi$, $e_0$)
form apparent pairs.
\item
If $\fv_\idi$ is a critical vertex of $\fn$,
all but one cell $\sx$ in $\lst(\fv_\idi)$ can be collapsed
and we call such a $\sx$ a \emph{critical} cell.
We then add cells in $\lst(\fv_\idi)$ to $\ft$ such that other than the 
critical cell, all other cells form apparent pairs 
in $\Pers(\ft)$. 
For the example in \Cref{fig:reg-crit-verts}a,
a sequence of addition is $\fvi$, $e_2$, $e_0$, $s_0$, $e_1$,
where $e_1$ is critical and the other cells form apparent pairs.
\end{itemize}

We have that $\Pers(\fn)$ and $\Pers(\ft)$ can be associated 
as follows (proof following directly from the construction).

\begin{fact}\label{fact:rintv-crtpair}
Let $p=0,1$.
There is an injection $\thG_p:\Pers_p(\fn)\to\Pers_p(\ft)$ 
such that for each $[\aG,\aG')\in\Pers_p(\fn)$,
the pair $(\sx,\sxy)=\thG_p\big([\aG,\aG')\big)\in\Pers_p(\ft)$ satisfies the following:
$\sx,\sxy$ are critical cells,
$\aG=\fn(\sx)$,
and $\aG'=\fn(\sxy)$.
Moreover, all those pairs of $\Pers_p(\ft)$ 
that are not in the image of $\thG_p$
are apparent pairs.
\end{fact}

\para{Construction of $\fts$ and $\ftb$.}
Note that the above construction of $\ft$ from $\SL(\fn)$
indeed applies to
the sublevel-set filtration of any monotone function.
Hence, 
we let $\fts$ be a cell-wise filtration as above for $\SL(\fns)$.
We then construct a cell-wise filtration $\ftb$ from $\fts$ as follows:
Following the order in $\fts$,
for each cell $\bar{\sx}\in\cxs$ added,
add the corresponding cells in $\cmap^{-1}(\bar{\sx})$
to $\ftb$.
We also adopt a specific order when
adding cells in $\cmap^{-1}(\bar{\sx})$
to $\ftb$:
Suppose that $\bar{\sx}$ is a $p$-cell. Take a $p$-cell $\sx\in\cmap^{-1}(\bar{\sx})$.
We have that cells in $\cmap^{-1}(\bar{\sx})\setminus\{\sx\}$ can all be collapsed.
We then add cells in $\cmap^{-1}(\bar{\sx})$
to $\ftb$ 
so that all cells in $\cmap^{-1}(\bar{\sx})\setminus\{\sx\}$ 
form apparent pairs in $\Pers(\ftb)$.
Then, only $\sx\in\cmap^{-1}(\bar{\sx})$ can be paired with a cell not in $\cmap^{-1}(\bar{\sx})$.
For an example,
reusing \Cref{fig:reg-crit-verts}a,
let the ``missing'' square on the bottom-right corner be $\sx$
and the outer bigger square be $\bar{\sx}$.
A sequence of cells added in $\ftb$, corresponding to the addition of 
$\bar{\sx}$ in $\fts$, is
$\fvi$, $e_0$, $e_1$, $s_1$, $e_2$, $s_2$, $e_3$, $s_3$, $\sx$,
where each consecutive cells other than $\sx$
form apparent pairs and $\sx$ is paired with a cell 
not in $\cmap^{-1}(\bar{\sx})$.
We have that $\Pers(\fts)$ and $\Pers(\ftb)$ can be associated 
as follows (proof following directly from the construction).
\begin{fact}\label{fact:fts-ftb}
Let $p=0,1$.
    There is an injection $\bar{\thG}_p:\Pers_p(\fts)\to\Pers_p(\ftb)$ such that 
    for each $(\bar{\sx},\bar{\sxy})\in\Pers_p(\fts)$ and 
    the corresponding $({\sx},{\sxy})=\bar{\thG}_p\big((\bar{\sx},\bar{\sxy})\big)$,
    we have
    $\sx\in\cmap^{-1}(\bar{\sx})$ and
    $\sxy\in\cmap^{-1}(\bar{\sxy})$.
    Moreover, all those pairs of $\Pers_p(\ftb)$ 
that are not in the image of $\bar{\thG}_p$
are apparent pairs.
\end{fact}

\para{Connecting $\ft$ and $\ftb$.}
From the above constructions, the only missing link in 
\eqref{eq:pair-stab-prep-ov} is the connection between $\Pers(\ft)$ and $\Pers(\ftb)$.
We connect 
$\ft$ and $\ftb$
by repetitively performing \emph{swaps}\footnote{Note that such a swap is also termed as a \emph{transposition} in~\cite{cohen2006vines}.}
of two consecutive cells
(see also \eqref{eqn:swap}).
Assume that $\ft$ and $\ftb$ are of the following forms
\begin{align*}
&\ft:\bullet\inctosp{\fsx_1}\bullet\inctosp{\fsx_2}\bullet\cdots\bullet\inctosp{\fsx_\fcnt}\bullet,\\
&\ftb:\bullet\inctosp{\fsxb_1}\bullet\inctosp{\fsxb_2}\bullet\cdots\bullet\inctosp{\fsxb_\fcnt}\bullet.
\end{align*}
\Cref{alg:swap} describes the procedure connecting the two filtrations by the swaps,
where the temporary filtration $\ftt$ equals $\ftb$ 
at the end of the algorithm.
We call the loop in line \ref{ln:mloop} of \Cref{alg:swap} the \emph{main loop}.
Correctness of \Cref{alg:swap} follows from the below fact
(whose proof can be done by induction and is omitted): 

\begin{algorithm}[!t]
\caption{Transforming $\ft$ to $\ftb$ by swaps of two consecutive cells}
\begin{algorithmic}[1]
\State let $\ftt\gets\fsxt_1,\ldots,\fsxt_\fcnt$
be temporary filtration where $\ftt=\ft$ initially
\For{$\idi\leftarrow \fcnt\textbf{ down to }1$}\label{ln:mloop}
\State find index $\idj$ such that $\fsxt_\idj=\fsxb_\idi$
    \For{$k\leftarrow \idj\textbf{ to }\idi-1$}
    \State swap $\fsxt_\idk$ and $\fsxt_{\idk+1}$ in $\ftt$\label{ln:swap}
    \EndFor
\EndFor
\end{algorithmic}
\label{alg:swap}
\end{algorithm}

\begin{fact}\label{fact:iter-suffix}
At the beginning of each iteration $\idi$ of the main loop in \Cref{alg:swap},
$\fsxt_{\idi+1},\ldots,\fsxt_\fcnt=\fsxb_{\idi+1},\ldots,\fsxb_\fcnt$.
\end{fact}

Notice that in order to still have a valid filtration after swapping  
$\fsxt_\idk$, $\fsxt_{\idk+1}$ in \Cref{alg:swap},
we cannot have that $\fsxt_\idk$ is a face of $\fsxt_{\idk+1}$
because otherwise adding  $\fsxt_{\idk+1}$ 
after the swap
does not  form a complex~\cite{cohen2006vines}.
The following fact guarantees the validity of each swap.

\begin{fact}\label{fact:no-cof}
During any swap in line \ref{ln:swap} of \Cref{alg:swap}, $\fsxt_\idk$ is not a  face of $\fsxt_{\idk+1}$.
\end{fact}
\begin{proof}
In each iteration $\idi$,
since $\ftb$ is a valid filtration,
we have that $\fsxb_{\idi+1},\ldots,\fsxb_\fcnt=\fsxt_{\idi+1},\ldots,\fsxt_\fcnt$
 (\Cref{fact:iter-suffix})
contain all  cofaces of $\fsxb_\idi$.
Then, bubbling $\fsxt_\idj=\fsxb_\idi$ up to position $\idi$
cannot cause a swapping of $\fsxb_\idi$ with its coface.
\end{proof}

\begin{definition}[active/finalized/pending cells]
Observe that  in each iteration $i$ of \Cref{alg:swap}, 
the algorithm moves the cell $\fsxb_\idi$ to its corresponding position in $\ftb$. 
We call $\fsxb_\idi$ the \emph{active} cell of iteration $i$. 
After iteration $i$, $\fsxb_\idi$ becomes \emph{finalized} and does not participate in any future swaps.
A cell that is not finalized is  called \emph{pending}.
\end{definition}

While \Cref{alg:swap}  connects $\ft$ and $\ftb$ by swaps,
we still need a way to associate their persistence pairs over the swaps.
The change of the persistence pairs over each  swap can be
described by the \emph{Vineyard Algorithm}
proposed in~\cite{cohen2006vines}.
Presentation of the algorithm relies on the following definition.

\begin{definition}[representatives for persistence pairs]
Let $\Xcal$ be an arbitrary cell-wise filtration.
For a  $p$-pair $(\sx,\sx')\in\Pers_p(\Xcal)$,
a \emph{representative} for $(\sx,\sx')$ is a tuple $(\cyc,\chn)$ of chains
with $\cyc=\partial(\chn)$
such that: 
\begin{itemize}
    \item $\cyc$ is a  $p$-cycle created by $\sx$, i.e.,
$\sx\in\cyc$ and the remaining cells in $\cyc$ are added before $\sx$ in $\Xcal$;
\item $\chn$ is a  $(p+1)$-chain created by $\sx'$, i.e.,
$\sx'\in\chn$ and the remaining cells in $\chn$ are added before $\sx'$ in $\Xcal$.
\end{itemize}
\end{definition}

\begin{figure}[!tb]
  \centering
  \opt{SoCG,arXiv}{
    \captionsetup[subfigure]{justification=centering}

    \begin{subfigure}[t]{0.45\textwidth}
    \centering
    \includegraphics[width=\linewidth]{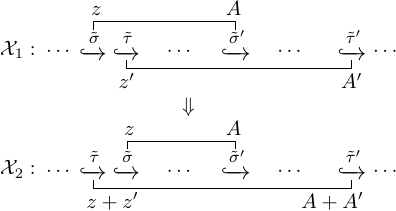}  
    \caption{Case A.a}
    \label{fig:swap.pp1}
    \end{subfigure}
    \hspace{3em}
    \begin{subfigure}[t]{0.45\textwidth}
    \centering
    \includegraphics[width=\linewidth]{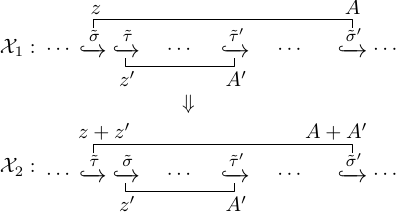}
    \caption{Case A.b}
    \label{fig:swap.pp2}
    \end{subfigure}
    }
    \opt{TVCG}{
    \subfloat[\footnotesize Case A.a]{%
       \includegraphics[width=0.72\linewidth]{fig/swap.pp1}%
       \label{fig:swap.pp1}
       }%
    \hfill
    \subfloat[\footnotesize Case A.b]{%
        \includegraphics[width=0.72\linewidth]{fig/swap.pp2}%
        \label{fig:swap.pp2}
    }%
    }
  \caption{Vineyard algorithm, Case A ($\sxa$, $\sxc$ are both creators): 
  The pairs $(\sxa,\sxb)$, $(\sxc,\sxd)$ or their representatives change
  only when $\sxa\in\cyc'$.
  We have two subcases based on whether $\sxb$ is before (Case A.a)
  or after (Case A.b) $\sxd$.
  }
  \label{fig:swap.pp}
\end{figure}

\begin{figure}[!tb]
  \centering
  \opt{SoCG,arXiv}{
  \captionsetup[subfigure]{justification=centering}

  \begin{subfigure}[t]{0.45\textwidth}
  \centering
  \includegraphics[width=\linewidth]{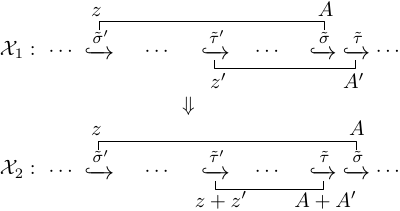}  
  \caption{Case B.a}
  \label{fig:swap.nn1}
  \end{subfigure}
  \hspace{3em}
  \begin{subfigure}[t]{0.45\textwidth}
  \centering
  \includegraphics[width=\linewidth]{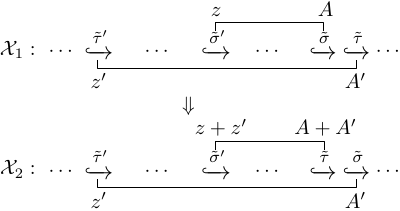}
  \caption{Case B.b}
  \label{fig:swap.nn2}
  \end{subfigure}
}
\opt{TVCG}{
\subfloat[{\footnotesize Case B.a}]{
\includegraphics[width=0.72\linewidth]{fig/swap.nn1}
\label{fig:swap.nn1}
}\\
\subfloat[\footnotesize Case B.b]{
\includegraphics[width=0.72\linewidth]{fig/swap.nn2}
\label{fig:swap.nn2}
}

}
  \caption{Vineyard algorithm, Case B ($\sxa$, $\sxc$ are both destroyers): 
  The pairs $(\sxb,\sxa)$, $(\sxd,\sxc)$ or their representatives change
  only when $\sxa\in\chn'$.
  We have two subcases based on whether $\sxb$ is before (Case B.a)
  or after (Case B.b) $\sxd$.}
  \label{fig:swap.nn}
\end{figure}

\begin{figure}[!tb]
  \centering
  \opt{SoCG,arXiv}{
  \captionsetup[subfigure]{justification=centering}

  \begin{subfigure}[t]{0.45\textwidth}
  \centering
  \includegraphics[width=\linewidth]{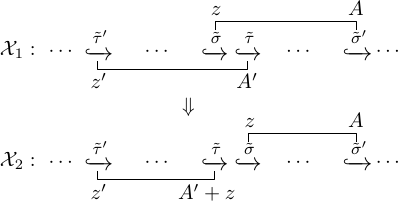}  
  \caption{Case C}
  \label{fig:swap.pn}
  \end{subfigure}
  \hspace{3em}
  \begin{subfigure}[t]{0.45\textwidth}
  \centering
  \includegraphics[width=\linewidth]{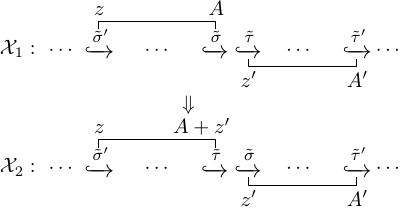}
  \caption{Case D}
  \label{fig:swap.np}
  \end{subfigure}
}

\opt{TVCG}{
\subfloat[\footnotesize Case C]{
\includegraphics[width=0.72\linewidth]{fig/swap.pn} 
\label{fig:swap.pn}
}
\hfill
\subfloat[\footnotesize Case D]{
\includegraphics[width=0.72\linewidth]{fig/swap.np}
\label{fig:swap.np}
}
}
  \caption{Vineyard algorithm, Case C ($\sxa$ a creator, $\sxc$ a destroyer)
  and Case D ($\sxa$ a destroyer, $\sxc$ a creator): 
  The pairs or their representatives change in Case C (resp.\ Case D) only when
  $\sxa\in\chn'$ (resp.\ $\sxa\in\cyc'$).}
  \label{fig:swap.pnnp}
\end{figure}

\begin{algr}{Vineyard Algorithm~\cite{cohen2006vines}}\label{alg:vineyard}Given a cell-wise filtration $\xfta$, the  pairs in $\Pers(\xfta)$
and all their representatives, 
the algorithm considers a swap of two consecutive cells $\sxa,\sxc$ in $\xfta$
(where $\sxa$ is not a face of $\sxc$)
that produces another cell-wise filtration $\xftb$, i.e.,
\begin{equation}\label{eqn:swap}
\xfta:\cdots\bullet\inctosp{\sxa}\bullet\inctosp{\sxc}\bullet\cdots\quad\Rightarrow\quad
\xftb:\cdots\bullet\inctosp{\sxc}\bullet\inctosp{\sxa}\bullet\cdots.
\end{equation}

Based on pairs in $\Pers(\xfta)$
and the representatives, the algorithm performs updates to obtain
pairs in $\Pers(\xftb)$
and the representatives. The updating process is as follows:
Any pair in $\Pers(\xfta)$ that does not involve  
$\sxa$ and $\sxc$  
is carried over to $\Pers(\xftb)$ with its representative unchanged.
For pairs involving $\sxa$ and $\sxc$, 
the update follows different procedures depending on whether
$\sxa$ and $\sxc$ are  creators or destroyers.
The resulting four cases, named A, B, C, and D, along with the updates to the pairing and representatives,
are illustrated in \Cref{fig:swap.pp,fig:swap.nn,fig:swap.pnnp}.
Notice the following: 
\begin{itemize}
\item
The cell paired with $\sxa$ (resp.\ $\sxc$) is always denoted
as $\sxb$ (resp.\ $\sxd$), and
the representative for the pair involving $\sxa$ (resp.\ $\sxc$) is always denoted
as $(\cyc,\chn)$ (resp.\ $(\cyc',\chn')$).
\item
Only under certain conditions do the pairing or representatives change 
in the four cases (e.g., $\sxa\in\cyc'$ in Case A).
We only illustrate those (sub)cases where the pairing or representatives
change.
\end{itemize}

\end{algr}

\begin{proof}[Sketch of the proof of \Cref{thm:pair-stable}]
We construct a map $\Phi$ as stated in the theorem
by the connections shown in \eqref{eq:pair-stab-prep-ov},
with associations of the intervals and pairs
characterized by \Cref{fact:rintv-crtpair},
\Cref{fact:fts-ftb},
and the Vineyard Algorithm.
Note that we still need to show that
the map $\Phi$ satisfies the conditions in the theorem,
e.g., we need to show that 
for each
$[\aG,\aG')\in\Pers_1(\fn)$
and its corresponding $[\bar{\aG},\bar{\aG}')=\Phi\big([\aG,\aG')\big)\in\Pers_1(\fns)$,
the distance between their  creator (resp.\ destroyer) vertices
is bounded.
For this, we in turn show that the distance between the corresponding
 creator (resp.\ destroyer) cells
is bounded.
Note that there could be some ``abrupt'' changes
in creator or destroyer cells over the swaps
{\blue as demonstrated in the Vineyard Algorithm.
For example, in \Cref{fig:swap.pp2},
the destroyer of 
the pair starting with $\sxa$ changes from
$\sxb$ to $\sxd$ after the swap,
while there is no clear bound on the distance between $\sxb$ and $\sxd$ in general.}
We utilize the assumptions of the theorem, and especially the fact that 
1-critical values of $\fn$ are well-separated,
to prove the bound on the distances.
Much of the effort in the proof is devoted to characterizing the
changes on the pairing over the swaps,
and how certain \emph{long} pairs (those corresponding to intervals in $\Pers(f)$)
interact with those \emph{short} pairs  (those not corresponding to intervals in $\Pers(f)$).
We present full details of the proof in 
\opt{nofull}{the supplementary material}\opt{full}{\Cref{sec:pair-stable-full-proof}}.
\end{proof}

\opt{full}{\subsection{Full details of the proof of \Cref{thm:pair-stable}}
\label{sec:pair-stable-full-proof}

The idea of the proof is to construct a map $\Phi$ as stated in the theorem
by the connections shown in \eqref{eq:pair-stab-prep-ov},
and then show that $\Phi$ satisfies the specified conditions.
All links in \eqref{eq:pair-stab-prep-ov}
other than the one marked by ``swaps''
are supported by concrete maps described in 
\Cref{fact:rintv-crtpair,fact:fts-ftb}.
The following fact provides the map for each swap.

\begin{fact}\label{obsv:swap-correspond}
For the swap in \eqref{eqn:swap},
there is a natural bijection 
$\swbj:\Pers(\xfta)\to\Pers(\xftb)$
such that for 
each $(\asx,\asxy)\in\Pers(\xfta)$ and 
$(\asx',\asxy')=\swbj\big((\asx,\asxy)\big)\in\Pers(\xftb)$,
if $\asx\not\in\{\sxa,\sxc\}$
and $\asxy\not\in\{\sxa,\sxc\}$,
then $(\asx,\asxy)=(\asx',\asxy')$.
Moreover, when $(\asx,\asxy)\neq(\asx',\asxy')$,
one of the following is true: 
\begin{itemize}
    \item 
    $\asx=\asx'$ and $\asxy\neq\asxy'$, where $\asxy,\asxy'\in\{\sxa,\sxc\}$;
    \item 
    $\asx\neq\asx'$ and $\asxy=\asxy'$, where $\asx,\asx'\in\{\sxa,\sxc\}$.
\end{itemize}
\end{fact}

\Cref{obsv:swap-correspond} says that
each pair in $\Pers(\xfta)$ not involving $\sxa$ and $\sxc$
stays the same after the swap.
Moreover, for a pair that does change after the swap,
only the cell involved in the swap would change,
and the other cell stays the same.
For example, in Case D illustrated in \Cref{fig:swap.np},
$(\sxb,\sxa)$ becomes $(\sxb,\sxc)$ 
and $(\sxc,\sxd)$ becomes $(\sxa,\sxd)$ after the swap,
and all other pairs stay the same.

Now, consider transforming $\ft$ to $\ftb$ by swaps using \Cref{alg:swap}.
The bijection of pairs $\swbj$  in \Cref{obsv:swap-correspond} over each swap
induces a bijection $\SWbjt:\Pers(\ft)\to\Pers(\ftt)$
for each $\ftt$.
Specifically, at the end of \Cref{alg:swap},
since $\ftt=\ftb$,  let $\SWbj:=\SWbj_{\ftb}$
denote the bijection from $\Pers(\ft)$ to $\Pers(\ftb)$.
It can be verified that
$\SWbj$ also induces a 
bijection between $\Pers_1(\ft)$ and $\Pers_1(\ftb)$.
As seen later, $\SWbj$ plays an important role in forming 
the map $\Phi$ in \Cref{thm:pair-stable}.
More concrete details regarding the construction of $\Phi$
shall be provided later.

As mentioned, besides constructing $\Phi$, we also need to show that 
it satisfies the conditions in \Cref{thm:pair-stable}.
To do this, we first prepare some definitions.

\begin{definition}[image/preimage]
Consider a certain time in \Cref{alg:swap}
with a temporary filtration $\ftt$.
For any $(\asx,\asxy)\in\Pers(\ft)$,
let $(\asx',\asxy')=\SWbjt\big((\asx,\asxy)\big)$.
We call $(\asx',\asxy')$ the \emph{image} of $(\asx,\asxy)$ in $\ftt$
and call $(\asx,\asxy)$ the \emph{preimage} of $(\asx',\asxy')$.
Moreover, 
we call $\asx'$ (resp.\ $\asxy'$) the \emph{image} of $\asx$ (resp.\ $\asxy$)
in $\ftt$,
and call $\asx$ (resp.\ $\asxy$) the \emph{preimage} of $\asx'$ (resp.\ $\asxy'$).
\end{definition}

\begin{definition}[long/short pairs]
A pair in $\Pers(\ft)$ is called a \emph{long} pair if it corresponds to an interval in $\Pers(\fn)$, and is called a \emph{short} pair otherwise; see \Cref{fact:rintv-crtpair}. 
Accordingly,
at any time in \Cref{alg:swap},
a pair in $\Pers(\ftt)$ is called  \emph{long} (resp.\ \emph{short})
if its preimage (in $\ft$)
is long (resp.\ short).
\end{definition}

\begin{definition}[partial order ``$\preceq$'']\label{dfn:porder}
Define a partial order ``$\preceq$'' on cells of $\cx$ such that
$\asx\preceq\asxy$ iff $\ind(\asxy)\leq\ind(\asx)$
and $\indb(\asx)\leq\indb(\asxy)$.
We also write $\asx\prec\asxy$ if $\asx\preceq\asxy$
and $\asx\neq\asxy$.
\end{definition}

The below fact follows directly from \Cref{dfn:porder}:
\begin{fact}\label{fact:swap-by-order}
Two cells 
$\asx$, $\asxy$ 
are swapped 
in line \ref{ln:swap} of \Cref{alg:swap}
if and only if 
$\asx\prec\asxy$. 
\end{fact}

\begin{definition}[up-/down-set]
For any set $S\subseteq\cx$ of cells,
the \emph{up-set} of $S$, denoted $\us(S)$,
is the set of cells greater than or equal to some cell in $S$
in the order $\preceq$,
i.e., 
\[
\us(S):=\{\asx\in\cx\mid\exists\,\asxy\in S\text{, }\asxy\preceq\asx\}.
\]
The \emph{down-set} of $S$, denoted $\ds(S)$,
is the set of cells less than or equal to some cell in $S$
in the order.
\end{definition}

For a singleton set $\{\asx\}$, we write $\us(\asx)$ and $\ds(\asx)$
instead of $\us(\{\asx\})$ and $\ds(\{\asx\})$.
Also,
when applying up- and down-sets repeatedly, we omit parentheses and
 write $\ud(S)$ instead of $\us(\ds(S))$.

\begin{definition}[image sequence; active/passive update]
For a $\asx\in\cx$,
let $\ims{\asx}=\asx_0,\asx_1,\ldots,\asx_{\seqc{\asx}}$ be the sequence of different images of $\asx$
under the swaps in \Cref{alg:swap}, where $\asx_0=\asx$.
For each consecutive $\asx_{\idi-1}$, $\asx_{\idi}$ in $\ims{\asx}$,
we say that $\asx_{\idi-1}$ is \emph{actively updated} to $\asx_{\idi}$, if
$\asx_{\idi-1}$ is mapped to $\asx_{\idi}$ by the bijection $\swbj$
over a swap
where $\asx_{\idi-1}$ precedes $\asx_{\idi}$ before the swap;
we say $\asx_{\idi-1}$ is \emph{passively updated} to $\asx_{\idi}$ 
if $\asx_{\idi-1}$ succeeds $\asx_{\idi}$ before the swap;
see \Cref{fig:act-pass}.
\end{definition}

\begin{figure}[!tb]
  \centering
  \opt{SoCG,arXiv}{\includegraphics[width=0.76\linewidth]{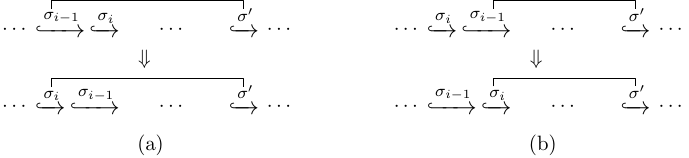}}
  \opt{TVCG}{
  \subfloat[]{\includegraphics[width=0.55\linewidth]{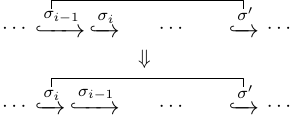}}\\
  \subfloat[]{\includegraphics[width=0.55\linewidth]{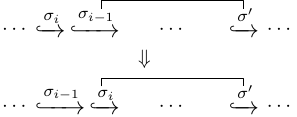}}
    }
  \caption{(a) The creator $\asx_{\idi-1}$ of a pair is actively updated to $\asx_{\idi}$;
  (b) the creator $\asx_{\idi-1}$ is passively updated to $\asx_{\idi}$.
  The active and passive update of destroyers is similar.
  }
  \label{fig:act-pass}
\end{figure}

We then prove several facts, including \Cref{prop:no-two-passive,prop:imgseq,prop:S-sigma-DUDU,prop:DUDU-f-range,prop:long-pair-no-swap}, that shall be useful for the remaining justification.
For example, \Cref{prop:no-two-passive,prop:imgseq,prop:S-sigma-DUDU}
characterize properties of the image sequence $\ims{\asx}$ of a cell $\asx$,
and \Cref{prop:long-pair-no-swap} states that
no two cells in  long pairs are swapped in \Cref{alg:swap}
under the assumptions of \Cref{thm:pair-stable}.

\begin{proposition}\label{prop:no-two-passive}
Consider a cell $\asx\in\cx$.
Let $\asx_{\idi}$ be any cell in $\ims{\asx}$
 such that 
$\asx_{\idi-1}$ is passively updated to $\asx_{\idi}$. 
If $\idi<{\seqc{\asx}}$,
then $\asx_{\idi}$ is actively updated to $\asx_{\idi+1}$.
\end{proposition}
\begin{proof}
Suppose that $\asx_{\idi}$ is not actively 
updated to another cell
after $\asx_{\idi-1}$ is passively updated to $\asx_{\idi}$.
Then, after the iteration of \Cref{alg:swap}
where $\asx_{\idi}$ is the active cell,
$\asx_{\idi}$ is finalized and never participates
in swaps.
We then have $\asx_{\idi}=\asx_{\seqc{\asx}}$, which is a contradiction. 
\end{proof}

\begin{proposition}\label{prop:imgseq}
Consider a cell $\asx\in\cx$.
Let $\asx_\pasc{\asx}$ be the cell in 
$\ims{\asx}=\asx_0,\asx_1,\ldots,\asx_{\seqc{\asx}}$
with the smallest $\pasc{\asx}$
such that 
$\asx_{\pasc{\asx}-1}$ is passively updated to $\asx_{\pasc{\asx}}$.    
The following hold.
\opt{arXiv}{\begin{enumerate}[label=(\alph*)]}
\opt{SoCG}{\begin{enumerate}[(a)]}
\opt{TVCG}{\begin{enumerate}\renewcommand{\theenumi}{\alph{enumi}}\renewcommand{\labelenumi}{(\theenumi)}}
    \item\label{itm:imgseq-a}
    Suppose $\pasc{\asx}>1$.
    Then, for any $\asx_{\idi}$ in $\ims{\asx}$ such that 
    $\asx_{\idi-1}$ is actively updated to $\asx_{\idi}$,
    one has $\asx_{\idi}\in\ds(\asx)$;
    for any $\asx_{\idi}$ such that 
    $\asx_{\idi-1}$ is passively updated to $\asx_{\idi}$,
    one has $\asx_{\idi}\in\ud(\asx)$.

    \item\label{itm:imgseq-b}
    Suppose $\pasc{\asx}=1$.
    Then, for any $\asx_{\idi}$ in $\ims{\asx}$ such that 
    $\asx_{\idi-1}$ is actively updated to $\asx_{\idi}$,
    one has $\asx_{\idi}\in\du(\asx)$;
    for any $\asx_{\idi}$ such that 
    $\asx_{\idi-1}$ is passively updated to $\asx_{\idi}$,
    one has $\asx_{\idi}\in\udu(\asx)$.
\end{enumerate}
\end{proposition}
\begin{proof}[Proof of \Cref{prop:imgseq}.\opt{SoCG,TVCG}{(}\ref{itm:imgseq-a}\opt{SoCG,TVCG}{)}]
First, for any $\idi<\pasc{\asx}$, we have 
$\asx_{\idi}\preceq\asx_{\idi-1}$
because $\asx_{\idi-1}$ is actively updated to $\asx_{\idi}$.
Hence, $\asx_{\pasc{\asx}-1}\preceq\cdots\preceq\asx_{0}=\asx$,
meaning that $\asx_0,\ldots,\asx_{\pasc{\asx}-1}\in\ds(\asx)$.

We then show by induction that for any $\idi\geq\pasc{\asx}$
s.t\ 
$\asx_{\idi-1}$ is actively updated to $\asx_{\idi}$,
$\asx_{\idi}\in\ds(\asx)$:
\begin{itemize}
    \item Base case ($\idi=\pasc{\asx}+1$): We consider $\asx_{\pasc{\asx}+1}$
    as  base case
    because $\asx_{\pasc{\asx}-1}$ is passively updated to $\asx_{\pasc{\asx}}$
    meaning that 
    $\asx_{\pasc{\asx}}$ is actively updated to $\asx_{\pasc{\asx}+1}$
    by \Cref{prop:no-two-passive}.
    We first have $\indb(\asx_{\pasc{\asx}+1})\leq \indb(\asx_{\pasc{\asx}})$ because
    $\asx_{\pasc{\asx}+1}\preceq\asx_{\pasc{\asx}}$.
    We also have $\indb(\asx_{\pasc{\asx}})\leq \indb(\asx)$ because $\asx$ has been
    finalized in the iteration where $\asx_{\pasc{\asx}}$ is active.
    This means that $\indb(\asx_{\pasc{\asx}+1})\leq \indb(\asx)$.
    We also have $\ind(\asx_{\pasc{\asx}+1})\geq \ind(\asx_{\pasc{\asx}-1})$
    because $\asx_{\pasc{\asx}}$ swaps with $\asx_{\pasc{\asx}-1}$ first
    and then $\asx_{\pasc{\asx}+1}$ in \Cref{alg:swap}.
    Since
    $\ind(\asx_{\pasc{\asx}-1})\geq \ind(\asx)$ because
    $\asx_{\pasc{\asx}-1}\preceq\asx$,
    we have $\ind(\asx_{\pasc{\asx}+1})\geq \ind(\asx)$.
    This means that $\asx_{\pasc{\asx}+1}\preceq\asx$.

    \item Inductive step ($\asx_{\idi-1}$ is actively updated to $\asx_{\idi}$ where $i>\pasc{\asx}+1$):
    We have $\asx_{\idi}\preceq\asx_{\idi-1}$.
    If $\asx_{\idi-2}$ is actively updated to $\asx_{\idi-1}$, 
    then by the inductive hypothesis, $\asx_{\idi-1}\preceq\asx$,
    meaning that $\asx_{\idi}\preceq\asx$
    and we have finished the proof.
    So suppose that $\asx_{\idi-2}$ is passively updated to $\asx_{\idi-1}$.
    Notice that by \Cref{prop:no-two-passive},
    $\asx_{\idi-3}$ is actively updated to $\asx_{\idi-2}$,
    and hence
     $\asx_{\idi-2}\preceq\asx$
     by the inductive hypothesis.
    Then, since $\asx_{\idi-1}$  swaps with $\asx_{\idi-2}$ first and then $\asx_{\idi}$
    in \Cref{alg:swap},
    showing that $\asx_{\idi}\preceq\asx$ is similar to what is done 
    in the base case.
\end{itemize}
Now, consider any $\asx_{\idi}$ s.t.\ 
    $\asx_{\idi-1}$ is passively updated to $\asx_{\idi}$.
We first have
$\asx_{\idi}\in\us(\asx_{\idi-1})$.
We also have either 
$\idi-1=0$ or $\asx_{\idi-2}$ is actively updated to $\asx_{\idi-1}$
by \Cref{prop:no-two-passive}.
Either way, $\asx_{\idi-1}\in\ds(\asx)$.
Then, $\asx_{\idi}\in\ud(\asx)$.
\end{proof}
\begin{proof}[Proof of \Cref{prop:imgseq}.\opt{SoCG,TVCG}{(}\ref{itm:imgseq-b}\opt{SoCG,TVCG}{)}]
It can be shown by induction that $\asx_{\idi}\in\ds(\asx_1)$
for any $\idi$
s.t\ 
$\asx_{\idi-1}$ is actively updated to $\asx_{\idi}$.
The detailed arguments are similar to those in 
the proof of \Cref{prop:imgseq}.\ref{itm:imgseq-a} and are omitted.
We then have
$\asx_{\idi}\in\du(\asx)$ 
for any such $\asx_{\idi}$
because $\asx_{1}\in\us(\asx)$.
It also follows that 
$\asx_{\idi}\in\udu(\asx)$
for any $\asx_{\idi}$ s.t.\ 
$\asx_{\idi-1}$ is passively updated to $\asx_{\idi}$.

\end{proof}

\begin{proposition}\label{prop:S-sigma-DUDU}
For any $\asx\in\cx$,    
cells in $\ims{\asx}$ belong to $\udu(\asx)$.
Moreover, any cell that swaps with a cell of $\ims{\asx}$ 
in \Cref{alg:swap} belongs to
$\dudu(\asx)$.
\end{proposition}
\begin{proof}
The fact that
cells in $\ims{\asx}$ belong to $\udu(\asx)$ follows almost immediately from 
\Cref{prop:imgseq}.
The only case that \Cref{prop:imgseq} does not cover is where
$\pasc{\asx}$ does not exist because either $\seqc{\asx}=0$
or $\asx_{\idi-1}$ is actively updated to $\asx_{\idi}$
for any $\idi\leq\seqc{\asx}$.
However, if this is true, then it can be easily shown that 
$\asx_{\idi}\in\ds(\asx)$
for any $\idi$, where $\ds(\asx)\subseteq\udu(\asx)$.
By \Cref{fact:swap-by-order},
any cell that swaps with a cell $\asxy$ in \Cref{alg:swap}
is either in $\us(\asxy)$ or $\ds(\asxy)$.
We then have that any cell that swaps with a cell in $\udu(\asx)$
belongs to either $\uudu(\asx)=\udu(\asx)\subseteq\dudu(\asx)$
or $\dudu(\asx)$.
\end{proof}

The below fact, which is used to prove \Cref{prop:DUDU-f-range}, follows directly from the construction of a cell-wise filtration.
\begin{fact}\label{fact:ind-fn}
For any $\asx,\asxy\in\cx$, $\ind(\asx)\leq\ind(\asxy)$ implies that
$\fn(\asx)\leq\fn(\asxy)$. This is also true for $\indb$ and $\fnb$.
\end{fact}

\begin{proposition}\label{prop:DUDU-f-range}
For any $\asx\in\cx$ and any $\asxy\in\dudu(\asx)$, $|\fn(\asx)-\fn(\asxy)|\leq4\eps$.
\end{proposition}
\begin{proof}
For any $\asxy\in\dudu(\asx)$, there exist $\asxy_1,\asxy_2,\asxy_3$
s.t.\ $\asxy_1\in\us(\asx)$, $\asxy_2\in\ds(\asxy_1)$, $\asxy_3\in\us(\asxy_2)$,
and $\asxy\in\ds(\asxy_3)$.
First, by results in \Cref{sec:barcode-stability}, we have $|\fn-\fnb|\leq\eps$,
meaning that
\[\fnb(\asx)\geq \fn(\asx)-\eps.\]
Since $\asx\preceq\asxy_1$, we have
\[\indb(\asxy_1)\geq\indb(\asx).\]
By \Cref{fact:ind-fn}, we have
\[\fnb(\asxy_1)\geq\fnb(\asx)\geq\fn(\asx)-\eps.\]
We also have
\[\fn(\asxy_1)\geq\fnb(\asxy_1)-\eps\geq\fn(\asx)-2\eps.\]
Since $\asxy_2\preceq\asxy_1$, we have
\[\fn(\asxy_2)\geq\fn(\asxy_1)\geq\fn(\asx)-2\eps.\]
We also have
\[\fnb(\asxy_2)\geq\fn(\asxy_2)-\eps\geq\fn(\asx)-3\eps.\]
Since $\asxy_2\preceq\asxy_3$, we have
\[\fnb(\asxy_3)\geq\fnb(\asxy_2)\geq\fn(\asx)-3\eps.\]
We also have
\[\fn(\asxy_3)\geq\fnb(\asxy_3)-\eps\geq\fn(\asx)-4\eps.\]
Finally, since $\asxy\preceq\asxy_3$, we have
\[\fn(\asxy)\geq\fn(\asxy_3)\geq\fn(\asx)-4\eps.\]
Similarly,
we have $\fn(\asxy)\leq\fn(\asx)+4\eps$,
which means that $|\fn(\asx)-\fn(\asxy)|\leq4\eps$.
\end{proof}

\begin{proposition}\label{prop:long-pair-no-swap}
 Under the assumptions of \Cref{thm:pair-stable}, 
no two cells in  long pairs are swapped in \Cref{alg:swap}.
\end{proposition}
\begin{proof}
Suppose instead that 
two cells $\asx',\asxy'$ in long pairs are swapped in \Cref{alg:swap}.
Let $\asx'\in\ims{\asx}$ and $\asxy'\in\ims{\asxy}$,
where $\asx,\asxy$ are in long pairs of $\Pers(\ft)$.
By \Cref{prop:S-sigma-DUDU}, $\asx'\in\dudu(\asx)$ and
$\asx'\in\dudu(\asxy)$.
Then, by \Cref{prop:DUDU-f-range},
$|\fn(\asx')-\fn(\asx)|\leq4\eps$ and
$|\fn(\asx')-\fn(\asxy)|\leq4\eps$.
By triangular inequality, $|\fn(\asx)-\fn(\asxy)|\leq8\eps$.
Also,
by \Cref{fact:rintv-crtpair}, $\fn(\asx),\fn(\asxy)$ are distinct critical 
values of $\fn$.
Then, by assumptions of \Cref{thm:pair-stable}, 
$|\fn(\asx)-\fn(\asxy)|>8\eps$,
which is a contradiction.
\end{proof}

We then define some notations used throughout the justification.

\begin{notation*}
Throughout,
let $(\csx,\dsx)\in\Pers_1(\ft)$ be an arbitrary long 1-pair,
and let $(\csxi,\dsxi)\in\Pers_1(\ftt)$ denote the image of $(\csx,\dsx)$
during the execution of \Cref{alg:swap}.
\end{notation*}

\begin{notation*}
Consider a set of cells $S\subseteq\cx$. 
At a certain time in \Cref{alg:swap},
let $\pend{S}$ denote the set of pending cells in $S$;
let $\rg_{\Xcal}(S)$ be the subsequence of cells in the filtration $\Xcal$ 
(where $\Xcal$ could be $\ft$ or $\ftt$)
that starts with the leftmost cell in $S$ 
and ends with the rightmost cell in $S$.
Throughout, let 
\[\R{\csx}:=\rg_\ft(\dudu(\csx)))\text{ and  }\Rp{\csx}:=\rg_\ftt(\ds(\pend{\udu(\csx)})).\]
Notice that $\Rp{\csx}$ is dynamically changing in \Cref{alg:swap}
while $\R{\csx}$ is fixed.
\end{notation*}

Two critical facts 
that lead to the proof of \Cref{thm:pair-stable}
are \Cref{prop:long-pair-cr-by-path,prop:dsx-st-dsx-close}, which, roughly speaking,
state that images of $\csx$ (resp.\ $\dsx$) are always connected to  $\csx$
(resp.\ $\dsx$)
by some ``generalized paths'' (see \Cref{dfn:gen-path}) 
indicating that 
these images are close to  $\csx$ (resp.\ $\dsx$).
Several facts, including
\Cref{prop:R-swap-w-self,prop:short-pair-rep,prop:S-tau-img},
help prove the two lemmas.

\begin{proposition}\label{prop:R-swap-w-self}
At any time in \Cref{alg:swap},
$\Rp{\csx}\subseteq\R{\csx}$
and any cell that swaps with a cell in $\Rp{\csx}$ is also in $\Rp{\csx}$.
\end{proposition}
\begin{proof}
Consider the beginning of an iteration of \Cref{alg:swap} where a cell $\asx$ is active.
We have the following cases:
\begin{itemize}
    
    \item $\asx\in\Rp{\csx}$: There are the following subcases:
    \begin{itemize}
    \item $\asx\in\ds(\pend{\udu(\csx)})$:
    We have that $\ds(\asx)$ contains all cells that shall be swapped with $\asx$ 
    and  $\ds(\asx)\subseteq\ds(\pend{\udu(\csx)})\subseteq\Rp{\csx}$.

    \item $\asx\not\in\ds(\pend{\udu(\csx)})$:
    After $\asx$ is swapped out of $\Rp{\csx}$ (so that $\asx\not\in\Rp{\csx}$
    and $\asx$ is to the right of $\Rp{\csx}$), it shall never be swapped 
    with a cell in $\Rp{\csx}$.

    \end{itemize}

    \item $\asx\not\in\Rp{\csx}$: There are the following subcases:
    \begin{itemize}
        \item   $\asx$ is to the right of $\Rp{\csx}$:
    We have that all cells that shall be swapped with $\asx$ are also to the right of 
    $\Rp{\csx}$ and hence are not in $\Rp{\csx}$.
    \item 
    $\asx$ is to the left of $\Rp{\csx}$:
    Let $\asxy$ be the leftmost cell of $\ds(\pend{\udu(\csx)})$.
    Notice that $\asxy$ is also the leftmost cell of $\pend{\udu(\csx)}$. 
    The reason is that, if $\asxy\not\in\pend{\udu(\csx)}$,
    then for any $\asxy'\in\pend{\udu(\csx)}$,
    we have $\ind(\asxy')>\ind(\asxy)$.
    This means that $\asxy\not\in\ds(\asxy')$
    for any $\asxy'\in\pend{\udu(\csx)}$,
    contradicting that $\asxy\in\ds(\pend{\udu(\csx)})$.
    Then, $\asx$ can never be swapped inside of $\Rp{\csx}$ because
    if this happens, then $\asx$ must be swapped with $\asxy$.
    This means that $\asx\in\us(\asxy)$.
    Since $\asxy\in\pend{\udu(\csx)}$,
    we have $\asx\in\pend{\udu(\csx)}$.
    However, this contradicts the fact that 
    $\asxy$ is the leftmost cell of $\pend{\udu(\csx)}$.
    \end{itemize}

\end{itemize}

The fact that $\Rp{\csx}\subseteq\R{\csx}$
at any time in \Cref{alg:swap} also follows from the above analysis.
\end{proof}

\begin{definition}[$q$-path; 1-2-path]\label{dfn:gen-path}
For any $p$-cells $\asx,\asx'\in\cx$ and $q\geq p$,
a \emph{$q$-path} connecting $\asx$ and $\asx'$
is a sequence of $q$-cells $\asxy_0,\asxy_1,\ldots,\asxy_k$
such that  $\asx$ is a face of $\asxy_0$, $\asx'$ is a face of $\asxy_k$, and
any two $\asxy_{i},\asxy_{i+1}$ share a common  $(q-1)$-face.
Moreover, a \emph{1-2-path} connecting two 1-cells $\asx$ and $\asx'$
is a concatenation of 1-paths and 2-paths
satisfying the following: (1) the sequence of cells 
start (resp.\ end) with a coface of $\asx$ (resp.\ $\asx'$);
(2) at each transition between a 1‑cell and a 2‑cell, the 1‑cell is a face of the 2‑cell.
\end{definition}

\begin{proposition}\label{prop:short-pair-rep}
At any time in \Cref{alg:swap}, 
any short 1-pair of $\Pers(\ftt)$  starting with a cell in $\Rp{\csx}$
has a representative $(\cyc,\chn)$ that satisfies the following: 
(1) $\chn$ consists of cells
in $\R{\csx}$; (2) any two cells in $\chn$ are  connected by a 2-path
consisting of cells in $\R{\csx}$.
\end{proposition}

Proving \Cref{prop:short-pair-rep} relies on the below fact, which follows directly
from the property of an apparent pair.
\begin{fact}\label{prop:short-rep-init}
Any short 1-pair $(\asx,\asxy)$ of $\Pers(\ft)$ has 
a representative $(\cyc,\chn)$ where $\chn=\{\asxy\}$.
\end{fact}

\begin{proof}[Proof of \Cref{prop:short-pair-rep}]
We use proof by induction. 
Initially, since $\ftt=\ft$,
the \lcnamecref{prop:short-pair-rep} is true because of \Cref{prop:short-rep-init}.
Now suppose that 
the \lcnamecref{prop:short-pair-rep} is true at a certain time in \Cref{alg:swap}.
We only need to show that it is still true after any  swap involving 
a short 1-pair starting with a cell in $\Rp{\csx}$.
Specifically,
let $(\asx,\asx')$ be 
such a short 1-pair 
that is involved in a swap
where $\asx\in\Rp{\csx}$,
and let $(\cyc,\chn)$ be
a representative for $(\asx,\asx')$ 
satisfying the condition in \Cref{prop:short-pair-rep}.

First, assume that the swap does not involve the creator or destroyer of a long pair.
We have the following cases:
\begin{itemize}
    \item 
    The creator $\asx$ is involved in a swap:
    Let $\asx$ be swapped with a cell $\asxy$.
    The only case where the representative for $(\asx,\asx')$ may change 
    is Case A of \Cref{alg:vineyard}, where 
    $\asxy$ is also a 1-cell and a creator.
    Since $\asxy\in\Rp{\csx}$ by \Cref{prop:R-swap-w-self},
    let $(\cyc',\chn')$ be a representative for the pair of $\asxy$ satisfying 
    the condition in \Cref{prop:short-pair-rep}.
    Notice that the representative for the pair of $\asx$ or $\asxy$ may change to $(\cyc+\cyc',\chn+\chn')$ after the swap.
    However, we must have $\chn+\chn'$ also satisfies the condition in \Cref{prop:short-pair-rep}.
    For example, suppose Case A.a happens where $\asxy$ precedes $\asx$ before the swap.
    We have $\asxy\in\cyc=\partial(\chn)$, meaning that $\asxy$ is the face of a cell $\asxy^\circ\in\chn$.
    We also have  $\asxy\in\cyc'=\partial(\chn')$ by definition so that 
    $\asxy$ is the face of a cell $\asxy^\bullet\in\chn'$.
    Since $\asxy^\circ,\asxy^\bullet$ share a common face $\asxy$,
     a cell $\varsigma\in\chn$ and a cell
     $\varsigma'\in\chn'$ can then be  connected by joining the  2-path
    connecting  $\varsigma$ and
    $\asxy^\circ$ with the 2-path connecting $\asxy^\bullet$ and $\varsigma'$.
    Also notice that in Case D of \Cref{alg:vineyard}, the pair $(\asx,\asx')$ may 
    become $(\asxy,\asx')$ whose representative stays the same. 
    But we still have $\asxy\in\Rp{\csx}$ and the  \lcnamecref{prop:short-pair-rep} 
    is still true.

    \item 
    The destroyer $\asx'$ is involved in a swap:
    Let $\asx'$ be swapped with a cell $\asxy'$.
    If $\asxy'$  is a creator cell, then 
    the pair $(\asx,\asx')$ and its representative do not change over the swap because
    $\asx'$ is a 2-cell but the cubical 2-complex $\cx$ does not have a 2-cycle
    (see \Cref{fig:swap.pnnp}).
    So assume that $\asxy'$ is a destroyer.
    Moreover,  assume that $\asxy'$ is a 2-cell because
    otherwise $(\asx,\asx')$ and its representative
    cannot change over the swap.
    Let
    $(\asxy,\asxy')\in\Pers(\ftt)$ be the 1-pair containing $\asxy'$
    with a representative $(\cyc',\chn')$.
    There are the following cases:
    \begin{itemize}
    \item $\asx'\in\Rp{\csx}$:
    By \Cref{prop:R-swap-w-self}, $\asxy'\in\Rp{\csx}$.
    Notice that there could be a single pair in $\Pers(\ft)$ that  ends with
    the leftmost cell in $\Rp{\csx}$ and starts with the cell
    immediately before, and $(\asxy,\asxy')$ could be this pair, in which case $\asxy\not\in\Rp{\csx}$.
    However, since $\asxy$ is never swapped with another cell in $\Rp{\csx}$
    by \Cref{prop:R-swap-w-self}, the 2-chain $\chn'$ can never contain a cell in $\Rp{\csx}$
    other than $\asxy'$, and 2-chains in the representatives of other 1-pairs starting with a cell in $\Rp{\csx}$ can never contain $\asxy'$.
    Hence, $\chn\intersect\chn'=
    \emptyset$  
    and  swapping $\asx',\asxy'$ does not change
    $(\asx,\asx')$ and its representative\footnote{There could 
    also be another corner case with a pair starting with the rightmost cell
    of $\Rp{\csx}$ and ending with a cell $\varsigma$ immediately after. Such a corner case
    can be simply fixed by including $\varsigma$ into $\Rp{\csx}$.
    }
     (see Case B of \Cref{alg:vineyard}).
    So assume $\asxy\in\Rp{\csx}$ and $(\cyc',\chn')$ satisfies 
    the condition in \Cref{prop:short-pair-rep}.
    Then, while the
    representative for one of the pairs 
    may change to $(\cyc+\cyc',\chn+\chn')$ after the swap,
    $\chn+\chn'$ must also satisfy the condition in \Cref{prop:short-pair-rep}.
    This is because $\chn\intersect\chn'\neq\emptyset$
    and hence any cell in $\chn$ is also  connected by a 2-path to any cell in $\chn'$
    via a common cell in $\chn\intersect\chn'$.

    \item $\asx'\not\in\Rp{\csx}$: By \Cref{prop:R-swap-w-self}, $\asxy'\not\in\Rp{\csx}$. There are the following cases:
        \begin{itemize}
        \item $\asxy\in\Rp{\csx}$: Assume $(\cyc',\chn')$ satisfies 
    the condition in \Cref{prop:short-pair-rep}.
    Then, while the
    representative for one of the pairs 
    may change to $(\cyc+\cyc',\chn+\chn')$ after the swap,
    $\chn+\chn'$ still satisfies the condition in the \lcnamecref{prop:short-pair-rep}
    because $\chn\intersect\chn'\neq\emptyset$.

        \item $\asxy\not\in\Rp{\csx}$: 
        Notice that $(\asxy,\asxy')$ could be the image of
        the pair in $\Pers(\ft)$ that ends with
    the leftmost cell in $\Rp{\csx}$ as described previously, in which case
        $\asxy$ is to the left of $\Rp{\csx}$.
        However, swapping $\asx',\asxy'$ still does not change
        $(\asx,\asx')$ and its representative as argued previously.
        So assume that $\asxy$ is to the right of $\Rp{\csx}$.
        Since $\asx\in\Rp{\csx}$, we have that $\asx$
        is to the left of $\asxy$.
        Then, by Case B of \Cref{alg:vineyard},
        while the destroyer of the pair $(\asx,\asx')$ may change
        after the swap, its representative stays the same.
        \end{itemize}
    \end{itemize}
\end{itemize}

Now, assume that the swap does involve the creator or destroyer of a long pair,
and notice that this could only be $\csxi$
(see proofs of \Cref{prop:R-swap-w-self,prop:long-pair-no-swap}).
Consider the following cases:
\begin{itemize}
    \item $\asx$ swaps with $\csxi$:
    We have that $\asx'$ is to left of $\dsxi$.
    Then, although the creator of the short pair $(\asx,\asx')$ may change,
    its representative  stays the same (see \Cref{fig:swap.pp}).
    \item $\asx'$ swaps with $\csxi$:
    Since $\asx',\csxi$ are in different  dimensions,
    the pairing and representatives have no change after the swap.
    \qedhere\opt{TVCG}{\hfill\IEEEQEDhere}
\end{itemize}
\end{proof}

\begin{lemma}\label{prop:long-pair-cr-by-path}
At any time in \Cref{alg:swap}, there is a 1-2-path connecting
$\csx$ and $\csxi$ consisting of cells in $\R{\csx}$.
\end{lemma}
\begin{proof}
We use proof by induction. Initially, $\csx=\csxi$
and the \lcnamecref{prop:long-pair-cr-by-path} is obviously true.
Now, consider a swap involving $\csxi$.
Since $\csxi\in\Rp{\csx}$,
by \Cref{prop:R-swap-w-self,prop:long-pair-no-swap,prop:S-sigma-DUDU},
$\csxi$ can only swap with a cell $\asx\in\Rp{\csx}$ that is in a short pair.
We have the following cases.
\begin{itemize}
    \item $\asx$ is a creator:
    Assume that $\asx$ is a 1-cell because otherwise there cannot be any change to 
    the pair $(\csxi,\dsxi)$ after the swap.
    Let $(\asx,\asxy)$ be the short pair containing $\asx$.
    We have that the only case where 
    the pair $(\csxi,\dsxi)$ changes is Case A.b of \Cref{alg:vineyard},
    where the image of $\csx$ becomes $\asx$.
    Since $\asxy$ must precede $\dsxi$ in $\ftt$,
    we have that $\csxi$ precedes $\asx$ before the swap.
    Since $\asx\in\Rp{\csx}$, 
    by \Cref{prop:short-pair-rep},
    $(\asx,\asxy)$ has
    a representative $(\cyc,\chn)$ such that any two 2-cells in $\chn$ are connected by a 2-path
    consisting of cells in $\R{\csx}$.
    Since $\asx,\csxi\in\cyc=\partial(\chn)$,
    $\asx$ and $\csxi$ are both faces of some 2-cells in $\chn$.
    Then,
    there is 
    a 2-path connecting
    $\asx$ and $\csxi$
    consisting of cells in $\R{\csx}$.
    This means that there is a still 1-2-path connecting
    $\csx$ and $\asx$ consisting of cells in $\R{\csx}$.

    \begin{figure}[tb!] 
    \centering 
    \opt{SoCG,arXiv}{\includegraphics[width=0.3\textwidth]{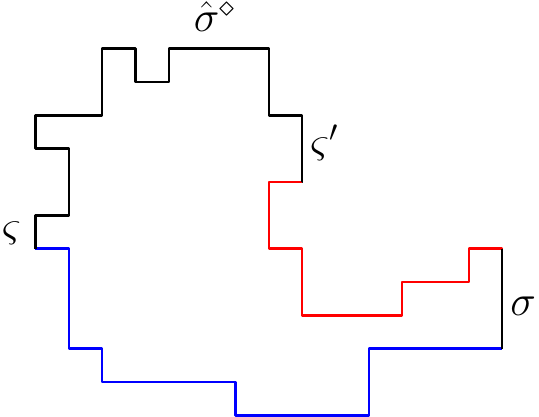}}
    \opt{TVCG}{\includegraphics[width=0.25\textwidth]{fig/sigma-to-varsigma.pdf}}
    \caption{Illustration of the cycle $z$ for the proof of \Cref{prop:long-pair-cr-by-path},
    where we traverse from the two vertices of $\sigma$ to reach $\varsigma$ 
    and $\varsigma'$ through the blue and red paths.
    }
    \label{fig:sigma-to-varsigma} 
\end{figure}

    \item $\asx$ is a destroyer: In Case D of \Cref{alg:swap} (i.e., $\asx$ precedes
    $\csxi$ before swap), 
    the pair $(\csxi,\dsxi)$ becomes $(\asx,\dsxi)$,
    i.e., the image of $\csx$ becomes $\asx$.
    In this case, we show that there is a 1-path connecting $\asx$ and $\csxi$
    consisting of cells in $\Rp{\csx}$
    so that there is still a
    1-2-path connecting
    $\csx$ and $\asx$ consisting of cells in $\R{\csx}$.
    Let $(\cyc,\chn)$ be
    a representative for $(\csxi,\dsxi)$ before the swap.
    We have that $\asx\in\cyc$.
    Let $\asxy^\circ$ be the leftmost cell of $\Rp{\csx}$.
    We show that there is a 1-path connecting $\asx$ and $\csxi$
    consisting of cells of  $\Rp{\csx}$
    between $\asxy^\circ$ and $\csxi$.
    Use proof by contradiction and suppose there is not such a path.
    Then, take the two vertices of the 1-cell $\asx$ and ``traverse'' to two
    adjacent 1-cells on $\cyc$.
    We can do such a traversal on $\cyc$ because $\cyc$ is a 1-cycle
    which means that any vertex adjacent to a 1-cell in $\cyc$
    must be adjacent to an even number of 1-cells in $\cyc$~\cite{hatcher2002algebraic}
    (so there must be an Eulerian tour).
    Since $\cyc$ contains 1-cells  before $\csxi$ in $\ftt$,
    we continue the traversal until  reaching two 1-cells $\varsigma,\varsigma'$
    that are before $\asxy^\circ$ in $\ftt$,
    on the two ends (see \Cref{fig:sigma-to-varsigma}). 
    Notice that during the process, we cannot reach 
    $\csxi$ on either end because otherwise we have 
    a 1-path connecting $\asx$ and $\csxi$
    consisting of cells of  $\Rp{\csx}$
    between $\asxy^\circ$ and $\csxi$.
    The two ends of the traversal also cannot meet because otherwise
    $\asx$ would be in a cycle consisting of cells before $\asx$
    in $\ftt$, contradicting the fact that $\asx$ is a destroyer in $\ftt$.
    Since $\varsigma,\varsigma'$ are connected by cells before 
    $\csxi$ in $\ftt$,
    we have that 
    $\varsigma,\varsigma'$
    must also be connected by cells before $\asxy^\circ$ in $\ftt$.
    The reason is that, if 
    $\varsigma,\varsigma'$
    are not connected by cells before $\asxy^\circ$ in $\ftt$,
    since $\varsigma,\varsigma'$ are connected when reaching $\csxi$,
    there must a 0-pair starting with a cell before $\asxy^\circ$
    and ending with a cell after $\asxy^\circ$
    by the property of persistence.
    However, such a short pair does not exist (see proof of \Cref{prop:short-pair-rep}).
    Now,
    since $\varsigma,\varsigma'$ are connected by cells before $\asxy^\circ$ in $\ftt$,
     along with the cells obtained from the traversal,
    we  have a  1-cycle containing $\asx$ where the other cells are before $\asx$ in $\ftt$.
    This contradicts the fact that $\asx$ is a destroyer.
    \qedhere\opt{TVCG}{\hfill\IEEEQEDhere}
\end{itemize}
\end{proof}

 We have the following fact regarding the images of the cell $\dsx$.

\begin{proposition}\label{prop:S-tau-img}
In \Cref{alg:swap},
image of $\dsx$  can only change once to  
another cell in $\us(\dsx)$.
\end{proposition}
\begin{proof}
Suppose that at a certain time in \Cref{alg:swap},
$\dsx$ is passively updated to
a cell $\dsx'$.
Note that $\dsx'$ is the active cell in the current iteration of 
\Cref{alg:swap}.
Then, since $\dsx'$ is the  destroyer cell in a
long 1-pair, we have that $\dsx'$ shall not be updated to another cell
by observing the cases in \Cref{fig:swap.nn,fig:swap.pnnp}.
Specifically, in \Cref{fig:swap.nn},
the destroyer of the ``longer'' pair\footnote{Here, the longer pair refers to the pair starting with the earlier cell.}
that is active in the iteration
(\Cref{fig:swap.nn1})
shall not change after the swap.
Also note that while the active destroyer $\sxa$
changes to $\sxc$ in \Cref{fig:swap.np}, 
we have that $\dsx'$ in our case is a 2-cell.
In order to have $\dsx'$ changed to another cell
as in \Cref{fig:swap.np}, the cell swapped with $\dsx'$
has to be a \emph{creator 2-cell} from a 2-pair. 
However, we do not have 2-pairs in the persistence on a cubical 2-complex $\cx$.
\end{proof}

\begin{lemma}\label{prop:dsx-st-dsx-close}
Let $\dsx^*$ be the image of $\dsx$
in $\ftb$. 
If $\dsx^*\neq\dsx$,
then there is a 2-path connecting $\dsx^*$ and $\dsx$
consisting of cells between $\dsx^*$ and $\dsx$ in $\ft$.
\end{lemma}
\begin{proof}
By \Cref{prop:S-tau-img},
$\dsx^*\in\us(\dsx)$,
which means that $\dsx^*$ is to the left of $\dsx$
in $\ft$.
Let $(\cyc,\chn)$ be the representative for $(\csx,\dsx)$ in $\ft$.
We have that $(\cyc,\chn)$ is still the representative for the pair of $\dsx$ 
before swapping $\dsx^*$ with $\dsx$.
To see this, first notice that Case C and D of \Cref{alg:swap} cannot change
the representative for the pair of $\dsx$
because there is no 2-cycle in $\cx$.
Case B of \Cref{alg:swap} cannot change 
the representative for the pair  of $\dsx$
because the pair  of $\dsx$ is always the ``longer'' pair
in \Cref{fig:swap.nn},
whose representative does not change.
Case A of \Cref{alg:swap} also cannot change 
the representative for the pair  of $\dsx$.
In fact, $\csx$ has not participated in any swap yet
because:
\begin{itemize}
    \item $\fnb(\dsx^*)\geq\fnb(\dsx)$;
    \item 
    $\fnb(\asx)\leq\fnb(\csx)+2\eps$, for any $\asx\in\us(\csx)$;
    \item $\fnb(\dsx)>\fnb(\csx)+6\eps$ (following from $\fn(\dsx)>\fn(\csx)+8\eps$).
\end{itemize}
The above means that $\fnb(\dsx^*)>\fnb(\asx)$, for any $\asx\in\us(\csx)$,
so that no $\asx\in\us(\csx)$ has been the active cell in a certain iteration yet.

When swapping $\dsx^*$ with $\dsx$,
they are both destroyers.
So we have that Case B.b of \Cref{alg:vineyard} happens,
which means that $\dsx^*\in\chn$.
Consider the part of $\chn$ that is formed in $\ft$
right before $\dsx^*$ is added in $\ft$, which we denote as $\bar{\chn}$.
We have that $\bar{\chn}$ cannot contain more than one ``void''
because otherwise the void that does not contain $\dsx$ must also contain
a critical cell (a local maximum),
contradicting the fact that there is no critical cell between
$\dsx^*$ and $\dsx$  in $\ft$; see \Cref{fig:no-two-voids}.
We then have that in the void of $\bar{\chn}$, there is 2-path
connecting $\dsx^*$ and $\dsx$
consisting of cells between $\dsx^*$ and $\dsx$ in $\ft$.
\end{proof}

\begin{figure}[tb!] 
    \centering 
    \opt{SoCG,arXiv}{\includegraphics[width=0.3\textwidth]{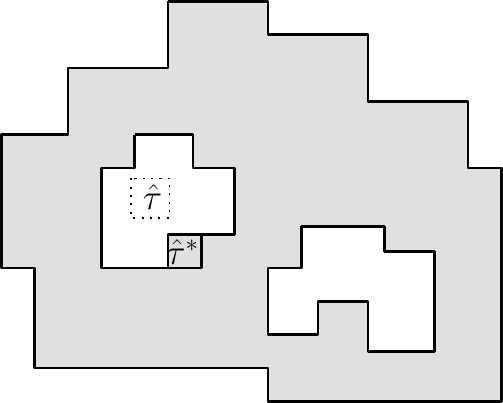}} 
    \opt{TVCG}{\includegraphics[width=0.25\textwidth]{fig/no-two-voids.pdf}} 
    \caption{Illustration for the proof of \Cref{prop:dsx-st-dsx-close}, with the shaded region
    denoting $\bar{A}$. We have that $\bar{\chn}$ cannot contain more than one ``void''
because otherwise the void that does not contain $\dsx$ must also contain
a critical cell (a local maximum).}
    \label{fig:no-two-voids} 
\end{figure}

We then present the following fact, which is used 
to show that 
the map $\Phi$ constructed for the proof of \Cref{thm:pair-stable} is a  partial matching  
of cost no more than $\eps$.

\begin{proposition}\label{prop:ims-fnb-leq-eps}
For any $\asx\in\cx$ and any $\asx'$ in $\ims{\asx}$,
$|\fnb(\asx')-\fn(\asx)|\leq\eps$.
\end{proposition}
\begin{proof}
The proof follows from \Cref{prop:imgseq} and its proof.
Reusing all symbols in \Cref{prop:imgseq},
we have the following cases.
\begin{itemize}
    \item $\pasc{\asx}>1$:
    First, for any $\asx_\idi$ with $\idi>0$, we have that 
    $\asx_\idi$ is still pending 
    after $\asx$ is finalized. So, 
    $\fnb(\asx_i)\leq \fnb(\asx)\leq\fn(\asx)+\eps$.
    Also, for any $\asx_{\idi}$ in $\ims{\asx}$ s.t.\ 
    $\asx_{\idi-1}$ is actively updated to $\asx_{\idi}$,
    since $\asx_{\idi}\in\ds(\asx)$,
    we have $\fnb(\asx_{\idi})\geq\fn(\asx_{\idi})-\eps\geq\fn(\asx)-\eps$.
    Moreover, for any $\asx_{\idi}$ in $\ims{\asx}$ s.t.\ 
    $\asx_{\idi-1}$ is passively updated to $\asx_{\idi}$,
    we have $\asx_{\idi-2}$ is actively updated to $\asx_{\idi-1}$
    by \Cref{prop:no-two-passive}.
    Since $\asx_{\idi}\in\us(\asx_{\idi-1})$,
    we have $\fnb(\asx_{\idi})\geq\fnb(\asx_{\idi-1})\geq\fn(\asx)-\eps$.

    \item $\pasc{\asx}=1$:
    Since $\asx_{1}\in\us(\asx)$, we have $\fnb(\asx_{1})\leq\fn(\asx_{1})+\eps\leq \fn(\asx)+\eps$.
    Also, for any $\asx_{\idi}$ with $\idi>1$,
    we have that 
    $\asx_\idi$ is still pending 
    after $\asx_1$ is finalized. 
    So, 
    $\fnb(\asx_i)\leq \fnb(\asx_1)\leq\fn(\asx)+\eps$.
    We then show that for any $\asx_{\idi}$ s.t.\ 
    $\asx_{\idi-1}$ is actively updated to $\asx_{\idi}$,
    $\fn(\asx_{\idi})\geq\fn(\asx)$.
    First, we have $\fn(\asx_{2})\geq\fn(\asx)$ because
    $\asx_{1}$ swaps with $\asx$ first and then $\asx_{2}$ first 
    in the iteration where $\asx_{1}$ is active.
    Then,
    for a $\asx_{\idi}$ with $\idi>2$ s.t.\ 
    $\asx_{\idi-1}$ is actively updated to $\asx_{\idi}$,
    if $\asx_{\idi-2}$ is also actively updated to $\asx_{\idi-1}$,
    we have $\fn(\asx_{\idi})\geq\fn(\asx_{\idi-1})\geq\fn(\asx)$.
    If $\asx_{\idi-2}$ is passively updated to $\asx_{\idi-1}$,
    we have $\asx_{\idi-1}$ swaps with $\asx_{\idi-2}$ first
    and then $\asx_{\idi}$ in the iteration where
    $\asx_{\idi-1}$ is active.
    Hence, $\fn(\asx_{\idi})\geq\fn(\asx_{\idi-2})\geq\fn(\asx)$.
    Now,
    for any $\asx_{\idi}$ s.t.\ 
    $\asx_{\idi-1}$ is actively updated to $\asx_{\idi}$,
    we have 
    $\fnb(\asx_{\idi})\geq\fn(\asx_{\idi})-\eps\geq\fn(\asx)-\eps$.
    Also, for any $\asx_{\idi}$ s.t.\ 
    $\asx_{\idi-1}$ is passively updated to $\asx_{\idi}$,
    since either $\idi-1=0$ or
    $\asx_{\idi-2}$ is actively updated to $\asx_{\idi-1}$,
    we have 
    $\fnb(\asx_{\idi})\geq\fnb(\asx_{\idi-1})\geq\fn(\asx)-\eps$.
    \qedhere\opt{TVCG}{\hfill\IEEEQEDhere}
\end{itemize}
\end{proof}

We now provide the proof of \Cref{thm:pair-stable}.

\opt{TVCG}{\vspace{5pt}}
\begin{proof}[Proof of \Cref{thm:pair-stable}]
We first construct the map $\Phi$ as stated in \Cref{thm:pair-stable}.
Let $\thG:\Pers_1(\fn)\to\Pers_1(\ft)$ be the injection as in \Cref{fact:rintv-crtpair}
for $\fn$ and $p=1$, and
let $\thG^\ssf:\Pers_1(\fns)\to\Pers_1(\fts)$ be the injection as in \Cref{fact:rintv-crtpair}
for $\fns$ and $p=1$. 
Let $\bar{\thG}:\Pers_1(\fts)\to\Pers_1(\ftb)$ be the injection as in
\Cref{fact:fts-ftb} for $p=1$.
Note that we omit the subscripts for the maps $\thG$, $\thG^\ssf$,
and $\bar{\thG}$.
Recall that  $\SWbj:\Pers(\ft)\to\Pers(\ftb)$
denotes the bijection of pairs derived from the swaps.
The connections illustrated in \eqref{eq:pair-stab-prep-ov}
can more  be formally described as follows
\begin{equation*}
\Pers_1(\fn)\xrightarrow{\thG}\Pers_1(\ft)
\xrightarrow{\SWbj}
\Pers_1(\ftb)\xleftarrow{\bar{\thG}}
\Pers_1(\fts)\xleftarrow{\thG^\ssf}\Pers_1(\fns).
\end{equation*}

Let $[\aG,\aG')$ be an arbitrary interval in $\Pers_1(\fn)$.
We have that $(\csx,\dsx)=\thG\big([\aG,\aG')\big)$ is a long 1-pair of $\Pers(\ft)$.
Let $(\csx^*,\dsx^*)=\SWbj\big((\csx,\dsx)\big)$ be the image of $(\csx,\dsx)$
in $\ftb$. We have that $(\csx^*,\dsx^*)$ must not be an apparent pair,
and so by \Cref{fact:fts-ftb},
$\bar{\thG}\big((\cmap(\csx^*),\cmap(\dsx^*))\big)=(\csx^*,\dsx^*)$.
Since $(\cmap(\csx^*),\cmap(\dsx^*))$ is also not an apparent pair,
we have that there is a unique $[\bar{\aG},\bar{\aG}')\in\Pers_1(\fns)$
such that $\thG^\ssf\big([\bar{\aG},\bar{\aG}')\big)=(\cmap(\csx^*),\cmap(\dsx^*))$.
Moreover, we have $\fns(\cmap(\csx^*))=\bar{\aG}$
and $\fns(\cmap(\dsx^*))=\bar{\aG}'$.
The above construction can be illustrated as follows
\begin{equation*}
[\aG,\aG')\xrightarrow{\thG}(\csx,\dsx)
\xrightarrow{\SWbj}
(\csx^*,\dsx^*)\xleftarrow{\bar{\thG}}
(\cmap(\csx^*),\cmap(\dsx^*))\xleftarrow{\thG^\ssf}[\bar{\aG},\bar{\aG}').
\end{equation*}

We then let $[\bar{\aG},\bar{\aG}'):=\Phi\big([{\aG},{\aG}')\big)$,
finishing the construction of $\Phi$.

Let $u$ (resp.\ $v$) be the creator (resp.\ destroyer) vertex of 
$[{\aG},{\aG}')\in\Pers_1(\fn)$
and let $u^*$ (resp.\ $v^*$) be the creator (resp.\ destroyer) vertex of 
$[\bar{\aG},\bar{\aG}')\in\Pers_1(\fns)$.
We have that $u$ (resp.\ $v$)  is a vertex of $\csx$ (resp.\ $\dsx$),
and that  $u^*$ (resp.\ $v^*$)  
is a vertex of $\cmap(\csx^*)$ (resp.\ $\cmap(\dsx^*)$).
We first show that $\dE(v,v^*)\leq 2\DG+\sqrt{\rho_1^2+\rho_2^2}$.
By \Cref{prop:dsx-st-dsx-close},
if $\dsx^*\neq\dsx$,
there is a 2-path connecting $\dsx^*$ and $\dsx$
consisting of cells between $\dsx^*$ and $\dsx$ in $\ft$.
By \Cref{prop:S-tau-img}, $\dsx^*\in\us(\dsx)$.
We observe that there are no more than $2\DG$ 
cells between $\dsx^*$ and $\dsx$ in $\ft$,
as illustrated by \Cref{fig:dsx-dsxst-2DG}.
Then, $v,v^*$ achieve the maximum distance when the 2-path
connecting $\dsx,\dsx^*$ forms a straight line and 
$\dsx^*$ is on a corner of $\cmap(\dsx^*)$,
as illustrated by \Cref{fig:v-vst-path}.
It then follows that $\dE(v,v^*)\leq 2\DG+\sqrt{\rho_1^2+\rho_2^2}$
by triangle inequality.

\begin{figure}[tb!] 
    \centering 
    \opt{SoCG,arXiv}{\includegraphics[width=0.35\textwidth]{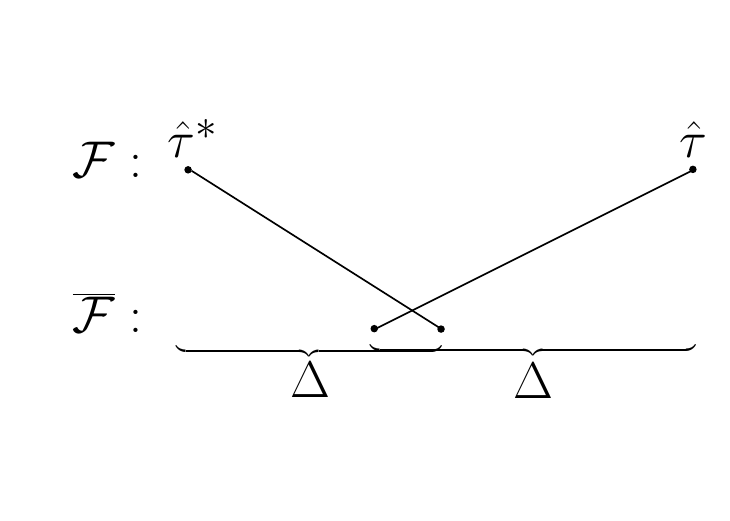}} 
    \opt{TVCG}{\includegraphics[width=0.25\textwidth]{fig/dsx-dsxst-2DG.pdf}} 
    \caption{Illustration for the fact that there can be no more than $2\DG$ 
cells between $\dsx^*$ and $\dsx$ in $\ft$. For each cell $\dsx^*$ or $\dsx$,
the above (resp.\ below) dot indicates its positions in $\ft$ (resp.\ $\ftb$).}
    \label{fig:dsx-dsxst-2DG} 
\end{figure}

\opt{SoCG,arXiv}{
\begin{figure}[tb!]
    \centering
    \captionsetup[subfigure]{justification=centering}

    \begin{subfigure}[t]{0.45\textwidth}
  \centering
  \includegraphics[width=\linewidth]{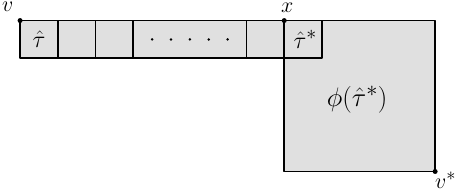}
  \caption{Illustration for the maximum distance
    that could be achieved between $v,v^*$.}
    \label{fig:v-vst-path}
    \end{subfigure}
    \hspace{3em}
    \begin{subfigure}[t]{0.45\textwidth}
    \centering
        \includegraphics[width=\linewidth]{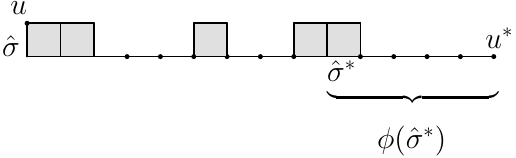}
        \caption{Illustration for the maximum distance
    that could be achieved between $u,u^*$.
    }
    \label{fig:u-ust-path} 
    \end{subfigure}
    
\end{figure}
}
\opt{TVCG}{
\begin{figure}
    \centering
    \opt{SoCG,arXiv}{\includegraphics[width=\linewidth]{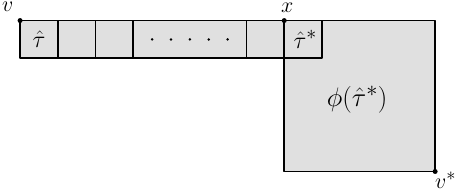}}
    \opt{TVCG}{\includegraphics[width=0.75\linewidth]{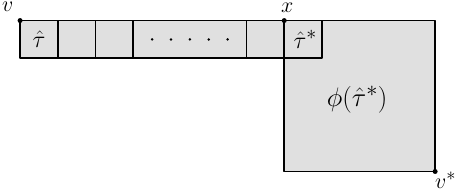}}
  \caption{Illustration for the maximum distance
    that could be achieved between $v,v^*$.}
    \label{fig:v-vst-path}
\end{figure}

\begin{figure}
    \centering
    \opt{SoCG,arXiv}{\includegraphics[width=\linewidth]{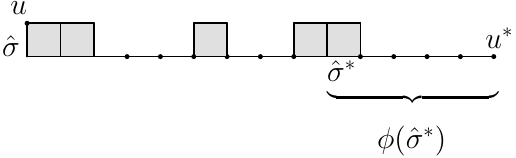}}
    \opt{TVCG}{\includegraphics[width=0.7\linewidth]{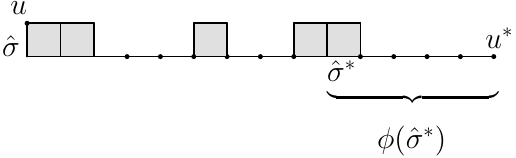}}
        \caption{Illustration for the maximum distance
    that could be achieved between $u,u^*$.
    }
    \label{fig:u-ust-path} 
\end{figure}
}

Showing that 
$\dE(u,u^*)\leq 8\DG+\max\{\rho_1,\rho_2\}$ is similar.
By \Cref{prop:long-pair-cr-by-path}, there is a 1-2-path connecting
$\csx$ and $\csx^*$ consisting of cells in $\R{\csx}$.
We have that there are no more than $8\DG$ cells in $\R{\csx}$,
which can be argued similarly as above (see also the proof of \Cref{prop:DUDU-f-range}).
We also have that
$u,u^*$ achieve the maximum distance when the 1-2-path
connecting $\csx,\csx^*$ forms a straight line and 
$\csx^*$ is on a corner of $\cmap(\csx^*)$,
as illustrated by \Cref{fig:u-ust-path}.
The inequality then follows.

The fact that
$\dis_\infty\big([\aG,\aG'),[\bar{\aG},\bar{\aG}')\big)\leq \eps$
follows from \Cref{prop:ims-fnb-leq-eps}.
Now consider a $[\td{\aG},\td{\aG}')\in\Pers_1(\fn)$ not in the image of $\Phi$.
Let $(\check{\sG},\check{\tG})=\bar{\thG}\circ\thG^\ssf\big([\td{\aG},\td{\aG}')\big)$
and let $(\dot{\sG},\dot{\tG})=\SWbj^{-1}\big((\check{\sG},\check{\tG})\big)$.
We have that $\fn(\dot{\sG})=\fn(\dot{\tG})$ because
otherwise $(\check{\sG},\check{\tG})$ would be in the image of $\thG$,
contradicting the fact that $[\td{\aG},\td{\aG}')$ is not in the image of $\Phi$.
We then have
$\td{\aG}'-\td{\aG}=|\fnb(\check{\sG})-\fnb(\check{\tG})|\leq 2\eps$ by \Cref{prop:ims-fnb-leq-eps}.
\end{proof}

\para{Difficulty generalizing the proof of \Cref{thm:pair-stable} to other cases.}
We provide some evidence of the difficulty of generalizing 
the above proof of \Cref{thm:pair-stable} to other cases (e.g., for 0-pairs or for cubical 3-complexes). 
We leave for future work a detailed investigation of whether 
a certain stability result for the pairs still holds in these cases.

First consider  0-pairs in $\Pers(\fn)$ where $\cx$ is still a 2-complex.
Our proof of \Cref{thm:pair-stable} relies on the fact that the swapping of cells in \Cref{alg:swap}
does not cause abrupt changes to representatives for short 1-pairs.
However, this may not hold for 0-pairs.
Consider the swap in \Cref{fig:swap.np},
where $(\sxb,\sxa)$ is a short 0-pair 
and $(\sxc,\sxd)$  is a long 1-pair.
Assume that the 1-chain $A$ for $(\sxb,\sxa)$ 
contains a small number of edges close to $\sxa$ 
(see \Cref{fig:gen-challenge} for an example where $A$ contains the three blue edges).
Moreover, assume that the 1-cycle $z'$ for $(\sxc,\sxd)$ 
is a large circle, as illustrated in \Cref{fig:gen-challenge}.
After the swap, the 1-chain for $(\sxb,\sxa)$ 
becomes $A+z'$, which contains all edges drawn in \Cref{fig:gen-challenge}
except $\sxa$.
This is an abrupt change to the representative for the short 0-pair $(\sxb,\sxa)$.

\begin{figure}[tb!] 
    \centering 
    \opt{SoCG,arXiv}{\includegraphics[width=0.2\textwidth]{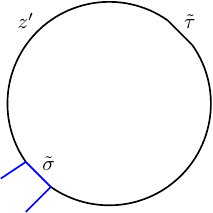}} 
    \opt{TVCG}{\includegraphics[width=0.18\textwidth]{fig/gen-challenge.pdf}} 
    \caption{An example where the representative for a short 0-pair may go over 
    an abrupt change over a swap.}
    \label{fig:gen-challenge}
\end{figure}

Now consider the case that $\cx$ is a cubical 3-complex.
We then have that representatives for short 1-pairs
could undergo abrupt changes over the swaps.
Reusing the example above,
let 
$(\sxb,\sxa)$ be a short 1-pair 
and $(\sxc,\sxd)$  be a long 2-pair.
Let $A$ be a small disc
and $z'$ be a large sphere with $A$ and $z'$ sharing the 2-cell $\sxa$.
We have that the 2-chain $A$ becomes $A+z'$ for $(\sxb,\sxa)$
after the swap. 
This is an abrupt change as a small 2-chain changes to a much larger 2-chain.

}

{\red\section*{Acknowledgment}
The authors acknowledge Research Advanced Computing Services (RACS) at the University of Oregon for providing computing resources that have contributed to the research results reported within this publication. URL: \url{https://racs.uoregon.edu}.}

\opt{SoCG,arXiv}{
    \bibliographystyle{unsrt}
    \bibliography{refs} 
}

\opt{TVCG}{
    \bibliographystyle{IEEEtran}
    \bibliography{IEEEabrv,refs} 
}

\end{document}